\documentclass[11pt]{article}
\pdfoutput=1

\usepackage{latexformat}
\usepackage{amsmath,bbm,array,amsfonts,wrapfig,lscape,float,mathtools,multirow,longtable,amsthm,upgreek,mathrsfs,graphicx}
\usepackage[dvipsnames]{xcolor}
\usepackage{stackrel}
\usepackage[all]{xy}
\usepackage{stmaryrd}
\usepackage[bottom]{footmisc}
\usepackage{yhmath}
\usepackage{tikz}
\usepackage{scalerel,stackengine}
\usepackage{physics}
\usepackage{bm}
\usepackage[capitalize,noabbrev]{cleveref}
\usepackage{color}
\usepackage{enumerate}
\usetikzlibrary{decorations.pathreplacing}
\usepackage{diagbox}
\numberwithin{equation}{section}
\usepackage{pgfplots}
\pgfplotsset{compat=1.14}
\usepackage{makecell}
\usepackage[utf8]{inputenc}
\usepackage{tabularx} 
\usepackage{booktabs} 
\usepackage{slashed}
\usepackage{bigints}
\usetikzlibrary{arrows.meta}
\usepackage{comment}
\usepackage[toc, page]{appendix}

\usepackage{amssymb}

\theoremstyle{plain}
\newtheorem{theorem}{Theorem}[section]   

\newtheorem{proposition}[theorem]{Proposition}

\theoremstyle{definition}

\usepackage{tocloft}

\allowdisplaybreaks

\theoremstyle{remark}

\renewcommand{\d}{\mathrm{d}}
\newcommand{\D}{\mathrm{D}}

\newcommand{\Hom}{\mathrm{Hom}}
\newcommand{\End}{\mathrm{End}}

\providecommand{\jname}{JHEP} 
\arxivnumber{} 
\preprint{RIKEN-iTHEMS-Report-26}

\title{\boldmath Four-Dimensional $\mathcal{N}=2$ Gauge Theories \\ and the Cotangent Yangian}

\author[a,b,c,d]{Masahito Yamazaki}
\author[a,b]{and Dongao Zhou}
\affiliation[a]{Department of Physics, University of Tokyo, Tokyo 113-0033, Japan}
\affiliation[b]{Kavli Institute for Physics and Mathematics of the Universe (Kavli IPMU), UTIAS,\\
University of Tokyo, Chiba 277-8583, Japan}
\affiliation[c]{Trans-Scale Quantum Science Institute, University of Tokyo, Tokyo 113-0033, Japan}
\affiliation[d]{Center for Interdisciplinary Theoretical and Mathematical Sciences (iTHEMS), RIKEN,\\
Saitama 351-0198, Japan}

\emailAdd{masahito.yamazaki@ipmu.jp}
\emailAdd{dongao.zhou@ipmu.jp}

\abstract{The holomorphic-topological twist of a pure four-dimensional $\mathcal{N}=2$ gauge theory is perturbatively equivalent to a holomorphic-topological BF theory, which is 4d Chern-Simons theory for the cotangent Lie algebra $T^*\mathfrak{g}$. Using Feynman diagrams, we show that its Wilson lines are governed by the cotangent Yangian. Reflecting the non-semisimplicity of $T^*\mathfrak{g}$, the framing anomaly shifts the spectral parameter along a nilpotent direction, and such shifts also cancel the anomaly of a class of junctions. A rescaling symmetry truncates the perturbative expansion. For $\mathfrak{gl}_N$ we derive an exact rational $R$-matrix, construct an exact trigonometric solution of the Yang-Baxter equation, propose an RTT presentation, and find integrable spin chains with trivial spectra but non-trivial Jordan blocks. With hypermultiplets, $T^*\mathfrak{g}$ is replaced by a Lie superalgebra, whose Killing form gives a framing-anomaly coefficient proportional to the beta function coefficient. For $\mathcal{N}=2$ SQED, the tree-level $R$-matrix is that of $Y(\mathfrak{gl}(1|1))$.}

\begin{document}
\maketitle
\flushbottom

\section{Introduction and Summary}

Four-dimensional Chern-Simons theory has recently emerged as a new organizing principle for integrable models \cite{Costello:2013zra,Costello:2017dso,Costello:2018gyb,Costello:2019tri} (see \cite{Lacroix:2021iit,Ashwinkumar:2025btr,Yamazaki:2025yan} for reviews).
It has been applied both to integrable lattice models and spin chains \cite{Ashwinkumar:2018tmm,Costello:2018txb,Bittleston:2019gkq,Bittleston:2019mol,Costello:2021zcl,Ishtiaque:2021jan,Boujakhrout:2022anp,Ashwinkumar:2023zbu,Boujakhrout:2023ato,Boujakhrout:2023qlz,Saidi:2024ddz,Sheng:2026kih} and to integrable field theories \cite{Vicedo:2019dej,Delduc:2019whp,Schmidtt:2019otc,Fukushima:2020kta,Costello:2020lpi,Fukushima:2020dcp,Tian:2020pub,Benini:2020skc,Lacroix:2020flf,Bittleston:2020hfv,Penna:2020uky,Caudrelier:2020xtn,Derryberry:2021rne,Stedman:2021wrw,Khan:2022vrx,Liniado:2023uoo,Levine:2023wvt,Ashwinkumar:2023zbu,Cole:2023umd,Berkovits:2024reg,Fukushima:2024nxm,Lacroix:2025ias,Sakamoto:2025hwi,Komatsu:2026cqz,Ashwinkumar:2026fkz}.
In this framework, the OPE of Wilson lines in 4d Chern-Simons theory is governed by the Yangian, an infinite-dimensional algebra associated with a Lie algebra $\mathfrak{g}$ \cite{Drinfeld:1985rx,Drinfeld:1986in}.

Four-dimensional Chern-Simons theory has its origin in a supersymmetric gauge theory.
In \cite{Costello:2013zra}, Costello started from 4d $\mathcal{N}=1$ supersymmetric Yang-Mills (SYM) theory and showed that, after a suitable twist and deformation, it is perturbatively equivalent to 4d holomorphic-topological (HT) Chern-Simons theory.

A natural question is what happens if we replace the $\mathcal{N}=1$ Yang-Mills theory by a more general supersymmetric gauge theory, such as a 4d $\mathcal{N}=2$ gauge theory coupled to matter. This is the question we address in this paper.

There are already related results in the literature.
In \cite{Costello:2013zra}, it was proposed that $\mathcal{N}=2$ and $\mathcal{N}=4$ theories admit twists that lead to Yangians of $\mathfrak{g}\oplus \mathfrak{g}^\vee$ and $\mathfrak{g}[\epsilon,\delta]$, where $\epsilon$ and $\delta$ are elements of cohomological degree $-1$ and $+1$, respectively.\footnote{The parameters $\epsilon$ and $\delta$ of \cite{Costello:2013zra} are therefore odd, and $\epsilon$ should not be confused with the even nilpotent element $\epsilon$ that we use below to write $T^*\mathfrak{g}\cong\mathfrak{g}[\epsilon]/(\epsilon^2)$. See \cref{sec:matter} for the relation between the two descriptions. As a vector space, the cotangent Lie algebra $T^*\mathfrak{g}$ is $\mathfrak{g}\oplus\mathfrak{g}^\vee$. The Lie bracket relevant for the HT twist is that of the semidirect product $\mathfrak{g}\ltimes\mathfrak{g}^\vee$, in which $\mathfrak{g}^\vee$ is an abelian ideal.} Twists of supersymmetric Yang-Mills theories in dimensions $d<11$ were later classified systematically in the Batalin-Vilkovisky (BV) formalism \cite{Elliott:2020ecf}.
However, a detailed analysis of the HT twists of 4d $\mathcal{N}=2$ theories, as well as of their connection with the representation theory of Yangians, has not yet been carried out.
More recently, the Yangian $Y_\hbar(\mathfrak{d})$ of the cotangent Lie algebra $\mathfrak{d} =T^*\mathfrak{g}=\mathfrak{g}\ltimes \mathfrak{g}^\vee$, which we call the cotangent Yangian, was constructed explicitly from a mathematical perspective in \cite{Abedin:2024cqs}. In particular, it was shown that the category of finite-dimensional smooth modules of $Y_\hbar(\mathfrak{d})$ at $\hbar=1$, on which the action of $\mathfrak{g}$ integrates to an algebraic action of $G$, is monoidally equivalent to the category of $G(\mathcal{O})$-equivariant coherent sheaves on $\widehat{\mathrm{Gr}}_G$. Here $\mathcal{O}=\mathbb{C}[[z]]$, and $\widehat{\mathrm{Gr}}_G$ is the formal completion of the affine Grassmannian $\mathrm{Gr}_G$ at the identity coset. The former should describe the perturbative line defects in the HT-twisted pure 4d $\mathcal{N}=2$ gauge theory, while $G(\mathcal{O})$-equivariant coherent sheaves on $\mathrm{Gr}_G$ itself have been proposed to describe the full category of line operators \cite{Kapustin:2006hi,Cautis:2018gzt}. We would like to understand these results in purely physical terms, through a perturbative analysis of the quantum field theory in the spirit of \cite{Costello:2017dso}.

In this paper, we carry out such an analysis. The HT twist of a pure 4d $\mathcal{N}=2$ gauge theory is perturbatively equivalent to a four-dimensional holomorphic-topological BF theory with action
\begin{equation}
    S = \frac{1}{2\pi}\int \d z \wedge \langle B, F(A)\rangle \;,
\end{equation}
where $A$ is a connection valued in $\mathfrak{g}$, $F(A)$ is the field strength of $A$, and $B$ is a one-form valued in $\mathfrak{g}^\vee$.
The fields $A$ and $B$ combine into a single connection valued in $\mathfrak{d}$. With the invariant form on $\mathfrak{d}$ given by the canonical pairing between $\mathfrak{g}$ and $\mathfrak{g}^\vee$, the theory is the 4d Chern-Simons theory of \cite{Costello:2013zra,Costello:2017dso} for the non-semisimple Lie algebra $\mathfrak{d}$, and its perturbative Wilson lines are controlled by the cotangent Yangian $Y_\hbar(\mathfrak{d})$.

We also discuss the twist of 4d $\mathcal{N}=2$ gauge theories with matter. This gives an HT BF theory coupled to matter,
\begin{equation}
    S = \frac{1}{2\pi}\int \d z \wedge \left( \langle B, F(A)\rangle + \langle \beta, \d_A \gamma\rangle\right) \;,
\end{equation}
where $\gamma$ and $\beta$, valued in $R$ and $R^\vee$ respectively, form a $\beta\gamma$ system coupled to the gauge field $A$ (see \cref{sec:HTtwist_matter}). Non-perturbatively, the category of line operators of the twisted theory is expected to be the category of equivariant coherent sheaves on the space $\mathcal{R}_{G,R}$ introduced by Braverman, Finkelberg and Nakajima (BFN) in their mathematical construction of the Coulomb branch \cite{Braverman:2016wma}; see also \cite{Cautis:2018gzt,Abedin:2024cqs}.

Our results are complementary to those of \cite{Abedin:2024cqs}, where the cotangent Yangian, its universal $R$-matrix and its super version were constructed algebraically. The new ingredients of the present work are (i) a component-level derivation of the HT BF theory from the twisted 4d $\mathcal{N}=2$ gauge theory, with and without matter; (ii) a diagrammatic analysis of the anomalies of Wilson lines, which is needed since the cohomological arguments for simple Lie algebras \cite{Costello:2017dso} do not apply; (iii) an exact rational $R$-matrix, an exact trigonometric solution of the quantum Yang-Baxter equation (QYBE), a proposed RTT presentation and the associated integrable spin chains for $\mathfrak{gl}_N$; and (iv) the relation between the framing anomaly and the beta function in the presence of matter.

Our main results are as follows.
\begin{itemize}
    \item \emph{Twist (\cref{sec:HTtwist}).} We show at the level of components that the HT-twisted (Kapustin-twisted) theory \cite{Kapustin:2006hi} is perturbatively equivalent to the HT BF theory, coupled to a $\beta\gamma$ system when hypermultiplets are present.
    \item \emph{Anomalies (\cref{sec:anomaly,sec:framing,sec:junction}).} Straight Wilson lines in the pure theory have no one-loop anomaly, and cancellation of their two-loop anomaly deforms $U(\mathfrak{d}[[z]])$ as expected for $Y_\hbar(\mathfrak{d})$. The framing anomaly is governed by a nilpotent endomorphism and can be absorbed into a shift of the thickened spectral parameter $Z=z+\epsilon z'$, where $\epsilon$ is the nilpotent generator in $\mathfrak{d}\cong\mathfrak{g}[\epsilon]/(\epsilon^2)$. Shifts in the same direction cancel the one-loop anomaly of a class of junctions, constructed in \cref{sec:junction} by lifting junctions of $\mathfrak{g}$-modules.
    \item \emph{Truncation (\cref{sec:Rmatrix}).} A rescaling symmetry relates the perturbative order to the number of $\mathfrak{g}^\vee$ insertions. When the ideal $\mathfrak{g}^\vee$ acts nilpotently, the $R$-matrix and the OPE of Wilson lines are polynomials in $\hbar$, with degree bounded in terms of the Loewy lengths of the representations. Here the Loewy length is the smallest integer $\ell$ such that any product of $\ell$ generators of $\mathfrak{g}^\vee$ vanishes.
    \item \emph{$R$-matrices and RTT (\cref{sec:Rmatrix,sec:coproduct,sec:RTT,sec:trig}).} For $\mathfrak{g}=\mathfrak{gl}_N$ and the thickened fundamental representation $\mathbb{C}^N[\eta]/(\eta^2)$, the unitary rational $R$-matrix is
          \begin{equation}
              R(z) = \exp\left(\frac{\hbar(\eta_1+\eta_2)P}{z}\right) = 1+\frac{\hbar(\eta_1+\eta_2)P}{z}+\frac{\hbar^2\eta_1\eta_2}{z^2} \;,
          \end{equation}
          where $\eta_{1,2}$ are the nilpotent parameters of the two thickened representations and $P$ is the permutation of the two factors of $\mathbb{C}^N$. This expression is exact to all orders in $\hbar$. For the Manin triple $(\mathfrak{d},\mathfrak{g},\mathfrak{g}^\vee)$, we also construct an exact trigonometric solution of the QYBE with the prescribed tree-level term. We obtain RTT relations and a coproduct, which we propose as a presentation of $Y_\hbar(\mathfrak{gl}_N[\epsilon]/(\epsilon^2))$. We expect, but have not proven, that our $R$-matrix agrees with the evaluation of the universal $R$-matrix of \cite{Abedin:2024cqs}.
    \item \emph{Integrable systems (\cref{sec:integrable}).} The associated spin chains have two commuting families of transfer matrices, and the associated Gaudin models have nilpotent commuting Hamiltonians. Their spectra are trivial, but they have Jordan blocks whose size grows with the length of the chain, a structure reminiscent of logarithmic conformal field theory.
    \item \emph{Matter (\cref{sec:matter}).} With hypermultiplets in $R\oplus R^\vee$, the twisted theory is the 4d Chern-Simons theory for the Lie superalgebra $T^*\mathfrak{g}_R$ with $\mathfrak{g}_R=\mathfrak{g}\ltimes\Pi R$, where $\Pi R$ denotes $R$ with odd parity. The Killing form of $T^*\mathfrak{g}_R$ gives a framing-anomaly coefficient proportional to the one-loop beta function coefficient $2\mathsf{h}^{\vee}-2T(R)$, where $\mathsf{h}^\vee$ is the dual Coxeter number of $\mathfrak{g}$ and $T(R)$ is the Dynkin index of $R$. For $G=\mathrm{U}(1)$ with a single hypermultiplet of charge $1$, the tree-level $R$-matrix is that of $Y(\mathfrak{gl}(1|1))$. A complete anomaly analysis in the presence of matter is left for future work.
    \item \emph{Reductions (\cref{sec:reductions}).} We discuss, partly at a heuristic level, dimensional reductions to three dimensions and the $\Omega$-deformation: Wilson lines wrapping a circle give the transfer matrices, the trigonometric $R$-matrix reduces to that of the Drinfeld double of $U(\mathfrak{g})$, and the coefficient of the framing anomaly reappears as the obstruction to the 2d chiral algebra.
\end{itemize}
We conclude in \cref{sec:conclusion} with open problems. The appendices collect the component expressions for the HT twist, the representation theory of Takiff algebras, a cohomological analysis of anomalies and the computation of a Feynman integral.

\section{Holomorphic-Topological Twist of 4d \texorpdfstring{$\mathcal{N}=2$}{N=2} Gauge Theories}\label{sec:HTtwist}

In this section, we review the Kapustin twist \cite{Kapustin:2006hi} of a 4d $\mathcal{N}=2$ supersymmetric gauge theory and show that the twisted theory is perturbatively equivalent to the HT BF theory, coupled to a $\beta\gamma$ system when hypermultiplets are present.

We consider an $\mathcal{N}=2$ theory
with a vector multiplet for a gauge group $G$ and hypermultiplets in a representation $R\oplus R^\vee$, where $R^\vee$ is the dual of $R$. The theory is
defined on a product 4-manifold $M=\Sigma\times C$,\footnote{Here we use $C_z$ for the holomorphic direction and $\Sigma_w$ for the topological direction. This notation is standard for 4d HT theories, but it is opposite to the convention in \cite{Kapustin:2006hi}.} where $\Sigma$ and $C$ are Riemann surfaces. The Kapustin twist was introduced in \cite{Kapustin:2006hi} as an analogue of the geometric Langlands (GL) twist of 4d $\mathcal{N}=4$ theory \cite{Kapustin:2006pk}. Unlike the GL twist, it admits Wilson and 't Hooft lines with arbitrary electric and magnetic weights. 
The OPE of these Wilson-'t Hooft lines is constrained by S-duality. It was studied for $\mathcal{N}=4$ theories, with explicit results for $G=\mathrm{SU}(2)$, in \cite{Kapustin:2007wm}, and for $\mathcal{N}=4$ and $\mathcal{N}=2$ theories with $G=\mathrm{PSU}(3)$ in \cite{Moraru:2012nu}.

An important feature of the Kapustin twist is that it is not fully topological: the theory is topological along $\Sigma$ and holomorphic along $C$. Such HT twists of supersymmetric gauge theories have been studied extensively in recent years, and a complete classification of twists of supersymmetric Yang-Mills theories was given in \cite{Elliott:2020ecf}. In particular, it was shown in the BV formalism that the HT-twisted 4d $\mathcal{N}=2$ gauge theory is perturbatively equivalent to a generalized Chern-Simons theory whose space of fields is
\begin{equation}
    \Gamma\big(\Sigma\times C,\big((R\oplus R^\vee)\otimes K_{C}^{1/2}\big)\sslash \mathfrak{g} \big) \;, \label{BVcomplex}
\end{equation}
where $K_C$ is the canonical line bundle on $C$, and $\sslash$ denotes the (derived) symplectic quotient of the symplectic representation $R\oplus R^\vee$. This differs slightly from Kapustin's twisted theory. In this paper we follow Kapustin and twist the hypermultiplets by a flavor symmetry. The matter fields then become a $\beta\gamma$ system with $\gamma$ a section of $R$ and $\beta$ a section of $K_C\otimes R^\vee$ (see \cref{sec:HTtwist_matter}). For the vector multiplet the two twists agree.

The BV formalism is rigorous and elegant, but it is not a standard tool for many physicists, and the definition of a supersymmetric twist in the BV formalism may look different from the one in the standard physics literature.\footnote{In the BV formalism, a supersymmetric field theory is defined by a bigraded differential complex $(\Omega^{\bullet,\bullet},\d)$. Roughly speaking, twisting means (1) modifying the differential by a supercharge $Q$, $\d \to \d +Q$, and (2) changing the grading of the complex using the R-symmetry. See \cite{costello2013notessupersymmetricholomorphicfield}.} In the following we therefore explain the twist through a more concrete computation in components.

\subsection{HT Twist in Pure \texorpdfstring{$\mathcal{N}=2$}{N=2} Super Yang-Mills Theory}
To illustrate the idea, we begin with the pure $\mathcal{N}=2$ SYM theory. The R-symmetry group of 4d $\mathcal{N}=2$ supersymmetry is $\mathrm{SU}(2)_R\times \mathrm{U}(1)_r$, under which the supercharges $Q_{\alpha}^i$ and $\tilde{Q}_{j\dot{\alpha}}$ transform as $\mathbf{2}_{+1}$ and $\mathbf{2}_{-1}$, respectively. On $M=\Sigma\times C$, the Lorentz group is reduced to $\mathrm{U}(1)_\Sigma\times \mathrm{U}(1)_{C}$. In the HT twist, we use the Cartan subgroup $\mathrm{U}(1)_R\times \mathrm{U}(1)_r\subset \mathrm{SU}(2)_R\times \mathrm{U}(1)_r$ to twist the Lorentz group by redefining the generators as
\begin{equation}
    J_{\Sigma} \to J_{\Sigma} +\frac{1}{2}J_r, \ \ \ J_C\to J_C + J_R \;, \label{susytwist_0}
\end{equation}
where $J_{\Sigma, R, C, r}$ are the generators of the $\mathrm{U}(1)_{\Sigma, R, C, r}$ symmetries, respectively, normalized so that $J_R=\pm\frac{1}{2}$ on the doublet of $\mathrm{SU}(2)_R$ and $J_r=\pm 1$ on the supercharges.\footnote{The symmetry $\mathrm{U}(1)_r$ is anomalous unless the theory is superconformal, so for curved $\Sigma$ the twist \eqref{susytwist_0} is consistent only in the superconformal case \cite{Kapustin:2006hi}. This does not affect our local perturbative analysis, for which we take $\Sigma$ to be flat.}
This gives a family of scalar supercharges
\begin{equation}
    Q_{t} = \tilde{Q}_{1\dot{+}} + t Q_{-}^2 \;,
\end{equation}
with $t\in \mathbb{CP}^1$. Since a rescaling of $t$ does not change the resulting theory, there are only three inequivalent cases: $t=0$, $t=\infty$ and $t\neq 0,\infty$. We concentrate on the case $t\neq 0,\infty$, which leads to holomorphic-topological field theories. One can show similarly that the cases $t=0,\infty$ lead to holomorphic field theories.

After the twist, all the fields in the vector multiplet become 0-, 1- and 2-forms on $C_z\times \Sigma_w$. As shown in \cref{app:twist_vector}, following \cite{Kapustin:2006hi}, one can find linear combinations of the fields such that the twisted action takes the form $S_{\mathrm{tw}}=S_0+\int Q_t\Psi$, where $S_0$ is not $Q_t$-exact and $\Psi$ is a gauge-fixing fermion; see \eqref{twisted_action}. In this paper we are mainly interested in \textit{perturbative} aspects of the HT twist, and therefore expand around the trivial vacuum. Since $Q_t$ is part of the BV differential of the twisted theory, $\int Q_t \Psi$ is removed by the canonical transformation $\Phi^+\mapsto\Phi^+-\partial\Psi/\partial\Phi$. In this way, the $Q_t$-contractible pairs decouple, leaving the BV theory with classical action $S_0$.

\paragraph{Equivalence to holomorphic-topological BF theory.} We now show that, around the trivial vacuum, $S_0$ is equivalent to HT BF theory. Because of the gauge symmetries, we work in the BV formalism, where all the physical and ghost fields are packaged into BV superfields
\begin{align}
    \mathrm{A} & = \sum_{p=0}^2\sum_{q=0}^1 \mathrm{A}^{p,q}\in \Omega^\bullet(\Sigma)\hat{\otimes} \Omega^{0,\bullet}(C,\mathfrak{g})[1],  \nonumber                   \\
    \mathrm{B} & =\sum_{p=0}^2\sum_{q=0}^1\mathrm{B}^{p,q}\in \Omega^\bullet(\Sigma)\hat{\otimes} \Omega^{1,\bullet}(C,\mathfrak{g}^\vee)[1] \;. \label{BV_superfields}
\end{align}
Here $\mathrm{A}^{p,q}$ is the component of degree $p$ along $\Sigma$ and of degree $(0,q)$ along $C$, and $\mathrm{B}^{p,q}$ is the component of degree $p$ along $\Sigma$ and of degree $(1,q)$ along $C$. Defining $\D_0 \coloneqq \d_{\Sigma}+\bar{\partial}_{C}$, the classical BV action and the odd symplectic form are
\begin{gather}
    S_{\text{BV,g}} =  \int_M \langle \mathrm{B},\D_0\mathrm{A}+ \frac{1}{2}[\mathrm{A},\mathrm{A}] \rangle ,  \\
    \omega_{\text{g} }=  \int_{M}\left\langle\delta \mathrm{B}, \delta \mathrm{A}\right\rangle \;.
\end{gather}
A Lagrangian subspace $\mathcal{L}$ splits the BV fields into fields and antifields, with classical action $S|_{\mathcal{L}}$. Kapustin's variables correspond to 
\begin{equation}
    \mathcal{L}_{\text{g}} \coloneqq \{\mathrm{B}^{2,1}=\mathrm{B}^{1,1}=\mathrm{B}^{2,0}=\mathrm{B}^{1,0}=\mathrm{B}^{0,1}=\mathrm{A}^{2,1}=0\} \;.
\end{equation}
We then have
\begin{align}
    S_{\text{BV,g}}|_{\mathcal{L}_{\text{g}}} & =  \int_M \left\langle \mathrm{B}^{0,0},\d_{\Sigma }\mathrm{A}^{1,1}+\bar{\partial}_C\mathrm{A}^{2,0}+[\mathrm{A}^{1,0},\mathrm{A}^{1,1}] + [\mathrm{A}^{0,1},\mathrm{A}^{2,0}]\right\rangle \nonumber \\
                                              & = \int_M \left\langle \mathrm{B}^{0,0}, \D_{\Sigma}\mathrm{A}^{1,1}+\bar{\D}_C\mathrm{A}^{2,0}\right\rangle \;,
\end{align}
where
\begin{equation}
    \D_{\Sigma}\mathrm{A}^{1,1} \coloneqq \d_{\Sigma} \mathrm{A}^{1,1}+[\mathrm{A}^{1,0},\mathrm{A}^{1,1}], \ \ \bar{\D}_C \mathrm{A}^{2,0}\coloneqq \bar{\partial}_C\mathrm{A}^{2,0} + [\mathrm{A}^{0,1},\mathrm{A}^{2,0}] \;.
\end{equation}
Note that $\mathrm{B}^{0,0}$ is a $(1,0)$-form along $C$. Since $S_{\text{BV,g}}$ is linear in the antifields of $\mathcal{L}_{\text{g}}$ and $Q_t$ acts as $Q_{\mathrm{BV}}$ (\cref{app:twist_matter}), the two BV theories coincide.

Comparing this restricted BV action with $S_0$, i.e., the first term in \eqref{twisted_action}, we see that they agree under the identification \eqref{BF_identify} given in \cref{app:twist_vector}. In this identification, $\mathrm{B}^{0,0}$ corresponds to $4i\Lambda_z\,\d z$, $\mathrm{A}^{1,1}+\mathrm{A}^{2,0}$ to $i\xi$, and $\mathrm{A}^{1,0}+\mathrm{A}^{0,1}$ to the $Q_t$-closed components of $i\mathcal{A}$.

We conclude that the Kapustin-twisted $\mathcal{N}=2$ SYM theory is perturbatively equivalent to HT BF theory.

\subsection{Coupling to Matter}\label{sec:HTtwist_matter}
We can repeat the analysis for the HT twist of hypermultiplets in $R\oplus R^\vee$ coupled to the gauge fields. In addition to \eqref{susytwist_0}, we twist the matter fields by a $\mathrm{U}(1)$ flavor symmetry so that they have integer spin. The component fields, their $Q_t$-variations and the twisted matter action $S_{\mathrm{m}}$ are given in \cref{app:twist_matter}.

\paragraph{Equivalence to BF-$\beta\gamma$ system.} The twisted hypermultiplets are perturbatively equivalent to a $\beta\gamma$ system coupled to BF theory. The matter superfields are
\begin{equation}
    \beta\in \Omega^\bullet(\Sigma) \hat{\otimes} \Omega^{1,\bullet}(C,R^{\vee})[2], \ \ \ \gamma\in \Omega^{\bullet}(\Sigma)\hat{\otimes} \Omega^{0,\bullet}(C,R) \;,
\end{equation}
with action and symplectic form
\begin{gather}
    S_{\text{BV,m}} = \int_M \langle \beta, (\D_0+\mathrm{A})  \gamma\rangle, \label{BVaction_matter}\\
    \omega_{\text{m}} = \int_M \langle\delta \beta,\delta \gamma\rangle \;.
\end{gather}
The degree shifts are such that the action has degree $0$ and the symplectic form has degree $-1$, as for the vector multiplet, and such that the zero-form component of $\gamma$ and the $(1,0)$-form component of $\beta$ are bosonic. We take the Lagrangian subspace $\mathcal{L}_{\text{m}}$ to be
\begin{equation}
    \mathcal{L}_{\text{m}} \coloneqq \{ \beta^{2,1}=\beta^{1,1}=\beta^{2,0}=\gamma^{1,1}=\gamma^{2,0}=\gamma^{2,1}=0\} \;.
\end{equation}
We can then identify $\beta$ and $\gamma$ with combinations of the twisted hypermultiplet fields, as in \eqref{matter_identify} of \cref{app:twist_matter}.
With the identifications \eqref{BF_identify} and \eqref{matter_identify}, the restricted BV action \eqref{BVaction_matter} reproduces the matter action \eqref{Kapustin_matter_action} term by term. The seven terms of \eqref{Kapustin_matter_action} arise from $\langle\beta^{0,1},(\D\gamma)^{2,0}\rangle$, $\langle\beta^{1,0},(\D\gamma)^{1,1}\rangle$ and $\langle\beta^{0,0},(\mathrm{A}\gamma)^{2,1}\rangle$, where $\D=\D_0+\mathrm{A}$. Matching their coefficients fixes the normalizations in \eqref{matter_identify} up to the trivial rescaling $\beta\to c\beta$, $\gamma\to c^{-1}\gamma$. Moreover, $Q_t$ coincides with the BV differential $Q_{\mathrm{BV}}\coloneqq\{S_{\mathrm{BV,g}}+S_{\mathrm{BV,m}},\,\cdot\,\}$ on $\mathcal{L}_{\mathrm{g}}\cap\mathcal{L}_{\mathrm{m}}$; see \cref{app:twist_matter}.

\section{Wilson Lines in Four-Dimensional Holomorphic-Topological BF Theory}\label{sec:lines}
We have seen that the Kapustin twist of the pure 4d $\mathcal{N}=2$ SYM theory is perturbatively equivalent to the 4d HT BF theory. In this section we study this theory in more detail. From now on, we instead use the splitting $\mathcal{L}'_{\text{g}}\coloneqq\{\mathrm{A}^{p,q}=\mathrm{B}^{p,q}=0\ \text{for}\ p+q\geq 2\}$ of the same BV theory. We also omit the ghosts, and write the action as
\begin{gather}
    S = \frac{1}{2\pi}\int \d z\wedge  \langle B , F(A)\rangle \;,    \label{BF_action}\\
    A\in\mathfrak{g}\otimes \Omega^1(M)/\d z, \ \ B\in \mathfrak{g}^\vee \otimes \Omega^{1}(M)/\d z\nonumber \;.
\end{gather}
Here we normalize the action as in \cite{Costello:2017dso}, so that the propagator below agrees with theirs; in \cref{sec:HTtwist} the overall normalization was left implicit.
The BF action \eqref{BF_action} has two independent gauge symmetries,
\begin{gather}
    A \to A + \d_A \alpha, \  \ \ B \to B + [B,\alpha]+ \d_A \tilde{\alpha} \;, \label{Gauge_trans}\\
    \alpha \in \Omega^{0}(M ,\mathfrak{g}), \ \  \tilde{\alpha}\in \Omega^0(M,\mathfrak{g}^{\vee}) \nonumber \;.
\end{gather}

We can reorganize this theory
in terms of the non-semisimple Lie algebra $\mathfrak{d}= \mathfrak{g}\ltimes \mathfrak{g}^\vee$. We introduce bases $\{t^a\}$ and $\{s^a\}$ of $\mathfrak{g}$ and $\mathfrak{g}^\vee$, respectively, with commutation relations
\begin{gather}
    [t^a,t^b] = f^{ab}{}_{c} t^c , \quad [t^a,s^b] = f^{ab}{}_{c} s^c , \quad
    [s^a,s^b]=0 \;.\label{cotangent_commutation}
\end{gather}
Here $f^{ab}{}_{c}$ are the structure constants of $\mathfrak{g}$, and indices are raised and lowered with the invariant bilinear form $(\ ,\ )$ on $\mathfrak{g}$, normalized so that long roots have length squared $2$. This algebra $\mathfrak{d}$ is also called the \textit{Takiff algebra} \cite{takiff1971rings}. Being non-semisimple, it admits finite-dimensional representations that are reducible but indecomposable. Using the form $(\ ,\ )$ to identify $\mathfrak{g}^{\vee}\cong \mathfrak{g}$, one sees that $\mathfrak{d}\cong \mathfrak{g}[\epsilon]/(\epsilon^2)$ under the identification
\[
    ( x , y^{\vee})  \sim   (x + \epsilon y) \;,
\]
for $( x , y^{\vee})\in \mathfrak{g}\ltimes \mathfrak{g}^{\vee} $ and $(x+\epsilon y)\in \mathfrak{g}[\epsilon]/(\epsilon^2)$. We briefly review the Takiff algebra and its representation theory in \cref{app:Takiff}.

In this section we take $\mathfrak{g}$ to be simple, as in \cite{Costello:2017dso}. In \cref{sec:yangian} we also consider $\mathfrak{g}=\mathfrak{gl}_N$. With the trace form, $\mathfrak{gl}_N[\epsilon]/(\epsilon^2)=\mathfrak{sl}_N[\epsilon]/(\epsilon^2)\oplus\mathfrak{gl}_1[\epsilon]/(\epsilon^2)$ is an orthogonal direct sum of Lie algebras, and the BF theory splits into the BF theory for $\mathfrak{sl}_N$ and a free abelian BF theory for $\mathfrak{gl}_1$. The abelian factor has no cubic vertex and its Killing form vanishes, so it does not contribute to the framing anomaly of \cref{sec:framing}. On the other hand, the center of $\mathfrak{gl}_N^\vee$ need not act nilpotently on a finite-dimensional module, so statements that rely on this nilpotency, such as the truncation of \cref{sec:Rmatrix}, have to be checked separately for $\mathfrak{gl}_N$; see the discussion there.

Combining the one-form fields $A$ and $B$ into a single field $\mathbf{A} = A+B \in \mathfrak{d}\otimes \Omega^1(M)/\d z$, one sees that \eqref{BF_action} is the 4d HT Chern-Simons action for $\mathbf{A}$. The gauge transformations \eqref{Gauge_trans} also combine into $\mathbf{A} \to \mathbf{A} + \d_{\mathbf{A}}\boldsymbol{\alpha}$ with $\boldsymbol{\alpha}\in \Omega^0(M,\mathfrak{d})$. Hence the perturbative line operators in the twisted 4d $\mathcal{N}=2$ theory are expected to be controlled by the cotangent Yangian $Y_\hbar(\mathfrak{d})$, a deformation of $U(\mathfrak{d}[[z]])$, in the same way as in \cite{Costello:2013zra,Costello:2017dso}. We will verify this expectation by a perturbative analysis of the BF theory and the line operators therein.

\subsection{Basic Setup of Perturbation Theory}

A mathematical treatment of the cotangent Yangian $Y_\hbar(\mathfrak{d})$ was given in \cite{Abedin:2024cqs}. A related analysis of 3d BF theory can be found in \cite{Aamand:2023ewa}, and two-dimensional field theories with holomorphic integrability were constructed from defects in 4d holomorphic BF theory in \cite{Cole:2025zmq}. The quantization of holomorphic-topological theories in the BV formalism was studied in \cite{Gwilliam:2021zkv}, where it was shown that the quantization of the bulk theory in holomorphic-topological gauge is one-loop exact.

\begin{figure}[htbp]
    \centering
\begin{tikzpicture}[x=1cm,y=1cm,line width=0.75pt,
    arrow at/.style={pos=#1,sloped,allow upside down},
    tip/.pic={\pgfarrowdraw{Straight Barb[length=2mm,width=2mm]}}]

\begin{scope}[shift={(0,0)}]
    \draw (0,0) -- (3.1,0) pic[arrow at=0.55]{tip};
    \node[above=2pt] at (0,0)   {$A_{a}(x_{1},z_{1})$};
    \node[above=2pt] at (3.1,0) {$B^{b}(x_{2},z_{2})$};
    \node[right] at (3.95,0) {$=P_{a}{}^{b}(x_{12},z_{12})$};
\end{scope}

\begin{scope}[shift={(10.4,0)}]
    \coordinate (V) at (0,0);
    \draw (-2.1,0) -- (V)       pic[arrow at=0.55]{tip};
    \draw (V) -- (35:2.1)       pic[arrow at=0.55]{tip};
    \draw (V) -- (-35:2.1)      pic[arrow at=0.55]{tip};
    \node[left]  at (-2.1,0)  {$B^{a}$};
    \node[right] at (35:2.1)  {$A_{b}$};
    \node[right] at (-35:2.1) {$A_{c}$};
    \node[right] at (2.35,0)  {$=f_{a}{}^{bc}$};
\end{scope}

\end{tikzpicture}
    \caption{Feynman rules for 4d holomorphic-topological BF theory. Propagators are directed from $A$ to $B$, so at each vertex the $B$-leg is incoming and the $A$-legs are outgoing. For the anomaly diagrams below, only one representative orientation is shown.}
    \label{FeynmanRules_BF}
\end{figure}
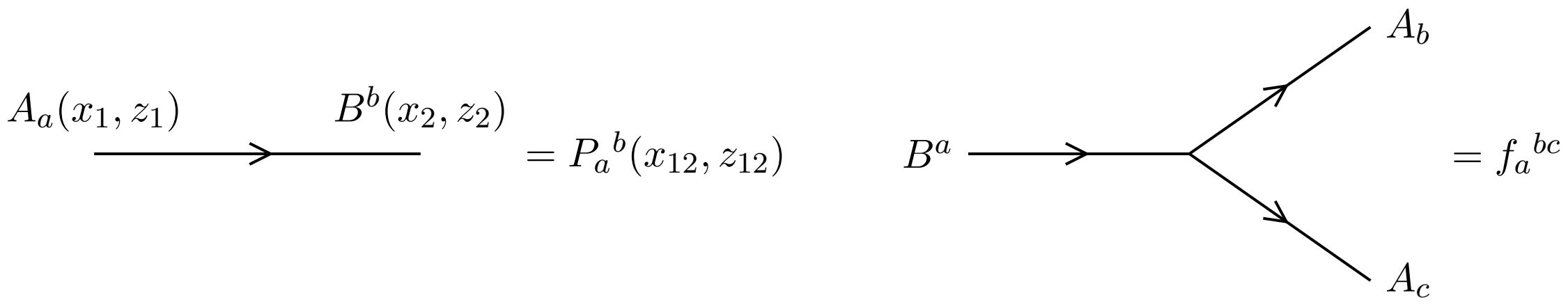

Perturbation theory for this BF theory is similar to that of 4d Chern-Simons theory. The main difference is the split structure of the color factors, which we make manifest using directed Feynman diagrams, as in \cref{FeynmanRules_BF}.

The propagator $P_{a}{}^{b}$ is a two-form satisfying
\begin{equation}
    \frac{i}{2\pi}\,\d z \wedge \d P_{a}{}^{b}(x,y,z) = \delta_a{}^b \delta^2(x,y)\delta^2(z) \;.
\end{equation}
The propagator is defined up to $P \sim P+\d\lambda$, and we choose it to be compatible with the boundary conditions. The simplest case is $C=\mathbb{C}$, $\Sigma=\mathbb{R}^2$, with the boundary condition that both $A$ and $B$ vanish as $x^2+y^2+|z|^2\to\infty$. In this case we take the Lorenz gauge
\begin{equation}
    (\partial_x\iota_{\partial_x}+\partial_y\iota_{\partial_y}+4\partial_z\iota_{\partial_{\bar{z}}})P_{a}{}^{b}(x,y,z)=0 \;,
\end{equation}
which is solved by
\begin{equation}
    P_{a}{}^{b}(x,y,z) = \frac{\delta_a{}^b}{2\pi}\,\frac{x\d y\wedge \d \bar{z}-y\d x\wedge\d \bar{z}+2\bar{z}\d x\wedge \d y}{(x^2+y^2+|z|^2)^2} \;,
\end{equation}
where we follow the normalization of \cite{Costello:2017dso}.
When $\Sigma\times C$ has a non-trivial boundary, we need a gauge compatible with the boundary conditions. An example is $C=\mathbb{CP}^1 \backslash \{0,\infty\}$ with boundary conditions given by a Manin triple, which we discuss in \cref{sec:trig}.

\subsection{Universal Line Operators and Anomaly Cancellation}\label{sec:anomaly}
As in 4d Chern-Simons theory, the universal line defect along $\gamma_z= \gamma\times \{z\}$ in the 4d HT BF theory is a generalized Wilson line
\begin{equation}
    W_{\gamma_z} = \text{P}\exp \int_{\gamma_z} \sum_{n} \frac{1}{n!}(\partial_z^n A_a t^a[n] + \partial_z^n B_a s^{a}[n]) \;,
\end{equation}
where $\text{P}$ denotes path ordering along $\gamma$. At tree level, $\{t^a[n]\}$ and $\{s^{a}[n]\}$ form a basis of the formal current algebra $\mathfrak{d}[[z]] = \mathfrak{g}[[z]]\ltimes \mathfrak{g}^\vee[[z]]$, with commutation relations
\begin{equation}
    \begin{gathered}
        [t^a[n],s^{b}[m]] = f^{ab}{}_{c}s^{c}[n+m] , \ \ [t^a[n],t^b[m]] = f^{ab}{}_{c} t^c[n+m], \\ [s^{a}[n],s^{b}[m]] =0,
    \end{gathered}
    \ \ \  ( \text{mod} \ \hbar) \;.
\end{equation}
From the 4d gauge theory point of view, these commutation relations follow from the cancellation of perturbative anomalies at tree level.
\bigskip

Loop corrections require more care. The general form of possible anomalies was analyzed in section 8 of \cite{Costello:2017dso}, where it was shown that, for a finite-dimensional representation $V$ of a Lie algebra $\mathfrak{g}$,\footnote{In general, $V$ is a representation of $\mathfrak{g}[[z]]$, but here we only consider the case where $V$ is a representation of $\mathfrak{g}$ itself.} the anomalies in quantizing a classical Wilson line in $V$ are classified by the second Chevalley-Eilenberg cohomology
\begin{equation}
    H^2(\mathfrak{g}[[z]],\mathrm{End}(V)) \;. \label{Anomaly_Coh}
\end{equation}
This cohomology carries an additional grading by the weight in $z$. Since the theory is invariant under the scaling $z\to \lambda z$, $\hbar\to \lambda\hbar$, the degree in $z$ can be identified with the loop order of the anomaly.

Since $\mathfrak{d}$ is not semisimple, the cohomological arguments of \cite{Costello:2017dso} for the vanishing of one-loop anomalies do not apply. We present the cohomological analysis in \cref{app:cohomology}.

\begin{figure}[htbp]
    \centering
\begin{tikzpicture}[x=1cm,y=1cm,line width=0.75pt,
    arrow at/.style={pos=#1,sloped,allow upside down},
    tip/.pic={\pgfarrowdraw{Straight Barb[length=1.7mm,width=1.8mm]}},
    wilson/.style={dash pattern=on 6pt off 4pt}]

\begin{scope}[shift={(0,0)}]
    \draw[wilson] (-1.4,-1.8) -- (-1.4,1.8);
    \draw (-1.4, 1.5) -- (0, 1.5)   pic[arrow at=0.58]{tip};
    \draw (0, 1.5)    -- (0,-1.5)   pic[arrow at=0.54]{tip};
    \draw (0,-1.5)    -- (-1.4,-1.5) pic[arrow at=0.58]{tip};
    \draw (0, 1.5) -- (1.4, 1.5)    pic[arrow at=0.58]{tip};
    \draw (0,-1.5) -- (1.4,-1.5)    pic[arrow at=0.58]{tip};
\end{scope}

\begin{scope}[shift={(4.6,0)}]
    \def\rad{0.6}
    \draw[wilson] (-1.5,-1.8) -- (-1.5,1.8);
    \draw (-\rad,0) -- (-1.5,0) pic[arrow at=0.62]{tip};
    \draw (180:\rad) arc[start angle=180,end angle=50,radius=\rad]  pic[arrow at=0.58,rotate=8]{tip};
    \draw (50:\rad)  arc[start angle=50,end angle=-50,radius=\rad]  pic[arrow at=0.60,rotate=8]{tip};
    \draw (-50:\rad) arc[start angle=-50,end angle=-180,radius=\rad] pic[arrow at=0.58,rotate=8]{tip};
    \draw (50:\rad)  -- (1.4, 1.6) pic[arrow at=0.58]{tip};
    \draw (-50:\rad) -- (1.4,-1.6) pic[arrow at=0.58]{tip};
\end{scope}

\begin{scope}[shift={(9.2,0)}]
    \draw[wilson] (-1.4,-1.8) -- (-1.4,1.8);
    \draw (-1.4,1.5) -- (-0.5,0)   pic[arrow at=0.56]{tip};
    \draw (-0.5,0)   -- (-1.4,-1.5) pic[arrow at=0.56]{tip};
    \draw (-0.5,0)   -- (0.5,0)    pic[arrow at=0.60]{tip};
    \draw (0.5,0) -- (1.4, 1.5) pic[arrow at=0.56]{tip};
    \draw (0.5,0) -- (1.4,-1.5) pic[arrow at=0.56]{tip};
\end{scope}

\end{tikzpicture}
    \caption{Diagrams that can contribute to one-loop anomalies.}
    \label{fig_1_loop_anomaly}
\end{figure}
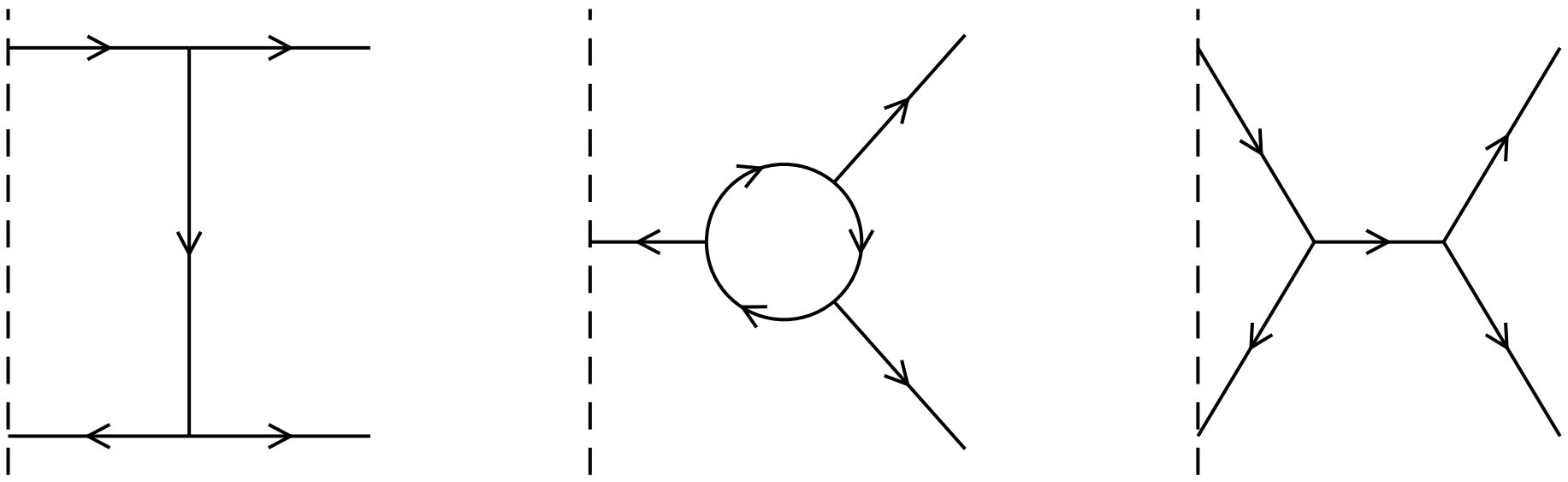

\paragraph{One-loop anomalies.} One-loop anomalies are classified by
\begin{equation}
    H^2_{(1)}(\mathfrak{d}[[z]],\End(V))\cong H^1(\mathfrak{d},\Hom(\mathfrak{d},\End(V))) \;.
\end{equation}
Only three diagram topologies can contribute to this anomaly; they are shown in \cref{fig_1_loop_anomaly}. We now argue that they all vanish.

The second diagram vanishes by a reflection argument as in \cite[Thm.~5.1]{Gwilliam:2021zkv}. Note that, under the reflection $(x,y,z)\mapsto (x,-y,z)$, every propagator is odd and every bulk integration over $\mathbb{R}^4$ changes orientation, so a diagram with $E$ propagators and $V$ bulk vertices equals $(-1)^{E+V}$ times itself. At one loop, we have $E-V=1$ and hence the diagram vanishes. The third diagram vanishes because it has a bulk vertex connected to the Wilson line by two propagators, and the wedge product of the corresponding propagator two-forms vanishes.\footnote{See section 8.3.4 of \cite{Costello:2017dso}.}

To show that the first diagram in \cref{fig_1_loop_anomaly} vanishes, we compute its gauge variation explicitly. Denote the insertion points on the Wilson line by $p_1,p_2$, the bulk vertices by $v_1,v_2$, and let $\mathfrak{D}_{\varrho}= \{|p_2-p_1|\geq \varrho\}$. Omitting color factors and an overall sign, and leaving the integration over $v_1,v_2$ implicit, the integral is
\begin{equation}
    I_{\varrho} = \int_{\mathfrak{D}_{\varrho}} \d z_1 \wedge \d z_2\wedge P(p_1,v_1)\wedge A_1(v_1)\wedge P(v_1,v_2)\wedge A_2(v_2)\wedge P(v_2,p_2) \;.
\end{equation}
We consider the gauge variation obtained by replacing $A_1\mapsto \d c$; the variation of $A_2$ is treated in the same way. After integration by parts, it splits into two parts:
\begin{equation}
    \delta I_{\varrho} = \int_{\partial \mathfrak{D}_{\varrho}} \d z_1\wedge \d z_2\wedge c(v_1)P(p_1,v_1)\wedge P(v_1,v_2)\wedge A_2(v_2)\wedge P(v_2,p_2)+ \int_{\mathfrak{D}_{\varrho}}(\cdots) \;, \label{1_loop_anomaly_Feynmanint}
\end{equation}
where the integral over $\mathfrak{D}_{\varrho}$ contains the terms in which $\d$ acts on one of the propagators. These correspond to diagrams obtained from the first diagram by contracting one of the propagators to a point. All such diagrams vanish, since they contain at least one bulk vertex connected to the Wilson line by two propagators. Hence we only need the integral over $\partial \mathfrak{D}_{\varrho}$, which also vanishes, as shown in \cref{app:Feynman}.

In summary, a straight Wilson line coupled to the bulk gauge fields in this theory has no one-loop anomaly.

\paragraph{Two-loop anomalies.} Two-loop anomalies are classified by
the $\mathfrak{d}$-invariant subspace of the quotient
\begin{equation}
    H^2_{(2)}(\mathfrak{d}[[z]],\End(V))\cong \left(\frac{\Hom(\wedge^2\mathfrak{d},\End(V))}{\{\lambda \circ [,]  \  |\  \lambda\in\Hom(\mathfrak{d},\End(V))\}} \right)^{\mathfrak{d}} \;. \label{coh_2_loop_anomaly}
\end{equation}

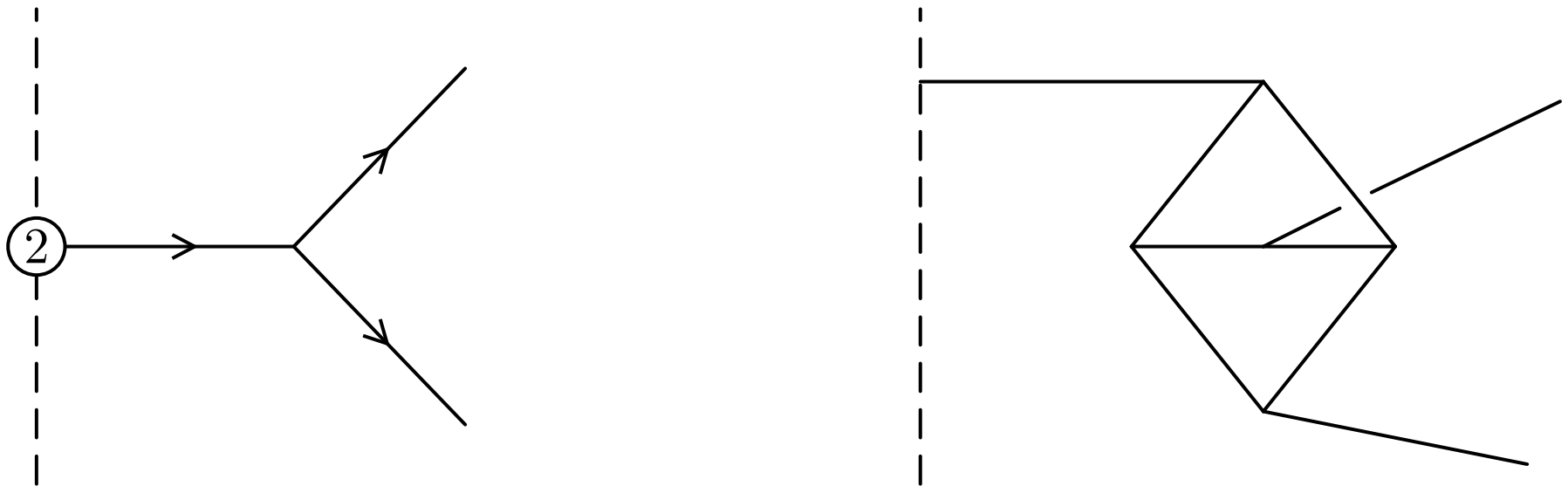
\begin{figure}[htbp]
    \centering
\begin{tikzpicture}[x=1cm,y=1cm,line width=0.75pt,line cap=round,line join=round,
    arrow at/.style={pos=#1,sloped,allow upside down},
    tip/.pic={\pgfarrowdraw{Straight Barb[length=1.7mm,width=1.8mm]}},
    wilson/.style={dash pattern=on 6pt off 4pt},
    ct/.style={draw,circle,inner sep=1.2pt,fill=white}]

\begin{scope}[shift={(0,0)}]
    \draw[wilson] (-1.5,-1.8) -- (-1.5,1.8);
    \node[ct] (ct2) at (-1.5,0) {$2$};
    \coordinate (V) at (0.45,0);
    \draw (ct2.east) -- (V)     pic[arrow at=0.58]{tip};
    \draw (V) -- (1.75, 1.35)   pic[arrow at=0.56]{tip};
    \draw (V) -- (1.75,-1.35)   pic[arrow at=0.56]{tip};
\end{scope}

\begin{scope}[shift={(6.8,0)}]
    \draw[wilson] (-1.6,-1.8) -- (-1.6,1.8);
    \coordinate (B1) at (0.0, 0.0);
    \coordinate (B2) at (1.0, 1.25);
    \coordinate (B3) at (1.0, 0.0);
    \coordinate (B4) at (1.0,-1.25);
    \coordinate (B5) at (2.0, 0.0);
    \draw (-1.6,1.25) -- (B2);
    \draw (B1) -- (B2) (B1) -- (B3) (B1) -- (B4);
    \draw (B5) -- (B2) (B5) -- (B3) (B5) -- (B4);
    \draw (B3) -- (1.58,0.29);
    \draw (1.82,0.41) -- (3.25,1.10);
    \draw (B4) -- (3.0,-1.65);
\end{scope}

\end{tikzpicture}
    \caption{Two-loop diagrams with one insertion on the Wilson line (dashed). The vertex labeled $2$ denotes a coupling to the Wilson line through a two-loop counterterm. Only the first diagram can contribute to the anomaly, since the second cannot be directed.}
    \label{fig_2_loop_1insertion}
\end{figure}

First, consider diagrams with only one insertion on the Wilson line.\footnote{These diagrams were excluded by cohomological arguments in \cite{Costello:2017dso}. Those arguments rely on the semisimplicity of the Lie algebra and do not apply to the Takiff case.} 
Since every propagator has one $B$-end and every bulk vertex has one $B$-leg, a two-loop diagram with $E-V=2$ needs at least two $\mathfrak{g}^{\vee}$-insertions on the line (otherwise it cannot be made directed).  Diagrams with a one-loop counterterm have $E-V=1$ and vanish by the reflection argument above. Therefore, only the first diagram in \cref{fig_2_loop_1insertion} can contribute.

\begin{figure}[htbp]
    \centering
    \scalebox{0.85}{
\begin{tikzpicture}[line width=0.6pt,
    arrow at/.style={pos=#1,sloped,allow upside down},
    tip/.pic={\pgfarrowdraw{Straight Barb[length=1.4mm,width=1.6mm]}},
    wilson/.style={dashed},
    ct/.style={draw,circle,fill=white,inner sep=1pt,font=\footnotesize}]

\begin{scope}[shift={(0,0)},scale=0.7]
    \draw[wilson] (0,2.7) -- (0,-2.7);
    \draw (0,0) -- (2.2,0) pic[arrow at=0.55]{tip};
    \draw (0:2.2)   arc[start angle=0,end angle=40,radius=2.2]    pic[arrow at=0.60]{tip};
    \draw (40:2.2)  arc[start angle=40,end angle=90,radius=2.2]   pic[arrow at=0.58]{tip};
    \draw (0:2.2)   arc[start angle=0,end angle=-40,radius=2.2]   pic[arrow at=0.60]{tip};
    \draw (-40:2.2) arc[start angle=-40,end angle=-90,radius=2.2] pic[arrow at=0.58]{tip};
    \draw (40:2.2)  -- (40:3.4)  pic[arrow at=0.62]{tip};
    \draw (-40:2.2) -- (-40:3.4) pic[arrow at=0.62]{tip};
    \node at (1,-3.3) {(A1)};
\end{scope}

\begin{scope}[shift={(4,0)},scale=0.7]
    \draw[wilson] (0,2.7) -- (0,-2.7);
    \draw (0,0) -- (2.2,0) pic[arrow at=0.55]{tip};
    \draw (0:2.2)  arc[start angle=0,end angle=30,radius=2.2]   pic[arrow at=0.62]{tip};
    \draw (30:2.2) arc[start angle=30,end angle=60,radius=2.2]  pic[arrow at=0.62]{tip};
    \draw (60:2.2) arc[start angle=60,end angle=90,radius=2.2]  pic[arrow at=0.62]{tip};
    \draw (0:2.2)  arc[start angle=0,end angle=-90,radius=2.2]  pic[arrow at=0.55]{tip};
    \draw (30:2.2) -- (30:3.4) pic[arrow at=0.62]{tip};
    \draw (60:2.2) -- (60:3.4) pic[arrow at=0.62]{tip};
    \node at (1,-3.3) {(A2)};
\end{scope}

\begin{scope}[shift={(8.6,0)},scale=0.7]
    \draw[wilson] (0,2.7) -- (0,-2.7);
    \draw (0,1.5) to[out=0,in=90] pic[arrow at=0.55]{tip} (1.2,0.6);
    \draw (1.2,0.6) to[out=270,in=0] pic[arrow at=0.60]{tip} (0,-0.3);
    \draw (1.2,0.6) -- (2.3,0.6) pic[arrow at=0.62]{tip};
    \draw (0,0.3) to[out=180,in=90] pic[arrow at=0.55]{tip} (-1.2,-0.6);
    \draw (-1.2,-0.6) to[out=270,in=180] pic[arrow at=0.60]{tip} (0,-1.5);
    \draw (-1.2,-0.6) -- (-2.3,-0.6) pic[arrow at=0.62]{tip};
    \node at (0,-3.3) {(B)};
\end{scope}

\begin{scope}[shift={(13.2,0)},scale=0.7]
    \draw[wilson] (-2.6,2.7) -- (-2.6,-2.7);
    \draw (230:1)  arc[start angle=230,end angle=130,radius=1]  pic[arrow at=0.60,rotate=6]{tip};
    \draw (130:1)  arc[start angle=130,end angle=30,radius=1]   pic[arrow at=0.60,rotate=6]{tip};
    \draw (30:1)   arc[start angle=30,end angle=-30,radius=1]   pic[arrow at=0.64,rotate=6]{tip};
    \draw (-30:1)  arc[start angle=-30,end angle=-130,radius=1] pic[arrow at=0.60,rotate=6]{tip};
    \draw (130:1) to[out=130,in=0] pic[arrow at=0.60]{tip} (-2.6,1.5);
    \draw (230:1) to[out=230,in=0] pic[arrow at=0.60]{tip} (-2.6,-1.5);
    \draw (30:1)  -- (30:2.2)  pic[arrow at=0.62]{tip};
    \draw (-30:1) -- (-30:2.2) pic[arrow at=0.62]{tip};
    \node at (-0.8,-3.3) {(C1)};
\end{scope}

\begin{scope}[shift={(1.82,-5.6)},scale=0.7]
    \draw[wilson] (-2.6,2.7) -- (-2.6,-2.7);
    \draw (230:1) arc[start angle=230,end angle=130,radius=1]  pic[arrow at=0.60,rotate=6]{tip};
    \draw (130:1) arc[start angle=130,end angle=-130,radius=1] pic[arrow at=0.53,rotate=6]{tip};
    \draw (130:1) to[out=115,in=0]
        coordinate[pos=0.34] (e1) coordinate[pos=0.67] (e2)
        pic[arrow at=0.24]{tip} pic[arrow at=0.57]{tip} pic[arrow at=0.89]{tip} (-2.6,1.8);
    \draw (230:1) to[out=230,in=0] pic[arrow at=0.60]{tip} (-2.6,-1.5);
    \draw (e1) -- ++(60:1.15) pic[arrow at=0.62]{tip};
    \draw (e2) -- ++(82:1.15) pic[arrow at=0.62]{tip};
    \node at (-0.8,-3.3) {(C2)};
\end{scope}

\begin{scope}[shift={(5.6,-5.6)},scale=0.7]
    \draw[wilson] (-2.6,2.7) -- (-2.6,-2.7);
    \draw (230:1) arc[start angle=230,end angle=180,radius=1]  pic[arrow at=0.66,rotate=6]{tip};
    \draw (180:1) arc[start angle=180,end angle=130,radius=1]  pic[arrow at=0.66,rotate=6]{tip};
    \draw (130:1) arc[start angle=130,end angle=0,radius=1]    pic[arrow at=0.57,rotate=6]{tip};
    \draw (0:1)   arc[start angle=0,end angle=-130,radius=1]   pic[arrow at=0.57,rotate=6]{tip};
    \draw (130:1) to[out=130,in=0] pic[arrow at=0.60]{tip} (-2.6,1.5);
    \draw (230:1) to[out=230,in=0] pic[arrow at=0.60]{tip} (-2.6,-1.5);
    \draw (0:1)   -- (0:2.2) pic[arrow at=0.62]{tip};
    \draw (180:1) -- (0.15,0)   pic[arrow at=0.62]{tip};
    \node at (-0.8,-3.3) {(C3)};
\end{scope}

\begin{scope}[shift={(9.7,-5.6)},scale=0.7]
    \draw[wilson] (-2.6,2.7) -- (-2.6,-2.7);
    \draw (230:1) arc[start angle=230,end angle=130,radius=1]  pic[arrow at=0.60,rotate=6]{tip};
    \draw (130:1) arc[start angle=130,end angle=-130,radius=1] pic[arrow at=0.53,rotate=6]{tip};
    \draw (130:1) to[out=130,in=0] coordinate[pos=0.5] (e1)
        pic[arrow at=0.35]{tip} pic[arrow at=0.84]{tip} (-2.6,1.5);
    \draw (230:1) to[out=230,in=0] coordinate[pos=0.5] (e2)
        pic[arrow at=0.35]{tip} pic[arrow at=0.84]{tip} (-2.6,-1.5);
    \draw (e1) -- ++(75:1.15)  pic[arrow at=0.62]{tip};
    \draw (e2) -- ++(-75:1.15) pic[arrow at=0.62]{tip};
    \node at (-0.8,-3.3) {(C4)};
\end{scope}

\begin{scope}[shift={(13.2,-5.6)},scale=0.7]
    \draw[wilson] (-2.6,2.7) -- (-2.6,-2.7);
    \draw (230:1) arc[start angle=230,end angle=130,radius=1] pic[arrow at=0.60,rotate=6]{tip};
    \draw (130:1) arc[start angle=130,end angle=0,radius=1]   pic[arrow at=0.57,rotate=6]{tip};
    \draw (0:1)   arc[start angle=0,end angle=-130,radius=1]  pic[arrow at=0.57,rotate=6]{tip};
    \draw (130:1) to[out=130,in=0] coordinate[pos=0.5] (e1)
        pic[arrow at=0.35]{tip} pic[arrow at=0.84]{tip} (-2.6,1.5);
    \draw (230:1) to[out=230,in=0] pic[arrow at=0.60]{tip} (-2.6,-1.5);
    \draw (e1)  -- ++(75:1.15) pic[arrow at=0.62]{tip};
    \draw (0:1) -- (0:2.2)     pic[arrow at=0.62]{tip};
    \node at (-0.8,-3.3) {(C5)};
\end{scope}

\begin{scope}[shift={(4,-11.2)},scale=0.7]
    \draw[wilson] (0,2.7) -- (0,-2.7);
    \draw (0,1.3) to[out=0,in=90] pic[arrow at=0.55]{tip} (1.4,0);
    \draw (1.4,0) to[out=270,in=0] pic[arrow at=0.58]{tip} (0,-1.3);
    \draw (1.4,0) -- (2.6,0) pic[arrow at=0.62]{tip};
    \node[ct] (c) at (0,0) {$1$};
    \draw (c.west) -- (-1.6,0) pic[arrow at=0.62]{tip};
    \node at (0.5,-3.3) {(D1)};
\end{scope}

\begin{scope}[shift={(8.6,-11.2)},scale=0.7]
    \draw[wilson] (0,2.7) -- (0,-2.9);
    \draw (90:2.2)  arc[start angle=90,end angle=40,radius=2.2]   pic[arrow at=0.58]{tip};
    \draw (40:2.2)  arc[start angle=40,end angle=-40,radius=2.2]  pic[arrow at=0.55]{tip};
    \draw (-40:2.2) arc[start angle=-40,end angle=-90,radius=2.2] pic[arrow at=0.50]{tip};
    \draw (40:2.2)  -- (40:3.4)  pic[arrow at=0.62]{tip};
    \draw (-40:2.2) -- (-40:3.4) pic[arrow at=0.62]{tip};
    \node[ct] at (0,-2.2) {$1$};
    \node at (1,-3.3) {(D2)};
\end{scope}

\end{tikzpicture}}
    \caption{Two-loop diagram topologies with two external lines and at least two insertions on the Wilson line (dashed), reproduced from Figure 27 of \cite{Costello:2017dso}. Vertices labeled $1$ denote couplings to the Wilson line through a one-loop counterterm. Each diagram has variants in which the order of the vertices on the Wilson line is permuted. In the BF theory, each propagator is directed as in \cref{FeynmanRules_BF}.}
    \label{fig_2_loop_CWY}
\end{figure}
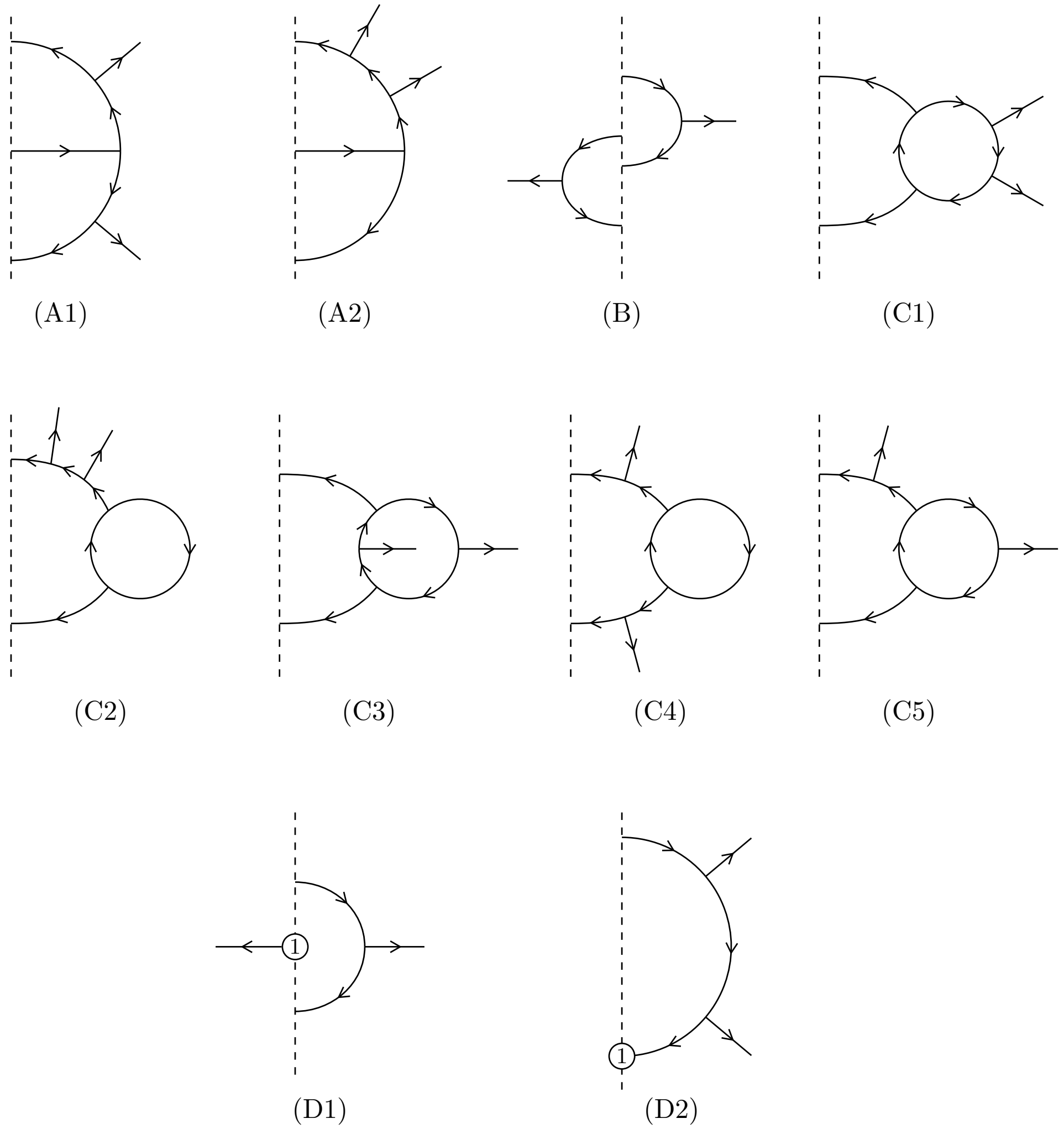

Next, we consider diagrams with at least two insertions on the Wilson line, as in section 8.3 of \cite{Costello:2017dso}. The possible topologies are shown in \cref{fig_2_loop_CWY}, which reproduces Figure 27 of \cite{Costello:2017dso} with the same labels. They fall into four classes:
\begin{itemize}
    \item (A1), (A2): a propagator with both ends on the Wilson line, together with a third propagator joining a bulk vertex on it to the Wilson line. The two external lines are attached on different sides (A1) or on the same side (A2) of this bulk vertex.
    \item (B), (D1): disconnected diagrams. In (B), each component is a bulk vertex attached to the Wilson line by two propagators and carrying one external line. In (D1), one component is of this form, and the other external line couples to the Wilson line through a one-loop counterterm.
    \item (C1)--(C5): an internal gauge loop connected to the Wilson line by two propagators. The two external lines are attached to the loop next to each other (C1) or separated by an attachment to the Wilson line (C3), both to the same connecting propagator (C2), one to each connecting propagator (C4), or one to a connecting propagator and one to the loop (C5).
    \item (D2): a propagator with both ends on the Wilson line, one of which couples through a one-loop counterterm, with both external lines attached to it.
\end{itemize}
The arguments of \cite{Costello:2017dso} for excluding these diagrams have to be re-examined in the Takiff case:
\begin{itemize}
    \item The diagrams of type (B) and (D1) still vanish, since the original argument only involves the propagator two-forms, which are the same here.
    \item The diagrams of type (C3) still vanish, since the original argument only uses the existence of a symmetric non-degenerate invariant pairing, which the Takiff algebra has.
    \item The diagrams of type (C4) vanish because the wedge product of the two propagators in their internal loop vanishes. 
    \item The diagrams of type (C5) do not vanish, but they also do not contribute to the anomaly. The color factor in their internal loop gives $\mathrm{tr}_{\mathfrak{d}}(\mathrm{ad}_x\mathrm{ad}_y\mathrm{ad}_z)$, which is proportional to $\mathsf{h}^{\vee}f_{xyz}$ for $x,y,z\in \mathfrak{g}$ and vanishes otherwise. As for $\Delta_{A1,A1'}$ below, the resulting color factor is symmetric under $a\leftrightarrow b$ and hence drops out of the anomaly.
    \item The color factors of diagrams of type (A2), (C1), (C2) and (D2) all have the form $f_{ab}{}^{c}\lambda_c$ for some matrices $\lambda_c:V\to V$. Thus these diagrams lie in the image of $(\lambda \circ [,]) : \wedge^2 \mathfrak{d}\to \End(V)$, and by \eqref{coh_2_loop_anomaly} their contributions to the anomaly are trivial, i.e., they can be canceled by a counterterm.
\end{itemize}

We are left with diagrams of type (A1) and their permutations, shown in \cref{2_loop_anomaly}. In the Takiff case, the diagrams (A1$'$) and (A1$''$) still give the same contribution to the anomaly as (A1). To see this, we compute the difference between the color factors of (A1) and (A1$'$). Let $\mathcal{B}$ be a basis of $\mathfrak{d}$, and write $x^\vee$ for the basis element dual to $x\in\mathcal{B}$ under the invariant pairing. For external legs $d_1,d_2\in \mathfrak{d}$, the difference is
\begin{equation}
    \Delta_{A1,A1'}(d_1,d_2) = \sum_{x,y,z\in \mathcal{B}}\langle \left[[d_1,x],y\right],[d_2,z]\rangle[\rho(x^{\vee}),\rho(y^{\vee})]\rho(z^{\vee}) \;.
\end{equation}
Using the properties of the Takiff algebra, one sees that this difference vanishes unless $d_1,d_2\in\mathfrak{g}\subset \mathfrak{d}$. For $d_1,d_2\in\mathfrak{g}$ we obtain
\begin{equation}
    \Delta_{A1,A1'}(t^a,t^b) = 2\mathsf{h}^{\vee} \sum_{c,d,e} f^{a}{}_{c}{}^{e}f^{b}{}_{ed}\,\rho(s^c)\rho(s^d) \;,
\end{equation}
where $\mathsf{h}^{\vee}$ is the dual Coxeter number of $\mathfrak{g}$. This expression is symmetric under $a\leftrightarrow b$, whereas the anomaly comes from the antisymmetric part of the color factor. Therefore, (A1) and (A1$'$) give the same contribution to the two-loop anomaly, and the same argument applies to (A1$''$).

\begin{figure}[htbp]
    \centering
\begin{tikzpicture}[x=1cm,y=1cm,line width=0.75pt,
    arrow at/.style={pos=#1,sloped,allow upside down},
    tip/.pic={\pgfarrowdraw{Straight Barb[length=1.7mm,width=1.8mm]}},
    wilson/.style={dash pattern=on 5pt off 3pt}]

\def\rad{1.6}   
\def\ang{45}    
\def\ext{0.85}  
\def\sx{0.75}   
\def\sh{0.8}    

\begin{scope}[shift={(0,0)}]
    \draw[wilson] (0,-1.85) -- (0,1.85);
    \draw (0,0) -- (\rad,0) pic[arrow at=0.55]{tip};
    \draw (0:\rad)     arc[start angle=0,end angle=\ang,radius=\rad]    pic[arrow at=0.57]{tip};
    \draw (\ang:\rad)  arc[start angle=\ang,end angle=90,radius=\rad]   pic[arrow at=0.57]{tip};
    \draw (0:\rad)     arc[start angle=0,end angle=-\ang,radius=\rad]   pic[arrow at=0.57]{tip};
    \draw (-\ang:\rad) arc[start angle=-\ang,end angle=-90,radius=\rad] pic[arrow at=0.57]{tip};
    \draw (\ang:\rad)  -- (\ang:{\rad+\ext})  pic[arrow at=0.60]{tip};
    \draw (-\ang:\rad) -- (-\ang:{\rad+\ext}) pic[arrow at=0.60]{tip};
    \node at (0.8,-2.35) {(A1)};
\end{scope}

\begin{scope}[shift={(4.6,0)}]
    \draw[wilson] (0,-1.85) -- (0,1.85);
    \draw (-90:\rad)  arc[start angle=-90,end angle=0,radius=\rad]   pic[arrow at=0.54]{tip};
    \draw (0:\rad)    arc[start angle=0,end angle=\ang,radius=\rad]  pic[arrow at=0.57]{tip};
    \draw (\ang:\rad) arc[start angle=\ang,end angle=90,radius=\rad] pic[arrow at=0.57]{tip};
    \draw (\rad,0)  -- (\sx,0) pic[arrow at=0.62]{tip};
    \draw (\sx,0) -- (0,0)   pic[arrow at=0.64]{tip};
    \draw (\ang:\rad) -- (\ang:{\rad+\ext}) pic[arrow at=0.60]{tip};
    \draw (\sx,0)   -- (\sx,\sh)        pic[arrow at=0.60]{tip};
    \node at (0.8,-2.35) {(A1$'$)};
\end{scope}

\begin{scope}[shift={(9.2,0)}]
    \draw[wilson] (0,-1.85) -- (0,1.85);
    \draw (90:\rad)    arc[start angle=90,end angle=0,radius=\rad]      pic[arrow at=0.54]{tip};
    \draw (0:\rad)     arc[start angle=0,end angle=-\ang,radius=\rad]   pic[arrow at=0.57]{tip};
    \draw (-\ang:\rad) arc[start angle=-\ang,end angle=-90,radius=\rad] pic[arrow at=0.57]{tip};
    \draw (\rad,0)  -- (\sx,0) pic[arrow at=0.62]{tip};
    \draw (\sx,0) -- (0,0)   pic[arrow at=0.64]{tip};
    \draw (-\ang:\rad) -- (-\ang:{\rad+\ext}) pic[arrow at=0.60]{tip};
    \draw (\sx,0)    -- (\sx,\sh)         pic[arrow at=0.60]{tip};
    \node at (0.8,-2.35) {(A1$''$)};
\end{scope}

\end{tikzpicture}
    \caption{Two-loop anomaly diagram of type (A1) and its two permutations.}
    \label{2_loop_anomaly}
\end{figure}
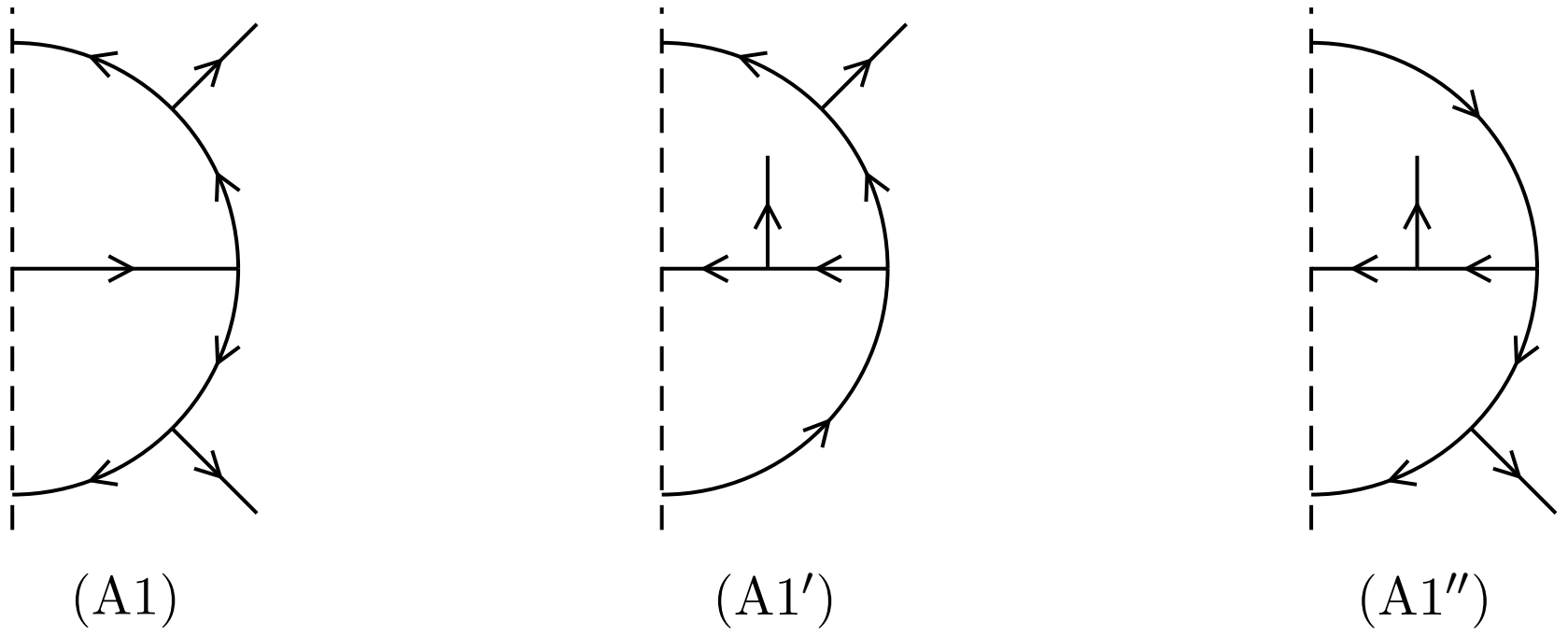

\begin{figure}[htbp]
    \centering
\begin{tikzpicture}[x=1cm,y=1cm,line width=0.75pt,line cap=round,line join=round,
    arrow at/.style={pos=#1,sloped,allow upside down},
    tip/.pic={\pgfarrowdraw{Straight Barb[length=1.7mm,width=1.8mm]}},
    wilson/.style={dash pattern=on 6pt off 4pt},
    ct/.style={draw,circle,inner sep=1.2pt,fill=white}]

\def\rad{1.6}    
\def\ang{45}     
\def\ext{0.85}   
\def\vlen{1.85}  
\def\stub{0.95}  

\begin{scope}[shift={(0,0)}]
    \draw[wilson] (0,-\vlen) -- (0,\vlen);
    \draw (0,0) -- (\rad,0) pic[arrow at=0.55]{tip};
    \draw (0:\rad)     arc[start angle=0,end angle=\ang,radius=\rad]    pic[arrow at=0.57]{tip};
    \draw (\ang:\rad)  arc[start angle=\ang,end angle=90,radius=\rad]   pic[arrow at=0.57]{tip};
    \draw (0:\rad)     arc[start angle=0,end angle=-\ang,radius=\rad]   pic[arrow at=0.57]{tip};
    \draw (-\ang:\rad) arc[start angle=-\ang,end angle=-90,radius=\rad] pic[arrow at=0.57]{tip};
    \draw (\ang:\rad)  -- (\ang:{\rad+\ext})  pic[arrow at=0.60]{tip};
    \draw (-\ang:\rad) -- (-\ang:{\rad+\ext}) pic[arrow at=0.60]{tip};
\end{scope}

\begin{scope}[shift={(4.7,0)}]
    \draw[wilson] (0,-\vlen) -- (0,\vlen);
    \node[ct] (ctA) at (0, 0.7) {$1$};
    \node[ct] (ctB) at (0,-0.7) {$1$};
    \draw (ctA.east) -- ++(\stub,0) pic[arrow at=0.60]{tip};
    \draw (ctB.east) -- ++(\stub,0) pic[arrow at=0.60]{tip};
\end{scope}

\begin{scope}[shift={(8.0,0)}]
    \draw[wilson] (0,-\vlen) -- (0,\vlen);
    \draw (0,0.7) -- ++(\stub,0) pic[arrow at=0.60]{tip};
    \node[ct] (ctC) at (0,-0.7) {$2$};
    \draw (ctC.east) -- ++(\stub,0) pic[arrow at=0.60]{tip};
\end{scope}

\begin{scope}[shift={(11.3,0)}]
    \draw[wilson] (0,-\vlen) -- (0,\vlen);
    \node[ct] (ctD) at (0,0) {$2$};
    \coordinate (V) at (1.15,0);
    \draw (ctD.east) -- (V) pic[arrow at=0.60]{tip};
    \draw (V) -- ++(40:1.25)  pic[arrow at=0.58]{tip};
    \draw (V) -- ++(-40:1.25) pic[arrow at=0.58]{tip};
\end{scope}

\end{tikzpicture}
    \caption{The four diagrams contributing to two-loop anomalies.}
    \label{2_loop_anomaly_final}
\end{figure}
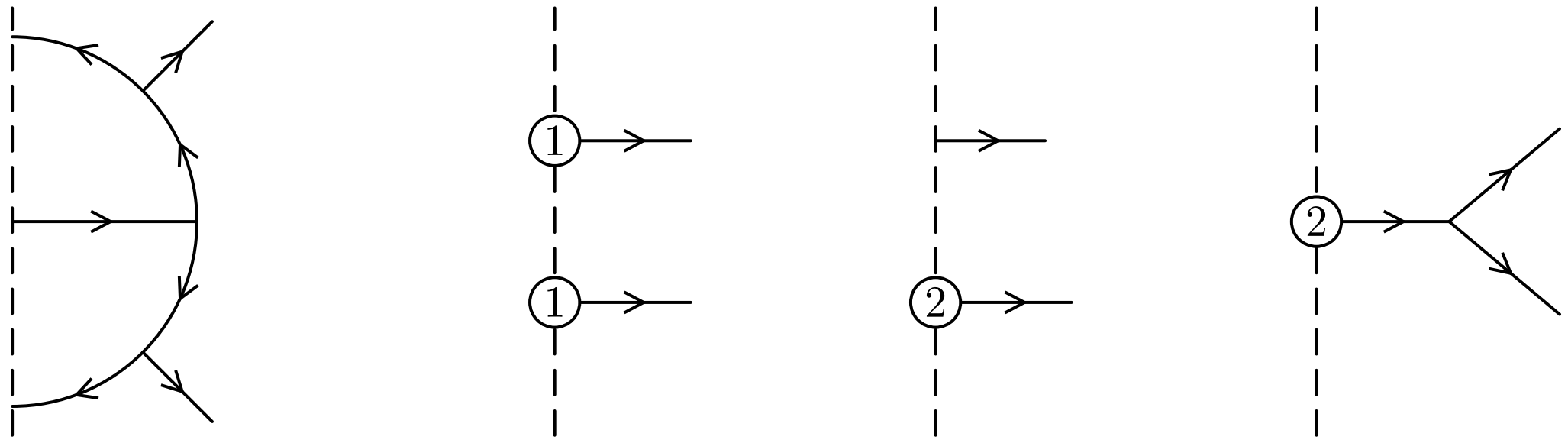

Having excluded all the above possibilities, we find that in the Takiff case the two-loop anomaly comes only from the four diagrams in \cref{2_loop_anomaly_final}. The terms in which both $z$-derivatives act on the same external field come from the last two diagrams, and their cancellation imposes the commutation relation between level-zero and level-two generators
\begin{equation}
    [\rho(x[0]),\rho(y[2])] = \rho([x,y][2]) , \ \ \  \ \ \forall x,y \in \mathfrak{d} \;. \label{2loop_deformation_1}
\end{equation}
Define $K^{ab}{}_{cde}\coloneqq f^{af}{}_{c}f^{g}{}_{df} f^{b}{}_{eg}$, and let $\{X_1,X_2,X_3\}\coloneqq\frac{1}{3!}\sum_{\sigma\in S_3}X_{\sigma(1)}X_{\sigma(2)}X_{\sigma(3)}$ be the totally symmetrized triple product. The terms with one $z$-derivative on each external field come from the first, second and fourth diagrams, and their cancellation gives
\begin{equation}
    [\rho(x[1]),\rho(y[1])] = \rho([x,y][2]) -\frac{\hbar^2}{12}Q^{\mathrm{Tak}}(x[0],y[0]) \;, \label{2loop_deformation_2}
\end{equation}
where
\begin{equation}
    \begin{aligned}
        Q^{\mathrm{Tak}}(t^a[0],t^b[0])   & = K^{ab}{}_{cde}  \bigg( \big\{\rho(t^c[0]) ,\rho(s^d[0]),\rho(s^e[0])\big\} +\big\{\rho(s^c[0]) ,\rho(t^d[0]),\rho(s^e[0])\big\} \\& \  \ \ \ \ \ \ \  \ \ \ \ \ +\big\{\rho(s^c[0]) ,\rho(s^d[0]),\rho(t^e[0])\big\}\bigg),\\
        Q^{\mathrm{Tak}}({t^a[0],s^b[0]}) & = Q^{\mathrm{Tak}}(s^a[0],t^b[0]) = K^{ab}{}_{cde}\big\{ \rho(s^c[0]),\rho(s^d[0]),\rho(s^e[0])\big\},                            \\
        Q^{\mathrm{Tak}}({s^a[0],s^b[0]}) & = 0 \;.
    \end{aligned}
\end{equation}
Note that there is no two-loop correction to the commutator of two level-one generators in $\mathfrak{g}^{\vee}[[z]]\subset \mathfrak{d}[[z]]$, and that each term in $Q^{\mathrm{Tak}}$ contains at least two $\mathfrak{g}^{\vee}$-generators. We define the \emph{Loewy length} of a $\mathfrak{d}$-module as the smallest integer $\ell$ such that any product of $\ell$ elements of $\rho(\mathfrak{g}^\vee)$ vanishes. If $\rho|_{\mathfrak{d}}$ has Loewy length at most 2, for example if it is an extension of two irreducible representations, $Q^{\mathrm{Tak}}$ vanishes, since $\rho(s^a[0])\rho(s^b[0])=0$ for all $a,b$.\footnote{More generally, a module with $n$ composition factors has Loewy length at most $n$: if $0=V_0\subset V_1\subset\cdots\subset V_n=V$ is a composition series, $\mathfrak{g}^{\vee}$ acts trivially on each quotient $V_i/V_{i-1}$ by the theorem in \cref{app:Takiff}, and hence maps $V_i$ into $V_{i-1}$.} Similarly, we have $Q^{\mathrm{Tak}}(t^a[0],s^b[0])=Q^{\mathrm{Tak}}(s^a[0],t^b[0])=0$ if the Loewy length is at most 3, since then any product of three $\rho(s^a[0])$'s vanishes.

The deformed commutation relations \eqref{2loop_deformation_1} and \eqref{2loop_deformation_2} are the same as those of the ordinary Yangian in \cite{Costello:2017dso}, with $\mathfrak{g}$ replaced by $\mathfrak{d}$. This is expected mathematically, since Drinfeld's first realization makes sense for Lie algebras with a non-degenerate invariant pairing. From the point of view of 4d Chern-Simons theory, however, it is less obvious, since the arguments for the vanishing of the other anomalies are different.

\paragraph{Obstruction to quantizing a Wilson line.} After including the quantum corrections, $\rho$ can be regarded as a deformation of a representation of $\mathfrak{d}\subset \mathfrak{d}[[z]]$. A deformation satisfying \eqref{2loop_deformation_2} does not always exist. If $\rho$ has Loewy length at most 2, $Q^{\mathrm{Tak}}$ vanishes identically, and \eqref{2loop_deformation_1} and \eqref{2loop_deformation_2} are satisfied with $\rho(x[n])=0$ for $n\geq 1$.

We next consider representations of Loewy length 3. In this case only $Q^{\mathrm{Tak}}(t^a[0],t^b[0])$ can be non-zero. This is an equivariant map from $\wedge^2\mathfrak{g}$ to $\mathrm{End}(V)$, and the problem reduces to the one analyzed in \cite{Costello:2017dso}. A sufficient condition for two-loop anomaly cancellation is
\begin{equation}
    Q^{\mathrm{Tak}}|_{\ker([\ ,\ ]  : \ \wedge^2\mathfrak{g}\to\mathfrak{g})} = 0 \;.
\end{equation}
Since the bracket $\wedge^2\mathfrak{g}\to\mathfrak{g}$ is surjective, this condition defines a unique $\mathfrak{g}$-equivariant map $\mathsf{q}:\mathfrak{g}\to\End(V)$ by
\begin{equation}
    \mathsf{q}([x,y]) = Q^{\mathrm{Tak}}(x[0],y[0]) \qquad (x,y\in\mathfrak{g}) \;.
\end{equation}
The image of $\mathsf{q}$ commutes with $\rho(\mathfrak{g}^\vee)$: commuting a $\mathfrak{g}^\vee$-generator through the terms in $Q^{\mathrm{Tak}}(x[0],y[0])$ yields products of three $\mathfrak{g}^\vee$-generators, which vanish on a module of Loewy length 3. We can therefore set
\begin{equation}
    \rho(t^a[2]) = \frac{\hbar^2}{12}\mathsf{q}(t^a), \qquad \rho(s^a[2]) = \rho(t^a[1])=\rho(s^a[1])=0 \;,
\end{equation}
which satisfies both \eqref{2loop_deformation_1} and \eqref{2loop_deformation_2}.

For more general representations, a sufficient condition for two-loop anomaly cancellation is
\begin{equation}
    \bigg( [\rho(x[1]),\rho(y[1])] +\frac{\hbar^2}{12}Q^{\mathrm{Tak}}(x[0],y[0]) \bigg)\bigg|_{\ker ([\ , \ ])} =0 \;.
\end{equation}
If the level-one generators can be chosen $\mathfrak{d}$-equivariantly so that this condition holds, the expression in parentheses descends to the quotient $\wedge^2 \mathfrak{d}/\ker([ \ ,\ ])$. We can then define
\begin{equation}
    \rho(X[2]) \coloneqq [\rho(x[1]),\rho(y[1])] +\frac{\hbar^2}{12}Q^{\mathrm{Tak}}(x[0],y[0])  ,\  \forall X \  \mathrm{s.t.}  \ X[0] = [x[0],y[0]] \;, \label{rhoz2}
\end{equation}
extended linearly to all $X\in\mathfrak{d}$; the relation \eqref{2loop_deformation_1} then follows from equivariance.
These conditions are hard to analyze in general, and we leave a classification for future work. Here we only show that representations of Loewy length $>3$ satisfying them exist. For example, consider $\mathfrak{d}'=\mathfrak{sl}_2\ltimes \mathfrak{sl}_2^{\vee}$ and the representation $V' = \mathbb{C}[u_1,u_2,u_3]/(u_1,u_2,u_3)^4$, which has Loewy length 4. Let $\{e_i\}$ and $\{f_i\}$ be bases of $\mathfrak{sl}_2$ and $\mathfrak{sl}_2^{\vee}$; their action on $V'$ is
\begin{equation}
    \rho(e_i[0]) = \varepsilon_{ijk}u_j\partial_k, \ \ \ \rho(f_i[0]) = u_i \;.
\end{equation}
One finds that $\ker ([\ , \ ])$ consists of the elements $m_{ij}e_i\wedge f_{j}+\frac{1}{2}n_{ij}f_i\wedge f_j$ with $m_{ij}$ symmetric and $n_{ij}$ antisymmetric, and an explicit computation shows $Q^{\mathrm{Tak}}|_{\ker([\ ,\ ])} =0$. Therefore, we can set the level-one generators to zero and define the level-two generators by \eqref{rhoz2}.

In fact, for $\mathfrak{g}=\mathfrak{sl}_2$ the condition holds for every finite-dimensional representation. Since $\wedge^2 \mathfrak{sl}_2 \cong \mathfrak{sl}_2$, the above form of  $\ker([\ ,\ ])$ is independent of $V$. Moreover, $Q^{\mathrm{Tak}}$ vanishes on $\wedge^2\mathfrak{g}^\vee$ and also on $m_{ij}e_i\wedge f_j$, since $K^{ab}{}_{(cde)}$ is antisymmetric in $a\leftrightarrow b$.

\subsection{Framing Anomalies}\label{sec:framing}
Framing anomalies arise when a Wilson line coupled to the bulk gauge fields is curved. They are also important for the unitarity of the $R$-matrix and for the RTT relations. For a slightly curved Wilson line $y=y(x)$ in representation $\rho$, the framing anomaly under a gauge transformation $\mathbf{A}\to \mathbf{A}+\d_{\mathbf{A}} \boldsymbol{\alpha}$ is obtained from the computation of \cite{Costello:2018gyb} by replacing $\mathfrak{g}$ with $\mathfrak{d}$:
\begin{equation}
    \delta I_{\mathrm{fr}} = -\frac{\hbar}{2\pi} \int_\gamma \d x \frac{\d^2y}{\d x^2}\rho(\mathsf{C}(\partial_z \boldsymbol{\alpha} )) \;,
\end{equation}
where $\mathsf{C} \coloneqq g^{-1} \kappa/2$, and $g,\kappa$ are the invariant pairing and the Killing form on $\mathfrak{d}$, respectively. For a simple Lie algebra $\mathfrak{g}$ with the normalization of \cref{sec:lines}, $\kappa=2\mathsf{h}^{\vee}g$ and hence $\mathsf{C}=\mathsf{h}^{\vee}$, which is the case treated in \cite{Costello:2018gyb}. Under the decomposition $\mathfrak{d} \cong \mathfrak{g}\oplus \mathfrak{g}^{\vee}$, $\mathsf{C}$ takes the form
\begin{equation}
    \mathsf{C} = 2\mathsf{h}^{\vee} \begin{pmatrix}
        0 & 0 \\
        1 & 0
    \end{pmatrix} \;.
\end{equation}
In the Takiff case, $\mathsf{C}$ is thus a nilpotent matrix rather than a multiple of the identity, and when the Wilson line bends, the coupling to $\mathfrak{g}$-valued fields mixes into the coupling to $\mathfrak{g}^{\vee}$-valued fields. This makes the usual interpretation of the framing anomaly as a shift of the spectral parameter more subtle. It is convenient to use the description $\mathfrak{d} \cong \mathfrak{g}[\epsilon]/(\epsilon^2)$, in which $\mathsf{C} = 2\mathsf{h}^{\vee}\epsilon$, and to interpret the framing anomaly as a shift of the spectral parameter along the nilpotent $\epsilon$-direction. This suggests extending the structure sheaf of $C$ by $\epsilon$,
\begin{equation}
    (C,\mathcal{O}_C) \leadsto (C,\mathcal{O}_C[\epsilon]/(\epsilon^2)) \;.\nonumber
\end{equation}
Locally, we introduce a thickened spectral parameter $Z \coloneqq  z + \epsilon z'$, so that
\begin{equation}
    \mathbf{A}_x(Z) = \mathbf{A}_x(z+\epsilon z')= A_x(z) + \epsilon(B_x(z)+z'\partial_z A_x(z)) \;,
\end{equation}
and we couple this to Wilson lines via
\begin{equation}
    \rho(A_{xa}(z)t^a + (B_{xa}(z)+z'\partial_zA_{xa}(z))s^a) \;.
\end{equation}
Hence, along a Wilson line whose direction in $\Sigma$ is given by the angle $\varphi$, we have
\begin{equation}
    Z-\epsilon \frac{\hbar \, \mathsf{h}^{\vee}}{\pi}\varphi = \mathrm{const} \;.
\end{equation}

\subsection{Junction of Wilson Lines}\label{sec:junction}
Classically, Wilson lines can end at the same point as long as there is an invariant tensor\footnote{More generally, the junction can also carry a local operator, which does not exist in the BF theory under discussion.} intertwining their representations. Quantum mechanically, such junctions in general suffer from perturbative anomalies. In this subsection we analyze these junctions in the Takiff case.

Consider a junction where $n$ Wilson lines meet. We use the convention that all lines are outgoing, with an incoming line represented by the dual module. The junction is then an invariant vector $v\in (\bigotimes_i V_i)^{\mathfrak{d}}$. Let $\theta_i$ be the angle from the $y$-axis to the $i$-th outgoing ray, measured clockwise as in \cite{Costello:2017dso}, with the rays indexed so that $\theta_i<\theta_j$ for $i<j$. For a gauge parameter $\boldsymbol{\alpha} = \alpha^0_a t^a + \alpha^1_as^a$, a one-loop computation similar to the one in \cref{sec:anomaly} gives the anomaly of the junction
\begin{equation}
    \begin{aligned}
        \delta I_{\mathrm{junc}} =  \frac{\hbar}{2\pi}\bigg\{ & \partial_z \alpha^0_a\sum_{1\leq i<j\leq n} (\theta_j-\theta_i-\pi)f^{a}{}_{bc} \big(  \rho_i(t^b)\rho_j(s^c)+ \rho_i(s^b)\rho_j(t^c) \big) \\
                                                              & + \partial_z \alpha^1_a \sum_{1\leq i<j\leq n}(\theta_j-\theta_i-\pi)f^{a}{}_{bc}\rho_i(s^b)\rho_j(s^c)\bigg\}v \;.
    \end{aligned}
\end{equation}
To simplify this expression, we again use the identification $\mathfrak{d}\cong \mathfrak{g}[\epsilon]/(\epsilon^2)$ and define
\begin{equation}
    \hat{t}_i^a \coloneqq \rho_i(s^a) + \epsilon \rho_i(t^a) \;,
\end{equation}
so that
\begin{equation}
    \delta I_{\mathrm{junc}} = \frac{\hbar}{2\pi} \mathrm{Res}_{\epsilon} \bigg\{   \partial_z \alpha_a(z,\epsilon) \times \sum_{1\leq i<j\leq n}(\theta_j-\theta_i-\pi)f^{a}{}_{bc}\hat{t}^b_i\hat{t}^c_j\bigg \}v \;,
\end{equation}
where $\alpha_a \coloneqq \alpha^0_a+\epsilon\alpha^1_a$ is the coefficient of $t^a$ in $\boldsymbol{\alpha}=\sum_a\alpha_a t^a\in \mathfrak{g}[\epsilon]/(\epsilon^2)$, and $\mathrm{Res}_{\epsilon}$ is the trace on $\mathbb{C}[\epsilon]/(\epsilon^2)$ defined by $\mathrm{Res}_{\epsilon}(1)=0$ and $\mathrm{Res}_{\epsilon}(\epsilon) =1$. One way\footnote{For the ordinary Yangian, an equivalent way is to change the angles $\theta_i$. In the Takiff case the two are not equivalent, since changing $\theta_i$ only shifts the spectral parameter along the $\epsilon$-direction.} to cancel this anomaly is to shift the spectral parameter of each Wilson line. As we have seen, the natural parameter here is the thickened one, $Z_i = z_i+\epsilon z'_i$. An infinitesimal shift of $Z_i$ for the $i$-th Wilson line changes the gauge variation at its endpoint by a term proportional to $\partial_z \boldsymbol{\alpha}$. Concretely, under $Z_i \to Z_i +\hbar q_i(\epsilon)$ the change is
\begin{equation}
    \delta I_{\mathrm{shift}} = \hbar\  \mathrm{Res}_{\epsilon} \bigg \{\partial_z \alpha_a(z,\epsilon)  \times \sum_{i=1}^n q_i(\epsilon) \hat{t}^a_i\bigg\}v \;. \label{Ishift}
\end{equation}
The anomaly cancellation condition is then $ \delta I_{\mathrm{junc}}+ \delta I_{\mathrm{shift}}=0$ for some $\{q_i(\epsilon)\}$.

We now construct a class of junctions whose one-loop anomalies can be canceled by these shifts. Given a $\mathfrak{g}$-module $V_i^{\mathfrak{g}}$ on which the generators act by $k_i^a\in \mathrm{End}(V_i^{\mathfrak{g}})$, we can lift it canonically to a representation of $\mathfrak{d}$ of Loewy length at most 2 as follows:
\begin{gather}
    V_i = V_i^{\mathfrak{g}}\otimes \mathbb{C}[\eta_i]/(\eta_i^2),\\
    \rho_i(t^a) = k_i^a, \ \  \rho_i(s^a) = \eta_ik_i^a \;.
\end{gather}
In the decomposition $V_i\cong \eta_iV_i^{\mathfrak{g}}\oplus V_i^{\mathfrak{g}}$, the actions of $t^a$ and $s^a$ take the Jordan-block form\footnote{The same matrices appear in eq.~(3.19) of \cite{Costello:2017dso}, where they define a representation of $\mathfrak{g}[[z]]$ with $t^a z$ acting as the off-diagonal block. That representation is indecomposable as a representation of $\mathfrak{g}[[z]]$ but decomposable as a representation of $\mathfrak{g}$, just as $V_i$ is for $\mathfrak{d}$.}
\begin{equation}
    \rho_i(t^a) = \begin{pmatrix}
        k_i^a & 0     \\
        0     & k_i^a
    \end{pmatrix} , \qquad
    \rho_i(s^a) = \begin{pmatrix}
        0 & k_i^a \\
        0 & 0
    \end{pmatrix} \;.
\end{equation}
A junction $v_{\mathfrak{g}}\in (\bigotimes_i V_i^{\mathfrak{g}})^{\mathfrak{g}}$ of $\mathfrak{g}$-modules can also be lifted to a junction of $\mathfrak{d}$-modules,
\begin{equation}
    v_{\mathfrak{d}} = v_{\mathfrak{g}} \sum_i (\prod_{r\neq i} \eta_r) \;.
\end{equation}
This vector is $\mathfrak{d}$-invariant: $t^a$ annihilates it because $v_{\mathfrak{g}}$ is $\mathfrak{g}$-invariant, and $s^a$ maps it to $(\prod_r\eta_r)\sum_ik_i^av_{\mathfrak{g}}=0$. The anomaly of this junction coupled to $\partial_z\alpha_a$ is
\begin{equation}
    \begin{aligned}
        \mathrm{An}_{v_{\mathfrak{d}}}^a & = \sum_{1\leq i<j\leq n }(\theta_j-\theta_i-\pi)f^{a}{}_{bc}(\eta_i+\epsilon) (\eta_j+\epsilon) \left[\sum_k (\prod_{r\neq k} \eta_r)\right] k^b_ik^c_jv_{\mathfrak{g}}  \\
                                         & = 2\epsilon (\prod_r \eta_r) \sum_{i<j} (\theta_j-\theta_i-\pi)f^{a}{}_{bc}k^b_ik^c_jv_{\mathfrak{g}} = 2\epsilon  (\prod_r \eta_r) \mathrm{An}_{v_{\mathfrak{g}}}^a \;.
    \end{aligned}
\end{equation}
Thus the anomaly of $v_{\mathfrak{d}}$ is proportional to the anomaly $\mathrm{An}_{v_{\mathfrak{g}}}^a\coloneqq\sum_{i<j}(\theta_j-\theta_i-\pi)f^{a}{}_{bc}k^b_ik^c_jv_{\mathfrak{g}}$ of $v_{\mathfrak{g}}$ for the ordinary Yangian. The one-loop anomaly of $v_{\mathfrak{g}}$ can be canceled by shifts of its spectral parameters if there are constants $\{b_i\in\mathbb{C}\,|\,i=1,\dots,n\}$ such that
\begin{equation}
    \frac{1}{2\pi} \mathrm{An}_{v_{\mathfrak{g}}}^a+ \sum_i b_i k_i^a v_{\mathfrak{g}}=0 \;.
\end{equation}
For the lifted junction, $q_i(\epsilon)=2\epsilon b_i$ in \eqref{Ishift} cancels the corresponding one-loop anomaly.

\section{Cotangent Yangian and Integrability}\label{sec:yangian}
We now turn to the algebraic structures carried by the Wilson lines of \cref{sec:lines}: the $R$-matrix, the coproduct and the RTT presentation of the cotangent Yangian, and the integrable systems built from them. Compared with the case of a simple Lie algebra, there are two new ingredients: the rescaling symmetry of the BF action, which truncates perturbation theory, and the thickened representations of \cref{sec:junction}, for which the $R$-matrix can be determined exactly.

\subsection{\texorpdfstring{$R$}{R}-Matrix from Crossing Wilson Lines}\label{sec:Rmatrix}
Consider two quantizable Wilson lines in representations $V_1$ and $V_2$ that cross each other in $\Sigma$ and sit at $z_1,z_2\in C$. The scattering between them gives an intertwiner $R(z_1-z_2):V_1\otimes V_2\to V_{1}\otimes V_2$, the $R$-matrix, which solves the QYBE as a consequence of the topological invariance of 4d Chern-Simons theory along $\Sigma$. For the cotangent Yangian, a tree-level computation gives the rational $R$-matrix
\begin{equation}
    R(z_{12}) = 1 + \hbar \frac{(\rho_1\otimes \rho_2)(c_{\mathfrak{d}})}{z_{12}} \pmod{\hbar^2} \;, \label{rational_R_matrix}
\end{equation}
where $c_{\mathfrak{d}} \coloneqq \sum_{a} (t^a\otimes s^a+s^a\otimes t^a)$ is the Lie-algebraic factor appearing in the propagator two-form. Since $c_{\mathfrak{d}}$ is the Casimir element of the invariant pairing between $\mathfrak{g}$ and $\mathfrak{g}^\vee$, the classical $r$-matrix $r(z)=c_{\mathfrak{d}}/z$ satisfies the classical Yang-Baxter equation (CYBE). In contrast to the case of a simple Lie algebra, the higher-order corrections to \eqref{rational_R_matrix} are strongly constrained by a rescaling symmetry of the BF theory, as we now explain.

\paragraph{Truncation of perturbation theory.} The combination $S/\hbar$ in the perturbative weight is invariant under the simultaneous rescaling $B\to\lambda B$, $\hbar\to\lambda\hbar$, since the BF action \eqref{BF_action} is linear in $B$. Diagrammatically, this can be seen as follows. Every propagator joins an $A$-leg to a $B$-leg, every bulk vertex $\langle B,[A,A]\rangle$ has exactly one $B$-leg, and on a Wilson line the field $B$ couples through the generators $s^a[n]$ of $\mathfrak{g}^\vee[[z]]$. For a diagram with $E$ propagators, $V$ bulk vertices, $n_s$ insertions of $\mathfrak{g}^\vee$-generators on the Wilson lines and no external $B$-legs, counting $B$-legs gives $E=V+n_s$. Since every propagator carries a factor of $\hbar$ and every bulk vertex a factor of $\hbar^{-1}$, the diagram is proportional to
\begin{equation}
    \hbar^{E-V}=\hbar^{n_s} \;.
\end{equation}
For these diagrams, every power of $\hbar$ comes with exactly one insertion of a generator of $\mathfrak{g}^\vee[[z]]$; this is the grading of \cite{Abedin:2024cqs}, under which $\mathfrak{g}$ has degree $0$, $\mathfrak{g}^\vee$ has degree $2$ and $\hbar$ has degree $-2$. With $n_B$ external $B$-legs, the count becomes $E+n_B=V+n_s$, and the diagram is of order $\hbar^{n_s-n_B}$. We assume that the quantization respects this symmetry, which is the case for the anomaly computations above; for instance, the order-$\hbar^2$ correction in \eqref{2loop_deformation_2} has two $\mathfrak{g}^\vee$ insertions for the two-$A$ coupling and three for the mixed $A$--$B$ coupling.

For semisimple $\mathfrak{g}$, the theorem in \cref{app:Takiff}, applied to composition factors, shows that $\mathfrak{g}^\vee$ acts nilpotently on any finite-dimensional representation $V$ of $\mathfrak{d}$. For non-semisimple $\mathfrak{g}$, such as $\mathfrak{gl}_N$, this is no longer automatic (see the abelian example in \cref{sec:matter}), and in that case we restrict to representations on which $\mathfrak{g}^\vee$ acts nilpotently. This includes the thickened representations used below, on which $\rho(s^a)=\eta\,\rho(t^a)$ with $\eta^2=0$. We write $\ell(V)$ for the Loewy length of $V$ defined in \cref{sec:anomaly}. Since $[\mathfrak{g},\mathfrak{g}^\vee]\subset\mathfrak{g}^\vee$, any word in the generators that contains at least $\ell(V)$ letters from $\mathfrak{g}^\vee$ also vanishes. Applying this to the two Wilson lines, we conclude that the $R$-matrix between Wilson lines in $V_1$ and $V_2$ is a polynomial in $\hbar$,
\begin{equation}
    R(z) = 1+\sum_{k=1}^{\ell(V_1)+\ell(V_2)-2} \left(\frac{\hbar}{z}\right)^k R_k \;, \label{R_truncation}
\end{equation}
where we also used the invariance under $z\to\lambda z,\hbar\to\lambda\hbar$ \cite{Costello:2017dso} to fix the $z$-dependence. Here we assume that any non-trivial level-$n$ generators act, as in the examples of \cref{sec:anomaly}, by $\hbar^n$ times polynomials in the level-zero generators that are compatible with the rescaling symmetry. The same argument applies to the OPE of parallel Wilson lines. For example, if $\mathfrak{g}^\vee$ acts trivially on both lines ($\ell=1$), the lines couple only to $A$, and since there is no $\langle AA\rangle$ propagator they do not interact at all: $R=1$ exactly. For the thickened representations $V_i^{\mathfrak{g}}\otimes\mathbb{C}[\eta_i]/(\eta_i^2)$ of \cref{sec:junction} we have $\ell=2$, so the $R$-matrix is at most quadratic in $\hbar$.

\paragraph{An exact $R$-matrix for $\mathfrak{gl}_N$.} Let us now determine this $R$-matrix exactly for $\mathfrak{g}=\mathfrak{gl}_N$. We use the basis $t_{ij}=E_{ij}$ of $\mathfrak{gl}_N$ and $s_{ij}=\epsilon E_{ij}$ of $\mathfrak{gl}_N^\vee$, so that the invariant pairing is $\langle t_{ij},s_{kl}\rangle=\delta_{il}\delta_{jk}$ and $c_{\mathfrak{d}}=\sum_{i,j}(t_{ij}\otimes s_{ji}+s_{ij}\otimes t_{ji})$. In the thickened fundamental representation $V=\mathbb{C}^N\otimes\mathbb{C}[\eta]/(\eta^2)$, with $\rho(t_{ij})=E_{ij}$ and $\rho(s_{ij})=\eta E_{ij}$, we find
\begin{equation}
    (\rho_1\otimes\rho_2)(c_{\mathfrak{d}}) = (\eta_1+\eta_2)P\;,
\end{equation}
where $P$ permutes the two factors of $\mathbb{C}^N\otimes\mathbb{C}^N$ and commutes with $\eta_1,\eta_2$. Every insertion on the $i$-th Wilson line commutes with multiplication by $\eta_i$, so the resulting $R$-matrix commutes with $\eta_1$ and $\eta_2$ separately. For $N\geq 2$, a $\mathfrak{gl}_N$-invariant endomorphism commuting with both is of the form $a+bP$, with $a,b\in\mathbb{C}[\eta_1,\eta_2]/(\eta_1^2,\eta_2^2)$. Commutation with the diagonal action $\eta_1 X\otimes 1+\eta_2 1\otimes X$ of $\epsilon X$ requires $b(\eta_1-\eta_2)=0$. The space of $\mathfrak{d}$-invariant endomorphisms satisfying these commutation conditions is thus spanned by $1,\eta_1,\eta_2,\eta_1\eta_2,(\eta_1+\eta_2)P$ and $\eta_1\eta_2P$. By the counting above, the order-$\hbar^k$ term has degree $k$ in $\eta_1,\eta_2$, and the order-$\hbar$ term is given by the single-gluon exchange \eqref{rational_R_matrix}. Hence the most general ansatz with these properties is
\begin{equation}
    R(z) = 1+\frac{\hbar(\eta_1+\eta_2)P}{z}+\frac{\hbar^2\eta_1\eta_2}{z^2}(\mu+\nu P) \;.
\end{equation}
The unitarity condition $R_{12}(z)R_{21}(-z)=1$ fixes $\mu=1$ and $\nu=0$; the QYBE also requires $\nu=0$, but leaves $\mu$ free. Since $\left((\eta_1+\eta_2)P\right)^2=2\eta_1\eta_2$, the result can be written as
\begin{equation}
    R(z) = \exp\left(\frac{\hbar(\eta_1+\eta_2)P}{z}\right) = \left(1+\frac{\hbar^2\eta_1\eta_2}{z^2}\right)\left(1+\frac{\hbar(\eta_1+\eta_2)P}{z}\right) \;. \label{exact_R_gl}
\end{equation}
The tree-level term thus exponentiates. For $N=1$, $P=1$ and the degree-two term is proportional to $\eta_1\eta_2$ times the identity on the fundamental factors. Unitarity fixes its coefficient and gives the same expression. To check the QYBE directly, observe that the scalar prefactor commutes with everything and drops out. For the remaining factor, $(\eta_1+\eta_2)(\eta_1+\eta_3)=(\eta_1+\eta_2)(\eta_2+\eta_3)=(\eta_1+\eta_3)(\eta_2+\eta_3)=\eta_1\eta_2+\eta_1\eta_3+\eta_2\eta_3$, while any product of all three factors equals $2\eta_1\eta_2\eta_3$. The QYBE therefore reduces, order by order in $\hbar$, to the corresponding orders of the QYBE for Yang's $R$-matrix $1+\hbar P/z$, which hold separately.
Here the normalization factor is rational and the perturbative series terminates. Since $(\eta_1+\eta_2)(\eta_1-\eta_2)=0$, \eqref{exact_R_gl} is also invariant under $z\to z+\hbar q(\eta_1-\eta_2)$ for any $q$.
Since $\epsilon$ acts as $\eta_i$ on the $i$-th line, this is a common shift $z_i'\to z_i'+\hbar q$ of the nilpotent components of the thickened spectral parameters $Z_i=z_i+\epsilon z_i'$ of \cref{sec:framing}, which therefore does not change the $R$-matrix.

\paragraph{Relation to the universal $R$-matrix of Abedin and Niu.} The universal spectral $R$-matrix of the cotangent Yangian was constructed by Abedin and Niu \cite{Abedin:2024cqs}. They introduce a meromorphic coproduct $\Delta_z$ on the dense Hopf subalgebra $Y^\circ_\hbar(\mathfrak{d})$ generated by $\mathfrak{d}[t]$ (their $t$ is the coordinate that we call $z$ in $\mathfrak{d}[[z]]$), which is defined using intertwining operators of the vertex algebra $V_0(\mathfrak{g})$, and a twist $R_s(z)$ satisfying $(\tau_z\otimes 1)\Delta_\hbar=R_s(z)\Delta_zR_s(z)^{-1}$, where $\Delta_\hbar$ is the coproduct of $Y_\hbar(\mathfrak{d})$ and $\tau_z$ is the translation of $t$ by $z$. The spectral $R$-matrix is then
\begin{equation}
    R^{\mathrm{AN}}(z) = R_s^{21}(-z)\,R_s(z)^{-1} \in \big(Y^\circ_\hbar(\mathfrak{d})\otimes Y^\circ_\hbar(\mathfrak{d})\big)(\!(z^{-1})\!) \;,
\end{equation}
which is exact to all orders in $\hbar$ and satisfies the QYBE. When evaluated on finite-dimensional smooth modules, each $\hbar$-coefficient of $R^{\mathrm{AN}}(z)$ is a polynomial in $z^{-1}$, consistent with \eqref{R_truncation}. Other splittings $\mathfrak{g}(\mathcal{K})=\mathfrak{g}(\mathcal{O})\oplus \mathfrak{g}(r)$, with $\mathcal{K}=\mathbb{C}(\!(t)\!)$, correspond to other $\mathfrak{g}$-valued classical $r$-matrices $r$, and hence to other $\epsilon$-graded $\mathfrak{d}$-valued ones. They give twisted Hopf algebras $\mathcal{A}_\hbar(\mathfrak{d},r)$. When the $\mathfrak{d}$-valued $r$-matrix depends only on the difference of the spectral parameters, these have $R$-matrices $R_r(z)=F^{21}(-z)R^{\mathrm{AN}}(z)F(z)^{-1}$ on smooth modules, for a suitable twist $F(z)$. Physically, the choice of splitting corresponds to a choice of vacuum at infinity, or equivalently of a boundary condition \cite{Abedin:2024cqs}. We expect that \eqref{exact_R_gl} coincides with the evaluation of $R^{\mathrm{AN}}(z)$ on the thickened fundamental representations, up to normalization; if so, it gives a concrete evaluation of this universal $R$-matrix. An explicit formula for the $R$-matrix of the double of $Y_\hbar(\mathfrak{d})$ was given in \cite{Abedin:2025double}.

\subsection{Coproduct from Fusion}\label{sec:coproduct}
\begin{figure}[htbp]
    \centering

\begin{tikzpicture}[x=1cm,y=1cm,line width=0.75pt]

\tikzset{
    flow arrow/.style={-{Straight Barb[length=2mm,width=2mm]}}
}

\newcommand{\LineArrow}[2]{%
    \path (#1) -- (#2)
        coordinate[pos=0.44] (tmpa)
        coordinate[pos=0.56] (tmpb);
    \draw (#1) -- (tmpa);
    \draw[flow arrow] (tmpa) -- (tmpb);
    \draw (tmpb) -- (#2);
}

\begin{scope}[shift={(0,0)}]

    \draw[dash pattern=on 6pt off 4pt] (-1.4,-1.8) -- (-1.4,0.8);
    \draw[dash pattern=on 6pt off 4pt] ( 1.4,-1.8) -- ( 1.4,0.8);

    \coordinate (V) at (0,0);
    \coordinate (T) at (0,1.8);
    \coordinate (L) at (-1.4,-0.8083);
    \coordinate (R) at ( 1.4,-0.8083);

    \LineArrow{L}{V}
    \LineArrow{V}{R}
    \LineArrow{V}{T}

\end{scope}

\begin{scope}[shift={(4.6,0)}]

    \draw[dash pattern=on 6pt off 4pt] (-1.4,-1.8) -- (-1.4,0.8);
    \draw[dash pattern=on 6pt off 4pt] ( 1.4,-1.8) -- ( 1.4,0.8);

    \coordinate (V) at (0,0);
    \coordinate (T) at (0,1.8);
    \coordinate (L) at (-1.4,-0.8083);
    \coordinate (R) at ( 1.4,-0.8083);

    \LineArrow{V}{L}
    \LineArrow{R}{V}
    \LineArrow{V}{T}

\end{scope}

\begin{scope}[shift={(9.2,0)}]

    \draw[dash pattern=on 6pt off 4pt] (-1.4,-1.8) -- (-1.4,0.8);
    \draw[dash pattern=on 6pt off 4pt] ( 1.4,-1.8) -- ( 1.4,0.8);

    \coordinate (V) at (0,0);
    \coordinate (T) at (0,1.8);
    \coordinate (L) at (-1.4,-0.8083);
    \coordinate (R) at ( 1.4,-0.8083);

    \LineArrow{V}{L}
    \LineArrow{V}{R}
    \LineArrow{T}{V}

\end{scope}

\end{tikzpicture}
    \caption{Tree-level OPE of Wilson lines.}
    \label{fig_OPE}
\end{figure}
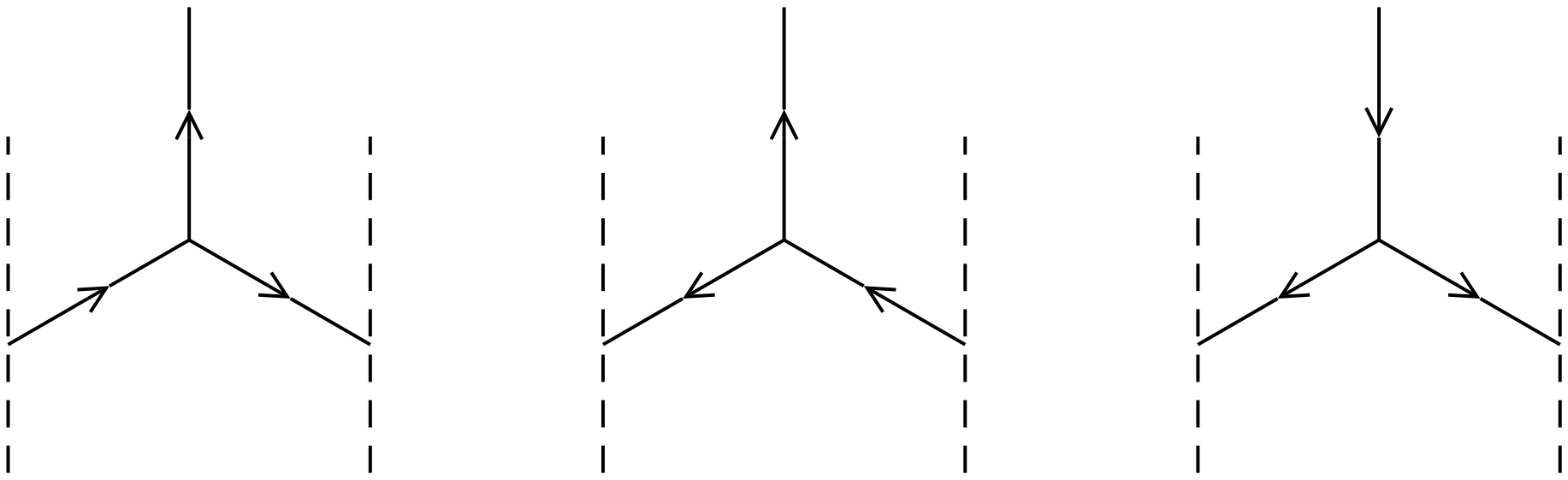

In 4d HT theories, the OPE of two line operators at $\gamma_{z_1}$ and $\gamma_{z_2}$ gives a fusion product on the category of line operators, with coefficients meromorphic in $z_1-z_2$. The tree-level OPE of Wilson lines in BF theory is given by the diagrams in \cref{fig_OPE}.

These diagrams are the directed versions of the diagram analyzed in section 5 of \cite{Costello:2017dso}: an external field couples to the bulk vertex, and the two remaining legs end on the two parallel Wilson lines in representations $\rho'$ and $\rho''$. The three orientations in \cref{fig_OPE} correspond to the three ways of distributing the $A$- and $B$-legs, and together they reproduce the color factor $[x\otimes 1,c_{\mathfrak{d}}]$, where $x\in\mathfrak{d}$ is coupled to the first holomorphic derivative of the external field. The computation of the integral is identical to that of \cite{Costello:2017dso}. If the level-one generators act trivially on $\rho'$ and $\rho''$, and the classical shifts of the spectral parameters are omitted, the fused Wilson line has
\begin{equation}
    \rho(x[0]) = \rho'(x)\otimes 1+1\otimes\rho''(x) \;, \qquad \rho(x[1]) = \frac{\hbar}{2}(\rho'\otimes\rho'')\big([x\otimes 1,c_{\mathfrak{d}}]\big) \;,
\end{equation}
to this order. Including the level-one actions on the two lines gives the coproduct
\begin{equation}
    \Delta(x[0]) = x[0]\otimes 1+1\otimes x[0] \;, \qquad \Delta(x[1]) = x[1]\otimes 1+1\otimes x[1]+\frac{\hbar}{2}[x[0]\otimes 1,c_{\mathfrak{d}}] \;, \label{coproduct}
\end{equation}
which is the standard form of the coproduct of the Yangian of a Lie algebra with an invariant non-degenerate pairing \cite{Costello:2017dso}, with the Casimir of $\mathfrak{g}$ replaced by $c_{\mathfrak{d}}$.

The coproduct \eqref{coproduct} takes a simpler form in the description $\mathfrak{d}\cong\mathfrak{g}[\epsilon]/(\epsilon^2)$. Let $\{t^a\}$ be a basis of $\mathfrak{g}$, orthonormal with respect to the invariant form, and $c_{\mathfrak{g}}=\sum_a t^a\otimes t^a$. Then $c_{\mathfrak{d}}=(\epsilon\otimes 1+1\otimes\epsilon)\,c_{\mathfrak{g}}$, and for $x\in\mathfrak{g}$,
\begin{equation}
    \begin{aligned}
        \Delta(x[1])            & = x[1]\otimes 1+1\otimes x[1]+\frac{\hbar}{2}(\epsilon\otimes 1+1\otimes\epsilon)\,[x\otimes 1,c_{\mathfrak{g}}] \;,             \\
        \Delta((\epsilon x)[1]) & = (\epsilon x)[1]\otimes 1+1\otimes (\epsilon x)[1]+\frac{\hbar}{2}(\epsilon\otimes \epsilon)\,[x\otimes 1,c_{\mathfrak{g}}] \;.
    \end{aligned}
\end{equation}
The generators $(\epsilon x)[n]$ of $\mathfrak{g}^\vee[[z]]$ commute with each other, but their coproduct is not cocommutative. They thus generate a commutative Hopf subalgebra, which is the algebra of functions on a formal non-abelian group. This matches the description of $Y_\hbar(\mathfrak{d})$ at $\hbar=1$ as the smash product $U(\mathfrak{g}(\mathcal{O}))\#\mathbb{C}[\widehat{\mathfrak{g}(r)}]$ in \cite{Abedin:2024cqs}, where $\mathfrak{g}(r)=z^{-1}\mathfrak{g}[z^{-1}]$ for the Yangian and the hat denotes the formal completion at $0$. The correction to $\Delta((\epsilon x)[1])$ is proportional to $\epsilon\otimes\epsilon$, and acts non-trivially only if $\mathfrak{g}^\vee$ acts non-trivially on both lines. The behavior of the Loewy length under fusion is discussed in \cref{app:Takiff}.

\subsection{RTT Presentation of the Cotangent Yangian}\label{sec:RTT}
We have seen that the cotangent Yangian emerges from line operators in 4d HT BF theory, as a generalization of the ordinary Yangian associated with a simple Lie algebra. A standard presentation of the Yangian is given by the RTT relations \cite{Faddeev:1987ih}, and we now look for its analogue for the cotangent Yangian. In this subsection we discuss the cotangent version of $\mathfrak{gl}_N$, and comment on those of $\mathfrak{sl}_N$, $\mathfrak{so}_N$ and $\mathfrak{sp}_{2N}$ at the end.

To define a $T$-matrix, we need an auxiliary Wilson line in a faithful representation $V$ that is quantizable and satisfies $\End_{\mathbb{C}[\eta]}(V)\cong \mathfrak{gl}_N[\epsilon]/(\epsilon^2)$. The simplest choice is the representation $V=\mathbb{C}^N[\eta]/(\eta^2)$ lifted from $\mathbb{C}^N$ as in \cref{sec:junction}, i.e., the thickened fundamental representation of $\mathfrak{gl}_N[\epsilon]/(\epsilon^2)$.

Following \cite{Costello:2018gyb}, consider the auxiliary Wilson line at $z=u$ crossing an arbitrary line operator. The crossing defines an operator $T(u)\in\End(V)\otimes Y_\hbar(\mathfrak{d})$. Since $\rho(s_{ij})=\eta\rho(t_{ij})$, the coupling of the auxiliary line commutes with $\eta$, so $T(u)$ takes values in $\End_{\mathbb{C}[\eta]}(V)=\mathfrak{gl}_N[\eta]/(\eta^2)$:
\begin{equation}
    T(u) = \sum_{i,j}E_{ij}\otimes\big(T^0_{ij}(u)+\eta\,T^1_{ij}(u)\big) \;.
\end{equation}
At leading order, $T(u)=(\rho_V\otimes 1)(1+\hbar\, c_{\mathfrak{d}}/(u-z_1)+\dots)$ for a line at $z_1$, which gives
\begin{equation}
    T^0_{ij}(u) = \delta_{ij}+\hbar\sum_{n\geq 0}s_{ji}[n]\,u^{-n-1}+O(\hbar^2) \;, \qquad T^1_{ij}(u) = \hbar\sum_{n\geq 0}t_{ji}[n]\,u^{-n-1}+O(\hbar^2) \;.
\end{equation}
Topological invariance in $\Sigma$, applied to two auxiliary lines at $u$ and $v$ crossing the same line operator, implies the RTT relation
\begin{equation}
    R_{12}(u-v)\,T_1(u)\,T_2(v) = T_2(v)\,T_1(u)\,R_{12}(u-v) \;, \label{RTT}
\end{equation}
with $R$ given by \eqref{exact_R_gl}. The scalar prefactor in \eqref{exact_R_gl} drops out, so we may use $R(u)=1+\hbar(\eta_1+\eta_2)P/u$. Writing out \eqref{RTT} in components and expanding in $\eta_1,\eta_2$, with $\varkappa\coloneqq\hbar/(u-v)$, we obtain
\begin{equation}
    \begin{aligned}
         & [T^0_{ij}(u),T^0_{kl}(v)] = 0 \;,                                                                                                              \\
         & [T^1_{ij}(u),T^0_{kl}(v)] = \varkappa\big(T^0_{kj}(v)T^0_{il}(u)-T^0_{kj}(u)T^0_{il}(v)\big) \;,                                               \\
         & [T^1_{ij}(u),T^1_{kl}(v)] = \varkappa\big(T^1_{kj}(v)T^0_{il}(u)+T^0_{kj}(v)T^1_{il}(u)-T^0_{kj}(u)T^1_{il}(v)-T^1_{kj}(u)T^0_{il}(v)\big) \;.
    \end{aligned} \label{RTT_components}
\end{equation}
The three lines are the coefficients of $1$, $\eta_1$ and $\eta_1\eta_2$; the coefficient of $\eta_2$ gives a relation that is equivalent to the second line. At leading order in $\hbar$, the second line gives $[t_{ji},s_{lk}]=\delta_{il}s_{jk}-\delta_{kj}s_{li}$, which is the commutator in $\mathfrak{gl}_N[\epsilon]/(\epsilon^2)$, and the first line reflects $[s_{ij},s_{kl}]=0$.

The relations \eqref{RTT_components} are independent of $\hbar$ after the rescaling $T^1(u)=\hbar\,\mathcal{T}(u)$: they become
\begin{equation}
    \begin{aligned}
         & [\mathcal{T}_{ij}(u),T^0_{kl}(v)] = \frac{1}{u-v}\big(T^0_{kj}(v)T^0_{il}(u)-T^0_{kj}(u)T^0_{il}(v)\big) \;,                                                                                       \\
         & [\mathcal{T}_{ij}(u),\mathcal{T}_{kl}(v)] = \frac{1}{u-v}\big(\mathcal{T}_{kj}(v)T^0_{il}(u)+T^0_{kj}(v)\mathcal{T}_{il}(u)-T^0_{kj}(u)\mathcal{T}_{il}(v)-\mathcal{T}_{kj}(u)T^0_{il}(v)\big) \;,
    \end{aligned}
\end{equation}
together with the commutativity of $T^0$. This agrees with the observation of \cite{Abedin:2024cqs} that $\hbar$ can be absorbed into a rescaling of $\mathfrak{g}^\vee$, as expected from the power counting of \cref{sec:Rmatrix}. The $T^0_{ij}(u)$ generate a commutative algebra, on which the $\mathcal{T}_{ij}(u)$ act by derivations, in agreement with the smash product structure mentioned above.

The coproduct is obtained, as for the ordinary Yangian \cite{Costello:2018gyb}, by letting the auxiliary line cross two line operators. This gives $\Delta(T(u))=T(u)\dot{\otimes}T(u)$, where the matrix product is taken in $\mathfrak{gl}_N[\eta]/(\eta^2)$:
\begin{equation}
    \Delta(T^0_{ij}(u)) = \sum_k T^0_{ik}(u)\otimes T^0_{kj}(u) \;, \qquad \Delta(T^1_{ij}(u)) = \sum_k\big(T^1_{ik}(u)\otimes T^0_{kj}(u)+T^0_{ik}(u)\otimes T^1_{kj}(u)\big) \;.
\end{equation}
At first order in $\hbar$, the antisymmetric part of $\Delta(t_{ji}[1])$ obtained from the $u^{-2}$ term of this formula agrees with that of \eqref{coproduct} up to the sign of $\hbar$, which depends on the orientation of the auxiliary line. As for $Y(\mathfrak{gl}_N)$, the level-one generators defined by the RTT presentation and by \eqref{coproduct} differ by a quadratic expression in level-zero generators.

We propose that the algebra defined by \eqref{RTT_components}, where $T^0(u)-1$ and $T^1(u)$ are taken to be series in $u^{-1}$ of the form $\hbar u^{-1}(\dots)[[u^{-1}]]$, is isomorphic to the cotangent Yangian $Y_\hbar(\mathfrak{gl}_N[\epsilon]/(\epsilon^2))$ of \cite{Abedin:2024cqs}. It reduces to $U(\mathfrak{d}[z])$ at leading order, carries the coproduct above, and has \eqref{exact_R_gl} as its $R$-matrix in the fundamental representation. We leave a proof, for instance by a PBW-type argument as for $Y(\mathfrak{gl}_N)$, to future work.

For $\mathfrak{sl}_N$ one expects to impose, in addition, a condition on a suitable analogue of the quantum determinant. For $\mathfrak{so}_N$ and $\mathfrak{sp}_{2N}$ the situation is different. The $R$-matrix of $Y(\mathfrak{g})$ in the vector representation is no longer linear in $\hbar$, so the argument leading to \eqref{exact_R_gl} does not apply directly. However, \eqref{R_truncation} still guarantees that the $R$-matrix between thickened vector representations is at most quadratic in $\hbar$. One can therefore try to determine it by imposing unitarity and the QYBE within the finite-dimensional space of $\mathfrak{d}$-invariant endomorphisms. We leave this to future work.

\subsection{Trigonometric Case}\label{sec:trig}
We now take $C=\mathbb{C}^\times$ with coordinate $\zeta=e^{z}$ and the one-form $\d\zeta/\zeta$, which has poles at $\zeta=0$ and $\zeta=\infty$. As in \cite{Costello:2018gyb}, we have to impose boundary conditions there: the restrictions of the gauge field to $\zeta=0$ and $\zeta=\infty$ should lie in Lagrangian subalgebras $\mathfrak{l}_0,\mathfrak{l}_\infty\subset\mathfrak{d}$ with $\mathfrak{d}=\mathfrak{l}_0\oplus\mathfrak{l}_\infty$, so that there are no zero modes. For a simple Lie algebra this requires some care, and in \cite{Costello:2018gyb} an additional abelian gauge field was introduced to make the Cartan part work. For $\mathfrak{d}$ there is a canonical choice, since $(\mathfrak{d},\mathfrak{g},\mathfrak{g}^\vee)$ is itself a Manin triple ($\mathfrak{d}$ is the Drinfeld double of $\mathfrak{g}$ with zero cobracket). We choose
\begin{equation}
    \mathfrak{l}_0=\mathfrak{g}^\vee \ \ (A|_{\zeta=0}=0) \;, \qquad \mathfrak{l}_\infty=\mathfrak{g} \ \ (B|_{\zeta=\infty}=0) \;.
\end{equation}
The corresponding classical $r$-matrix is
\begin{equation}
    r(\zeta_1,\zeta_2) = \frac{\zeta_1\,\Omega_{\mathfrak{g}\otimes\mathfrak{g}^\vee}+\zeta_2\,\Omega_{\mathfrak{g}^\vee\otimes\mathfrak{g}}}{\zeta_1-\zeta_2} = \Omega_{\mathfrak{g}\otimes\mathfrak{g}^\vee}+\frac{c_{\mathfrak{d}}}{\zeta_1/\zeta_2-1} \;, \label{trig_r}
\end{equation}
where $\Omega_{\mathfrak{g}\otimes\mathfrak{g}^\vee}=\sum_a t^a\otimes s^a$ and $\Omega_{\mathfrak{g}^\vee\otimes\mathfrak{g}}=\sum_a s^a\otimes t^a$. As $\zeta_1\to \zeta_2$ its singular part reduces to the rational $r$-matrix $c_{\mathfrak{d}}/z_{12}$. As $\zeta_1\to 0$ it tends to $-\Omega_{\mathfrak{g}^\vee\otimes\mathfrak{g}}$, so a line near $\zeta=0$ couples only through $\mathfrak{l}_0=\mathfrak{g}^\vee$, while as $\zeta_1\to\infty$ only $\mathfrak{l}_\infty=\mathfrak{g}$ survives. The $r$-matrix \eqref{trig_r} satisfies the CYBE, because $r_0=\Omega_{\mathfrak{g}\otimes\mathfrak{g}^\vee}$ is the canonical element of the Drinfeld double, which solves the CYBE and satisfies $r_0+r_0^{21}=c_{\mathfrak{d}}$. The boundary conditions are preserved by constant gauge transformations in $\mathfrak{g}$, but not by those in $\mathfrak{g}^\vee$, which shift $B$ by $[A,\tilde{\alpha}]$. Accordingly, \eqref{trig_r} is $\mathfrak{g}$-invariant but not $\mathfrak{d}$-invariant. The opposite choice $\mathfrak{l}_0=\mathfrak{g}$, $\mathfrak{l}_\infty=\mathfrak{g}^\vee$ exchanges the roles of the two terms.

For $\mathfrak{gl}_N$ in the thickened fundamental representation, \eqref{trig_r} becomes $r=c_{12}P$ with
\begin{equation}
    c_{12} \coloneqq \frac{\zeta_1\eta_2+\zeta_2\eta_1}{\zeta_1-\zeta_2} \;,
\end{equation}
and exponentiating this tree-level term gives an exact solution of the QYBE:
\begin{equation}
    R(\zeta_1,\zeta_2) = \exp\left(\hbar\, c_{12}P\right) = \left(1+\frac{\hbar^2\zeta_1\zeta_2\,\eta_1\eta_2}{(\zeta_1-\zeta_2)^2}\right)\left(1+\hbar\,c_{12}P\right) \;. \label{exact_R_trig}
\end{equation}
To see this, note that the $c_{ij}$ commute with each other and with the permutations, and that $P_{12}P_{13}=P_{13}P_{23}=P_{23}P_{12}$ and $P_{13}P_{12}=P_{12}P_{23}=P_{23}P_{13}$. The scalar prefactors again drop out. Hence the QYBE at order $\hbar^2$ reduces to the identity $c_{12}c_{13}+c_{13}c_{23}=c_{12}c_{23}$. One verifies this identity directly using $\eta_i^2=0$. The order-$\hbar^3$ part holds trivially because $P_{12}P_{13}P_{23}=P_{23}P_{13}P_{12}$. Unitarity, $R_{12}(\zeta_1,\zeta_2)R_{21}(\zeta_2,\zeta_1)=1$, follows from $c_{21}(\zeta_2,\zeta_1)=-c_{12}(\zeta_1,\zeta_2)$. We have not shown that this solution is the full crossing amplitude of the Wilson lines: the boundary conditions break $\mathfrak{d}$-invariance, so the argument used in the rational case does not fix the higher-order terms. The trigonometric RTT relations take the same form as \eqref{RTT}, with \eqref{exact_R_trig} in place of the rational $R$-matrix. Other boundary conditions, for instance those built from Borel subalgebras of $\mathfrak{g}$ as in \cite{Costello:2018gyb}, are also possible and would lead to $R$-matrices of a different form.

\subsection{Integrable Spin Chains and Logarithmic Structure}\label{sec:integrable}
The solutions \eqref{exact_R_gl} and \eqref{exact_R_trig} define integrable spin chains in the usual way. We discuss the rational case; the trigonometric case is analogous. Consider $L$ Wilson lines in the thickened fundamental representations $V_j=\mathbb{C}^N[\eta_j]/(\eta_j^2)$ at positions $z_j$, $j=1,\dots,L$, crossed by an auxiliary line in $V_0$ at $u$. The monodromy matrix
\begin{equation}
    T_0(u) = R_{0L}(u-z_L)\cdots R_{01}(u-z_1) = \sum_{i,j}E_{ij}\otimes\big(T^0_{ij}(u)+\eta_0T^1_{ij}(u)\big)
\end{equation}
gives a representation of \eqref{RTT_components} on $W=V_1\otimes\cdots\otimes V_L$. Since $T_0(u)$ takes values in $\mathfrak{gl}_N[\eta_0]/(\eta_0^2)\otimes\End(W)$, where $\mathbb{C}[\eta_0]/(\eta_0^2)$ is a commutative ring, there are \emph{two} transfer matrices,
\begin{equation}
    \tau^0(u) \coloneqq \sum_i T^0_{ii}(u) \;, \qquad \tau^1(u) \coloneqq \sum_i T^1_{ii}(u) \;,
\end{equation}
obtained by composing the trace over $\mathbb{C}^N$ with the two linear functionals on $\mathbb{C}[\eta_0]/(\eta_0^2)$. For any such functional $\phi$, the map $X\mapsto(\phi\otimes\mathrm{tr})(X)$ is cyclic on $\mathfrak{gl}_N[\eta_0]/(\eta_0^2)$, and the standard argument based on \eqref{RTT} shows that
\begin{equation}
    [\tau^a(u),\tau^b(v)]=0 \;, \qquad a,b\in\{0,1\} \;.
\end{equation}
This can also be checked directly from \eqref{RTT_components}.

These operators have a trivial spectrum. Each $R_{0j}$ reduces to the identity when all $\eta$'s are set to zero, and the $\eta_j$'s raise the total $\eta$-degree on $W$, which is at most $L$. Therefore,
\begin{equation}
    \tau^0(u) = N+(\text{nilpotent}) \;, \qquad \tau^1(u) = \hbar\sum_{j=1}^L\frac{1}{u-z_j}+(\text{nilpotent}) \;,
\end{equation}
where the nilpotent parts commute and their $(L+1)$-st powers vanish. The leading term of $\tau^1(u)$ comes from $T^1(u)\supset\hbar\sum_jP_{0j}/(u-z_j)$. The non-trivial information is therefore in the Jordan structure. For example, for $N=2$ and $L=2$, $\tau^1(u)$ has a single eigenvalue with Jordan blocks of size up to $3=L+1$. The size of the Jordan blocks grows with the length of the chain, just as the Loewy length of the tensor product does (\cref{app:Takiff}).

The same structure appears in the quasi-classical limit. The Gaudin Hamiltonians associated with the classical $r$-matrix $c_{\mathfrak{d}}/z$,
\begin{equation}
    H_j = \sum_{k\neq j}\frac{(\eta_j+\eta_k)P_{jk}}{z_j-z_k} = \eta_j\,G_j+\sum_{k\neq j}\frac{\eta_kP_{jk}}{z_j-z_k} \;, \qquad G_j\coloneqq\sum_{k\neq j}\frac{P_{jk}}{z_j-z_k} \;,
\end{equation}
commute with each other by the CYBE, and they are nilpotent. The ordinary $\mathfrak{gl}_N$ Gaudin Hamiltonians $G_j$ appear as the $\eta_j$-components of the $H_j$, and hence in the off-diagonal blocks of the Jordan structure.

A similar phenomenon occurs in logarithmic conformal field theory, which is characterized by reducible but indecomposable representations on which $L_0$ acts non-semisimply. Conformal field theories based on Takiff (super)algebras were studied in \cite{Babichenko:2012uq}, where it was found that $L_0$-Jordan blocks of increasing rank appear in iterated tensor products, as in the spin chains above. Whether the spin chains above arise from such logarithmic theories, for instance through the boundary chiral algebras mentioned in \cref{sec:conclusion}, remains an open question.

\section{4d HT BF-\texorpdfstring{$\beta\gamma$}{\unichar{"03B2}\unichar{"03B3}} System and Cotangent Super Yangian}\label{sec:matter}
We now include hypermultiplets in the representation $R\oplus R^\vee$ of the gauge group $G$. Recall from \cref{sec:HTtwist} that the twisted theory is the BF-$\beta\gamma$ system
\begin{equation}
    S = \frac{1}{2\pi}\int \d z\wedge\Big(\langle B,F(A)\rangle+\langle\beta,\d_A\gamma\rangle\Big) \;.
\end{equation}
This theory is again a 4d Chern-Simons theory, now for a Lie superalgebra \cite{Abedin:2024cqs}. Four-dimensional Chern-Simons theory with a gauge supergroup and the associated superspin chains have been studied in \cite{Boujakhrout:2022anp,Boujakhrout:2023ato,Boujakhrout:2023qlz,Saidi:2024ddz}. Let
\begin{equation}
    \mathfrak{g}_R\coloneqq\mathfrak{g}\ltimes\Pi R \;,
\end{equation}
where $\Pi R$ is the representation $R$ with odd parity, regarded as an abelian ideal, and let $\mathfrak{d}_R\coloneqq T^*\mathfrak{g}_R=\mathfrak{g}_R\ltimes\mathfrak{g}_R^\vee$ with $\mathfrak{g}_R^\vee=\mathfrak{g}^\vee\oplus\Pi R^\vee$. In the $\mathbb{Z}$-graded language, $\mathfrak{g}_R=\mathfrak{g}\ltimes R[-1]$, and the theory is Chern-Simons theory for $T^*(G\ltimes R[-1])$, as observed in \cite{Abedin:2024cqs}. The fields combine into
\begin{equation}
    \widehat{A}\coloneqq A+\gamma \;, \qquad \widehat{B}\coloneqq B+\beta \;,
\end{equation}
valued in $\mathfrak{g}_R$ and $\mathfrak{g}_R^\vee$, respectively. The parities are consistent with the identification \eqref{matter_identify}. For instance, the zero-form part of $\gamma$ is the scalar $\tilde{q}^\dagger$, and the one-form part along $\Sigma$ is the fermion $\sigma$, with parity opposite to that of the corresponding components of $A$. Since $[\Pi R,\Pi R]=0$, we have $F(\widehat{A})=F(A)+\d_A\gamma$, and therefore
\begin{equation}
    S=\frac{1}{2\pi}\int\d z\wedge\langle\widehat{B},F(\widehat{A})\rangle \;,
\end{equation}
where $\langle\,,\rangle$ is the canonical (even, supersymmetric, invariant) pairing between $\mathfrak{g}_R$ and $\mathfrak{g}_R^\vee$. This is the HT BF theory of \cref{sec:lines} with $\mathfrak{g}$ replaced by $\mathfrak{g}_R$. The tree-level propagator and Wilson-line exchange use the graded tensor product and the super Casimir element $c_{\mathfrak{d}_R}$ of the canonical pairing, which includes the terms pairing $\Pi R$ with $\Pi R^\vee$. Thus the tree-level $R$-matrix is $1+\hbar(\rho_1\otimes\rho_2)(c_{\mathfrak{d}_R})/z$, the classical $r$-matrix solves the CYBE, and the OPE gives the coproduct \eqref{coproduct}. These tree-level results suggest that the quantum Wilson lines are controlled by the cotangent super Yangian $Y_\hbar(T^*\mathfrak{g}_R)$. The construction of \cite{Abedin:2024cqs} applies to DG Lie algebras such as $\mathfrak{g}_R$, and it was conjectured there that the resulting Hopf algebra is isomorphic to $Y_\hbar(T^*\mathfrak{g}_R)$.

\paragraph{Framing anomaly and the beta function.} The framing anomaly of \cref{sec:framing} is governed by $\mathsf{C}=g^{-1}\kappa/2$, where $\kappa$ is the Killing form. The one-loop framing-anomaly computation of \cref{sec:framing} extends to Lie superalgebras using the graded Feynman rules. The Koszul signs in the contraction of the two structure constants give the color factor $\kappa(x,y)=\mathrm{str}_{\mathfrak{d}_R}(\mathrm{ad}_x\mathrm{ad}_y)$, the super Killing form of $\mathfrak{d}_R$. For any Lie superalgebra $\mathfrak{a}$, the Killing form of $T^*\mathfrak{a}$ is
\begin{equation}
    \kappa_{T^*\mathfrak{a}}(x,y) = 2\,\kappa_{\mathfrak{a}}(x,y) \ \ (x,y\in\mathfrak{a}) \;, \qquad \kappa_{T^*\mathfrak{a}}=0 \ \text{ otherwise} \;,
\end{equation}
since $\mathrm{ad}$ of an element of $\mathfrak{a}^\vee$ maps $\mathfrak{a}\to\mathfrak{a}^\vee$ and $\mathfrak{a}^\vee\to 0$. For $\mathfrak{a}=\mathfrak{g}_R$, the elements of $\Pi R$ are ad-nilpotent in the same way, and for $x,y\in\mathfrak{g}$ the odd directions contribute with a minus sign:
\begin{equation}
    \kappa_{\mathfrak{g}_R}(x,y) = \mathrm{tr}_{\mathfrak{g}}(\mathrm{ad}_x\mathrm{ad}_y)-\mathrm{tr}_R(\rho_R(x)\rho_R(y)) = \big(2\mathsf{h}^{\vee}-2T(R)\big)(x,y) \;,
\end{equation}
where the invariant form is normalized so that $\mathrm{tr}_R(\rho_R(x)\rho_R(y))=2T(R)(x,y)$ with $T(R)$ the Dynkin index of $R$, and $\mathrm{tr}_{\mathfrak{g}}(\mathrm{ad}_x\mathrm{ad}_y)=2\mathsf{h}^{\vee}(x,y)$. Hence
\begin{equation}
    \mathsf{C} = \big(2\mathsf{h}^{\vee}-2T(R)\big)\begin{pmatrix} 0&0\\ 1&0\end{pmatrix} \;,
\end{equation}
where the lower-left entry acts as the identity on $\mathfrak{g}$ and as zero on $\Pi R$. This reduces to the result of \cref{sec:framing} when $R=0$. The coefficient $2\mathsf{h}^{\vee}-2T(R)$ is the one-loop beta function coefficient of the 4d $\mathcal{N}=2$ gauge theory with hypermultiplets in $R\oplus R^\vee$.\footnote{One-loop Feynman diagrams in 4d Chern-Simons theory are also related to RG flows in a different way: with surface defects, they determine the one-loop RG flow of the resulting two-dimensional integrable field theories \cite{Ashwinkumar:2026fkz}.} For example, $\mathrm{SU}(N)$ with $N_f$ fundamental hypermultiplets gives $2N-N_f$. The framing anomaly and the associated shift therefore vanish at one loop for superconformal gauge theories, such as $\mathrm{SU}(N)$ with $N_f=2N$ or $\mathcal{N}=4$ SYM, where $R$ is the adjoint representation. In the latter case $\mathfrak{g}_R=\mathfrak{g}\otimes\mathbb{C}[\delta]$ with $\delta$ odd, and, identifying $\mathfrak{g}^\vee\cong\mathfrak{g}$ by the invariant form, $T^*\mathfrak{g}_R\cong\mathfrak{g}\otimes\mathbb{C}[\delta',\delta]$ with a second odd generator $\delta'$. Here $\Pi\mathfrak{g}^\vee$ and $\mathfrak{g}^\vee$ correspond to $\delta'\mathfrak{g}$ and $\delta'\delta\,\mathfrak{g}$, so that the even nilpotent element $\epsilon$ of \cref{sec:lines} is $\delta'\delta$. In the $\mathbb{Z}$-graded language $\delta$ and $\delta'$ have degrees $1$ and $-1$, in agreement with the proposal of \cite{Costello:2013zra} that the $\mathcal{N}=4$ theory leads to a Yangian built from $\mathfrak{g}[\epsilon,\delta]$, where the odd $\epsilon$ of \cite{Costello:2013zra} is our $\delta'$.

\paragraph{Example: $\mathcal{N}=2$ SQED and $Y(\mathfrak{gl}(1|1))$.} The simplest example is $G=\mathrm{U}(1)$ with a single hypermultiplet of charge $1$. Then $\mathfrak{g}_R$ is spanned by an even $n$ and an odd $\psi$ with $[n,\psi]=\psi$, and $\mathfrak{g}_R^\vee$ by an even $e$ and an odd $\chi$. The brackets of $T^*\mathfrak{g}_R$ are
\begin{equation}
    [n,\psi]=\psi \;, \qquad [n,\chi]=-\chi \;, \qquad [\psi,\chi]=e \;, \qquad e \ \text{central} \;,
\end{equation}
up to normalization. Hence $T^*\mathfrak{g}_R\cong\mathfrak{gl}(1|1)$, via $n\mapsto\frac{1}{2}(E_{11}-E_{22})$, $\psi\mapsto E_{12}$, $\chi\mapsto E_{21}$, $e\mapsto E_{11}+E_{22}$. Under this isomorphism the canonical pairing becomes the supertrace form, $\mathrm{str}(XY)$. Consequently, in the fundamental representation $\mathbb{C}^{1|1}$ the Casimir acts as the super permutation $P^s$, and the tree-level $R$-matrix $1+\hbar P^s/z$ has the same form as the standard rational $R$-matrix of $Y(\mathfrak{gl}(1|1))$ \cite{Nazarov1991}. Superspin chains with $\mathrm{SL}(m|n)$ symmetry, which are closely related to this case, were obtained from 4d Chern-Simons theory with a gauge supergroup in \cite{Boujakhrout:2022anp,Boujakhrout:2023ato,Boujakhrout:2023qlz}. Twisted $\mathcal{N}=2$ SQED thus reproduces $Y(\mathfrak{gl}(1|1))$ at tree level; identifying the full algebra of Wilson lines would require the quantum corrections. Here the central element $e\in\mathfrak{g}_R^\vee$ acts invertibly, which is possible because $\mathfrak{g}$ is abelian, so the truncation argument of \cref{sec:Rmatrix} does not apply. Finally, $2\mathsf{h}^{\vee}-2T(R)=-2T(R)\neq 0$, as expected for an infrared-free theory.

\paragraph{Remarks.} The diagrammatic argument of \cref{sec:anomaly} for the vanishing of the one-loop anomalies of straight Wilson lines only uses the propagator two-forms, and applies to $\mathfrak{g}_R$ as well. Other statements of \cref{sec:lines,sec:yangian} relied on $\mathfrak{g}$ being simple or semisimple and have to be revisited for $\mathfrak{g}_R$. These include the cohomological classification of anomalies in \cref{app:cohomology}, the nilpotency of $\mathfrak{g}_R^\vee$ on finite-dimensional representations (which fails in the abelian example above) and the truncation of perturbation theory. Non-perturbatively, the category of line operators is expected to be that of $G(\mathcal{O})$-equivariant coherent sheaves on the BFN space $\mathcal{R}_{G,R}$ \cite{Braverman:2016wma,Cautis:2018gzt}. The perturbative Wilson lines studied here should correspond to its formal completion along the identity, as proposed in \cite{Abedin:2024cqs}; SQED, where both sides are computable, would be a good test case.

\section{Dimensional Reductions and \texorpdfstring{$\Omega$}{\unichar{"03A9}}-Deformation}\label{sec:reductions}
In this section we discuss how the structures found in \cref{sec:lines,sec:yangian,sec:matter} behave under dimensional reduction and $\Omega$-deformation. The four-dimensional theory on $\Sigma\times C$ has two topological directions along $\Sigma$ and one complex direction along $C$, and each of the three operations below keeps a different part of the structure. Reducing along a circle in $\Sigma$ gives the HT-twisted 3d $\mathcal{N}=4$ theory. When the 4d theory is placed on $\Sigma=\mathbb{R}_t\times S^1_x$, a Wilson line wrapping $S^1_x$ acts on the space of states as a transfer matrix of \cref{sec:integrable}, and from the 3d point of view it is a local operator. Reducing along a circle in $C$ gives a topological 3d theory, in which the trigonometric $R$-matrix of \cref{sec:trig} reduces to a constant $R$-matrix associated with the Drinfeld double of $U(\mathfrak{g})$. Finally, the $\Omega$-deformation along $\Sigma$ leads to a two-dimensional chiral algebra on $C$, and the coefficient of the framing anomaly of \cref{sec:matter} reappears as the obstruction to its BRST reduction. The reduced actions are derived explicitly, but several statements about line operators below are expectations that we have not checked by direct computation.

Three-dimensional $\mathcal{N}=4$ gauge theories are dimensional reductions of four-dimensional $\mathcal{N}=2$ theories, and their twists have been studied extensively \cite{Blau:1996bx,Rozansky:1996bq,Kapustin:2008sc,Kapustin:2009cd,Kapustin:2010ag,Garner:2022vds}. Topics studied include Coulomb branches and boundary conditions \cite{Bullimore:2015lsa,Braverman:2016wma,Bullimore:2016nji}, boundary vertex algebras \cite{Gaiotto:2016wcv,Costello:2018fnz,Costello:2018swh,Garner:2022rwe,Ballin:2023rmt,Beem:2023dub,Ferrari:2023fez}, and line operators and mirror symmetry \cite{Dimofte:2019zzj,Creutzig:2021ext,Hilburn:2021akd,Gammage:2022caj,Ballin:2023rmt}. Here we consider the two possible dimensional reductions of the 4d BF-$\beta\gamma$ system and compare the results.

\subsection{Reduction along a Topological Direction}\label{sec:red_top}
Set $\Sigma = \mathbb{R}_t\times S^1_x$ and reduce along $S^1_x$. For fields independent of $x$, we have $\Omega_{\mathrm{HT}}^{\bullet}(\Sigma\times C)= \Omega_{\mathrm{HT}}^{\bullet}(\mathbb{R}_t\times C)\oplus \d x\wedge \Omega_{\mathrm{HT}}^{\bullet}(\mathbb{R}_t\times C)$. Here the subscript HT means $\Omega_{\mathrm{HT}}^{\bullet}(\mathbb{R}\times C) \coloneqq \Omega^{\bullet}(\mathbb{R}\times C)/\d z$. Decomposing the fields as
\begin{equation}
    \begin{gathered}
        \mathrm{A} = A+\Phi\d x , \ \ \ \mathrm{B} = \Lambda  + B\d x,\\
        \gamma = X+\Psi_Y \d x , \ \  \beta = -Y+\Psi_X\d x \;,
    \end{gathered}
\end{equation}
where the 3d fields on the right-hand sides are again inhomogeneous forms, and $\d z$ is absorbed in $\mathrm{B}$ and $\beta$ as in \cref{sec:HTtwist}, we obtain the reduced action, up to an overall normalization,
\begin{equation}
    S_{\mathrm{red,HT}} = \int \left(\langle B,F(A)\rangle+\langle\Lambda,\d_{A}\Phi\rangle + \langle\Psi_X,\d_{A}X \rangle+\langle\Psi_Y,\d_A Y\rangle -\langle Y,\Phi X\rangle\right) \;.
\end{equation}
This is the action of HT-twisted 3d $\mathcal{N}=4$ gauge theory as presented at the beginning of section 4 of \cite{Garner:2022vds}.

\paragraph{Wrapped Wilson lines and transfer matrices.} Consider first the 4d theory on $\Sigma=\mathbb{R}_t\times S^1_x$, before any reduction. A Wilson line along $\mathbb{R}_t$ at a point $z\in C$ is a line operator of the effective 3d theory, while a Wilson line wrapping $S^1_x$ at a point $(t_0,u)\in\mathbb{R}_t\times C$ is a local operator of it. In the presence of Wilson lines along $\mathbb{R}_t$ at $z=z_1,\dots,z_L$, the wrapped line crosses each of them once. It therefore acts on the space of states on the slice $t=t_0$ by the trace of the monodromy matrix $T_0(u)$ of \cref{sec:integrable}, which is a transfer matrix, as in \cite{Costello:2017dso,Costello:2018gyb}. Two wrapped lines at different points $u\neq v$ of $C$ can be moved past each other along $\mathbb{R}_t$, which explains $[\tau^a(u),\tau^b(v)]=0$. For a wrapped line in the thickened auxiliary representation $V_0$, the two transfer matrices $\tau^0(u)$ and $\tau^1(u)$ are two local operators obtained from the same wrapped line, by combining the trace over $\mathbb{C}^N$ with the two linear functionals on $\mathbb{C}[\eta_0]/(\eta_0^2)$. The ordinary trace over $V_0$ gives only $2\tau^0(u)$; the operator $\tau^1(u)$ is also gauge invariant, since the corresponding functional on $\mathfrak{gl}_N[\eta_0]/(\eta_0^2)$ is cyclic. On the other hand, lines along $\mathbb{R}_t$ at different points of $C$ can no longer cross each other, since only one topological direction is left. Their fusion, as their positions on $C$ approach each other, is still described by the coproduct of \cref{sec:coproduct}, but the $R$-matrix no longer acts as a braiding among them.

The reduced action above keeps only the modes independent of $x$. In this theory, the wrapped Wilson line becomes a local operator built from $\Phi$, and we expect it to act on the states in the same way, since the 4d theory is topological along $\Sigma$. We have not verified this by a direct computation in the reduced theory, which would require showing that the exchange between $\Phi$ and the lines along $\mathbb{R}_t$ reproduces $R(u-z_j)$. We also note that, for a circle of finite size, the scalar $\Phi$ is replaced by the (complexified) holonomy around $S^1_x$, which is valued in the group rather than in the Lie algebra, so that the compactified theory differs non-perturbatively from the strictly three-dimensional one.

The 't Hooft lines of the 4d theory wrapping $S^1_x$ similarly become monopole operators. Together with the wrapped Wilson lines, they generate an algebra of local operators described mathematically by the BFN construction \cite{Braverman:2016wma}. Its K-theoretic version corresponds to the compactification on $S^1_x$, while the homological version corresponds to the strictly three-dimensional theory. We leave a comparison of the perturbative structures found here with this construction for future work.

\subsection{Reduction along the Holomorphic Direction}\label{sec:red_hol}
Take $C$ to be a cylinder with coordinate $z=s+i\vartheta$, $\vartheta\sim\vartheta+2\pi$, and consider fields independent of $\vartheta$. Modulo $\d z$ we have $\d\bar{z}\equiv 2\,\d s$, and $\bar{\partial}_C$ acts on functions of $s$ as $\d s\,\partial_s$. The complex $\Omega^\bullet_{\mathrm{HT}}(\Sigma\times C)$ therefore reduces to the ordinary de Rham complex of $\Sigma\times\mathbb{R}_s$, while the integral of $\d z$ over the circle gives a constant. Thus $A,B,\beta,\gamma$ all become ordinary differential forms on the reduced 3d manifold, and, up to an overall normalization, the action becomes
\begin{equation}
    S_{\mathrm{red,T}} = \int \left(\langle B,F(A)\rangle + \langle\beta,\d_{A}\gamma\rangle\right) \;.
\end{equation}
This is the B-twisted 3d $\mathcal{N}=4$ gauge theory described in section 4.2 of \cite{Garner:2022vds}. For 4d Chern-Simons theory on $\Sigma\times\mathbb{C}^\times$, a related reduction along the angular direction of $\mathbb{C}^\times$, which gives 3d Chern-Simons theory, was discussed in \cite{Yamazaki:2019prm}.

\paragraph{Constant $R$-matrix and the Drinfeld double.} The reduction along a circle in $C$ is closely related to the trigonometric $R$-matrix of \cref{sec:trig}. For $C=\mathbb{C}^\times$ with the boundary conditions $\mathfrak{l}_0=\mathfrak{g}^\vee$ and $\mathfrak{l}_\infty=\mathfrak{g}$, the reduction along the angular direction of $\mathbb{C}^\times$ gives a topological BF theory on $\Sigma\times\mathbb{R}_{\log|\zeta|}$, with boundary conditions given by $\mathfrak{g}^\vee$ and $\mathfrak{g}$ at the two ends. Wilson lines in such a 3d BF theory with boundaries were shown to realize solutions of the QYBE in \cite{Aamand:2023ewa}. In the 4d description, two Wilson lines whose radial positions are far apart correspond to the limits $\zeta_1/\zeta_2\to\infty$ and $\zeta_1/\zeta_2\to 0$ of \eqref{trig_r}, in which $r\to\Omega_{\mathfrak{g}\otimes\mathfrak{g}^\vee}$ and $r\to-\Omega_{\mathfrak{g}^\vee\otimes\mathfrak{g}}$, respectively. For $\mathfrak{gl}_N$ in the thickened fundamental representation we have $c_{12}\to\eta_2$ and $c_{12}\to-\eta_1$ in these two limits, and the solution \eqref{exact_R_trig} becomes
\begin{equation}
    \begin{split}
        R^{\infty}\coloneqq\lim_{\zeta_1/\zeta_2\to\infty}R(\zeta_1,\zeta_2) & =\exp\big(\hbar\,(\rho_1\otimes\rho_2)(\Omega_{\mathfrak{g}\otimes\mathfrak{g}^\vee})\big)=1+\hbar\,\eta_2P \;, \\
        \lim_{\zeta_1/\zeta_2\to 0}R(\zeta_1,\zeta_2)                        & =\big(R^{\infty}_{21}\big)^{-1} \;.
    \end{split}
    \label{R_constant}
\end{equation}
The spectral parameter drops out, and $R^{\infty}$ solves the QYBE without spectral parameter and thus defines a braiding. The element $\exp(\hbar\,\Omega_{\mathfrak{g}\otimes\mathfrak{g}^\vee})$ is the universal $R$-matrix of the Drinfeld double of $U(\mathfrak{g})$ \cite{Drinfeld:1986in}, with the generators $s^a$ identified, up to a factor of $\hbar$, with exponential coordinates on the formal group of $G$. This plays the role that the quantum group $U_q(\mathfrak{g})$ plays for the trigonometric solutions associated with a semisimple Lie algebra \cite{Costello:2018gyb,Yamazaki:2019prm}. The rescaling symmetry $B\to\lambda B$, $\hbar\to\lambda\hbar$ of \cref{sec:Rmatrix} is also inherited by the 3d theory, where it truncates the perturbative expansion of Wilson lines in the same way. In \eqref{R_constant} the generators of $\mathfrak{g}^\vee$ act only on one of the two lines, so that, in the thickened representation, $R^\infty$ is linear in $\hbar$.

\subsection{\texorpdfstring{$\Omega$}{\unichar{"03A9}}-Deformation and Chiral Algebras}\label{sec:omega}
Another important aspect of HT-twisted 4d $\mathcal{N}=2$ gauge theories is their relation to the 4d/2d SCFT/VOA correspondence \cite{Beem:2013sza}. It was later explained that HT-twisted 4d $\mathcal{N}=2$ gauge theories produce a 2d gauged $\beta\gamma$ system upon $\Omega$-deformation \cite{Oh:2019bgz,Jeong:2019pzg}. In the BF-$\beta\gamma$ system, this can be seen by replacing the factor $(\Omega^{\bullet}(\Sigma),\d_{\Sigma})$ in the space of fields by its $S^1$-equivariant model\footnote{The prescription that the $\Omega$-deformation amounts to considering an equivariant complex in the BV formalism was proposed in section 11.8 of \cite{Costello:2016nkh}.} $\big(\Omega^{\bullet}(\Sigma)^{S^1}(\!(\varepsilon)\!),\d_{\Sigma}+\varepsilon\iota_V\big)$, where $V=i(w\partial_w-\bar{w}\partial_{\bar{w}})$ generates rotations of $\Sigma_w$ about $w=0$, and localization amounts to taking the equivariant cohomology of this complex. Assuming $\Sigma_w\simeq \mathbb{R}^2$, we have $H_{S^1}^{\bullet}(\Sigma_w)\cong H^{\bullet}_{S^1}(\{0\})$, and the unit class has the compactly supported representative
\begin{equation}
    \Theta_{\varepsilon} = f(|w|)+\frac{i}{2\varepsilon}\frac{f'(|w|)}{|w|}\d w\wedge \d\bar{w} \;.
\end{equation}
Here $f$ is a function of $|w|$ with compact support around $w=0$ and $f(0)=1$; the coefficient of the two-form is fixed by $(\d_\Sigma+\varepsilon\iota_V)\Theta_\varepsilon=0$, using $\iota_V(\d w\wedge\d\bar w)=2i|w|\,\d|w|$. Then $\int_\Sigma(\Theta_{\varepsilon})^n = -2\pi\varepsilon^{-1}$ for all $n\geq 1$. Writing the fields as
\begin{equation}
    A = \Theta_{\varepsilon}A_C, \ \ B=\Theta_{\varepsilon}B_C, \ \ \beta = \Theta_{\varepsilon}\beta_C, \ \ \gamma = \Theta_{\varepsilon}\gamma_C \;,
\end{equation}
and substituting them into the BF-$\beta\gamma$ action, we obtain
\begin{equation}
    S_C = -\frac{1}{\varepsilon}\int_C \d z\wedge \left( \left\langle B_C,\bar{\partial}_CA_C+\frac{1}{2}[A_C,A_C]\right\rangle +\left\langle \beta_C,\bar{\partial}_C\gamma_C+A_C\gamma_C\right\rangle\right) \;.
\end{equation}
The zero-form components $b=B_C^{0,0}$ and $c=A_C^{0,0}$ are the $bc$ ghosts, with $b\,\d z$ the antighost. We fix the gauge locally by choosing the Lagrangian subspace on which the $(0,1)$-form components of $A_C$, $B_C$, $\beta_C$ and $\gamma_C$ vanish. This leaves the ghost kinetic term $\langle b,\bar{\partial}_C c\rangle$ together with the $\beta\gamma$ system $\langle\beta_C^{0,0},\bar{\partial}_C\gamma_C^{0,0}\rangle$, and the gauge symmetry is implemented by the BRST charge. This is the gauged $\beta\gamma$ system.

\paragraph{Line operators and the BRST anomaly.} Line operators of the 4d theory can be included in the $\Omega$-background as follows. A Wilson line in $\Sigma_w$ that is compatible with the rotation symmetry has to wrap an orbit of $S^1$, i.e., a circle around the fixed point $w=0$. Since the theory is topological along $\Sigma$, such a line at $z\in C$ is expected to give a local operator inserted at $z$ in the two-dimensional theory on $C$, provided that its framing anomaly vanishes. The OPE of Wilson lines in \cref{sec:coproduct} should then be compatible with the OPE of the corresponding local operators. Lines that pass through or end at $w=0$ break the rotation symmetry. It would be interesting to understand whether they can nevertheless be included, and whether representations of the cotangent Yangian then give rise to modules of the chiral algebra. Koszul duality \cite{Paquette:2021cij} may provide a framework for making this precise.

The two-dimensional gauged $\beta\gamma$ system defines a chiral algebra only if its BRST charge is nilpotent at the quantum level. This requires the level of the $\mathfrak{g}$-current built from the $\beta\gamma$ system to cancel that of the $bc$ ghosts, which is the case precisely when $2\mathsf{h}^\vee-2T(R)=0$, i.e., when the 4d theory is superconformal \cite{Beem:2013sza}. This is the coefficient we found for the framing anomaly in \cref{sec:matter}. In both cases the coefficient is a supertrace over the fields of the 4d theory: the framing anomaly is computed from the Killing form of $T^*\mathfrak{g}_R$, and the BRST anomaly from the levels of the $bc$ and $\beta\gamma$ systems. The one-loop shift of the thickened spectral parameter in 4d and the obstruction to the chiral algebra in 2d therefore vanish for the same class of theories.

\section{Conclusion}\label{sec:conclusion}
In this paper we studied the holomorphic-topological twist of 4d $\mathcal{N}=2$ gauge theories from the viewpoint of 4d Chern-Simons theory. The twisted theory is an HT BF theory, equivalently a Chern-Simons theory for the cotangent Lie algebra $T^*\mathfrak{g}$ (or the cotangent Lie superalgebra $T^*\mathfrak{g}_R$ in the presence of matter), and its Wilson lines are governed by the cotangent Yangian. Since $T^*\mathfrak{g}$ is not semisimple, the perturbative analysis differs from the standard one: some cohomological arguments of \cite{Costello:2017dso} have to be replaced by explicit diagrammatic computations, the framing anomaly is absorbed into a shift of the spectral parameter along a nilpotent direction, which also cancels the one-loop anomaly of a class of junctions constructed in \cref{sec:junction}, and a rescaling symmetry truncates the perturbative expansion. For $\mathfrak{gl}_N$ we derived the exact rational $R$-matrix and constructed an exact trigonometric solution of the QYBE, both of the form $R=\exp(\hbar r)$. We also proposed an RTT presentation and obtained the associated coproduct. The resulting integrable systems have trivial spectra but non-trivial Jordan blocks. With matter, the framing-anomaly coefficient is proportional to the one-loop beta function coefficient. For $\mathcal{N}=2$ SQED, the tree-level $R$-matrix is that of $Y(\mathfrak{gl}(1|1))$.

We close with some open problems.

\paragraph{Boundary chiral algebras.} Upon reduction on a circle in the topological direction, the 4d theory becomes the HT-twisted 3d $\mathcal{N}=4$ theory of \cref{sec:red_top}. Its holomorphic boundary conditions support the vertex algebras of \cite{Costello:2018fnz} (see also \cite{Gaiotto:2016wcv,Dimofte:2017tpi,Costello:2018swh,Costello:2020ndc}), which for pure gauge theory are built from the affine algebra of $T^*\mathfrak{g}$. Such boundary vertex algebras have been studied for abelian gauge theories \cite{Kuwabara:2017vertex,Yoshida:2023wyt,Ballin:2023rmt,Beem:2023dub,Ferrari:2024dst,Arakawa:2026nut}, non-abelian gauge theories \cite{Arakawa:2023cki,Coman:2023xcq,Coman:2026cdx}, Chern-Simons-matter theories \cite{Creutzig:2021ext,Garner:2022rwe}, and rank-0 theories \cite{Gang:2021hrd,Gang:2023rei,Gang:2023ggt,Ferrari:2023fez}. Quantum vertex algebras quantizing them have been constructed from the double cotangent Yangian in \cite{Abedin:2025double}, and chiral extensions of the cotangent Yangian were studied in \cite{Zeng:2026xey}. It would be interesting to derive these structures from boundary conditions of the 4d theory, along the lines of our perturbative analysis, and to relate them to the $\Omega$-deformation of \cref{sec:omega} and to the logarithmic structures of \cref{sec:integrable}.

\paragraph{'t Hooft lines and S-duality.} We only discussed perturbative (Wilson) lines. In the full theory, 't Hooft and dyonic lines are expected to correspond to coherent sheaves on the affine Grassmannian or BFN space \cite{Kapustin:2006hi,Cautis:2018gzt}. For theories with S-duality, such as $\mathcal{N}=4$ SYM, S-duality exchanges the theories with gauge groups $G$ and ${}^LG$, where ${}^LG$ is the Langlands dual group with Lie algebra ${}^L\mathfrak{g}$ \cite{Kapustin:2006hi}. An open question is how the corresponding algebras for $\mathfrak{g}$ and ${}^L\mathfrak{g}$, which for $\mathcal{N}=4$ SYM are the cotangent super Yangians $Y_\hbar(T^*\mathfrak{g}_R)$ of \cref{sec:matter} with $R$ the adjoint representation, are related by non-perturbative effects.

\paragraph{Other Lie algebras and spectral curves.} The RTT presentation for $\mathfrak{so}_N$, $\mathfrak{sp}_{2N}$ and exceptional algebras, the elliptic case ($C$ an elliptic curve), and boundary conditions that interpolate between the Manin triple $(\mathfrak{d},\mathfrak{g},\mathfrak{g}^\vee)$ and Borel-type boundary conditions remain to be worked out.

\paragraph{Quantizable Wilson lines.} We found a sufficient condition for the cancellation of two-loop anomalies. It holds for all representations of Loewy length at most two and, when $\mathfrak{g}=\mathfrak{sl}_2$, for all finite-dimensional representations. A complete classification of quantizable Wilson lines, and a systematic treatment of anomalies in the presence of matter, are left for future work.

\paragraph{Comparison with the algebraic construction.} We expect that the rational $R$-matrix \eqref{exact_R_gl} and the trigonometric solution \eqref{exact_R_trig} coincide, up to normalization and twists, with evaluations of the universal $R$-matrices of \cite{Abedin:2024cqs}, and we proposed that the RTT relations \eqref{RTT_components} give a presentation of $Y_\hbar(\mathfrak{gl}_N[\epsilon]/(\epsilon^2))$. Proving these statements, for instance by a PBW-type argument, would put the results of \cref{sec:yangian} on a firmer footing. It would also be useful to extend the anomaly analysis of \cref{sec:lines} to non-semisimple $\mathfrak{g}$, such as $\mathfrak{gl}_N$ and $\mathfrak{g}_R$, where $\mathfrak{g}^\vee$ need not act nilpotently.

\section*{Acknowledgments}

M.Y.\ was supported in part by the World Premier International Research Center Initiative
(WPI), MEXT, Japan; JSPS KAKENHI Grant No.\ 23K25865; JST, Japan (CREST Grant
No.\ JPMJCR26XA, Moonshot R\&D Grant No.\ JPMJMS256E); and IBM-UTokyo sponsored
research.
D.Z.\ was supported by FoPM, WINGS Program, the University of Tokyo.
In the final stages of this project, the authors were assisted by large language models (Anthropic Claude and OpenAI ChatGPT) in the preparation of this manuscript, in the following ways:
(i) language editing, grammar and style corrections of the text written by the authors;
(ii) checking the manuscript for typos, inconsistencies in notation, and errors in equations and arguments;
(iii) expanding and completing parts of the text based on the authors' draft;
(iv) assisting in updating references.
All the content of this paper was reviewed and checked by the authors,
who take full responsibility for the content of this paper.

\appendix

\section{Details of the HT Twist}\label{app:twist}
In this appendix we collect the component expressions used in \cref{sec:HTtwist}. We use the Hermitian connection convention of \cite{Kapustin:2006hi}, so $\D=\d+iA$ on a field in the fundamental representation and $\D^2=iF$. In addition to exchanging the names of the coordinates, we take $\phi_{\bar w}$ to be the negative of the corresponding component in that reference. The connection in the BV convention of the main text is $i\mathcal{A}$.

\subsection{Vector Multiplet}\label{app:twist_vector}
A complete list of the twisted fields and their transformation rules was given in \cite{Kapustin:2006hi}, and we mostly follow its notation.

The bosonic fields are:
\begin{equation}
    A_{z},\ A_{\bar{z}},\ A_{w},\ A_{\bar{w}}, \ \phi_{w}, \ \phi_{\bar{w}} \;,
\end{equation}
and the fermionic fields are:
\begin{equation}
    \lambda_{w}, \ \lambda_{z}, \ \lambda_{\bar{z}w}, \ \lambda_{w\bar{w}}, \ \bar{\lambda}_{\bar{w}}, \ \bar{\lambda}_{z}, \ \bar{\lambda}_{\bar{z}\bar{w}}, \ \bar{\lambda}_{w\bar{w}} \;.
\end{equation}
The subscripts of these fields indicate their form degrees on $C_z\times \Sigma_w$.

The action of the supercharge $Q_t$ on these fields is given by
\begin{equation}
    \begin{gathered}
        Q_t A_{w} = -t\lambda_w, \quad Q_tA_{\bar{w}} = -i\bar{\lambda}_{\bar{w}}, \\
        Q_t A_z = i\bar{\lambda}_{z} + t\lambda_z, \quad Q_{t}A_{\bar{z}}=0, \\
        Q_t \phi_w = \lambda_w , \quad Q_t\phi_{\bar{w}}=it\bar{\lambda}_{\bar{w}},  \\
        Q_t\lambda_w=Q_t\lambda_z=Q_t\bar{\lambda}_{\bar{w}}=Q_t\bar{\lambda}_z=0,\\
        Q_t\lambda_{\bar{z}w} = -4F_{\bar{z}w}-4t\D_{\bar{z}}\phi_w,\\
        Q_t \bar{\lambda}_{\bar{z}\bar{w}} = 4itF_{\bar{z}\bar{w}}+4i\D_{\bar{z}}\phi_{\bar{w}},\\
        Q_t \lambda_{w\bar{w}} = 2\left( i[\phi_w,\phi_{\bar{w}}]+F_{w\bar{w}}-2t\D_{\bar{w}}\phi_w\right) -2F_{z\bar{z}},\\
        Q_{t}\bar{\lambda}_{w\bar{w}} =2\left( -t[\phi_w,\phi_{\bar{w}}]+itF_{w\bar{w}}+2i\D_{w}\phi_{\bar{w}}\right) +2itF_{z\bar{z}} \;.
    \end{gathered}
\end{equation}
To simplify these, we introduce the linear combinations
\begin{equation}
    \begin{gathered}
        \mathcal{A}_w \coloneqq A_w + t\phi_w, \ \  \mathcal{A}_{\bar{w}}\coloneqq A_{\bar{w}}+t^{-1}\phi_{\bar{w}},  \\
        a_w \coloneqq A_w-t\phi_w, \ \ a_{\bar{w}}\coloneqq A_{\bar{w}} - t^{-1}\phi_{\bar{w}},
        \\ \mathcal{A}_z\coloneqq A_z, \ \  \mathcal{A}_{\bar{z}}\coloneqq A_{\bar{z}}, \\
        \xi_{\bar{z}w}\coloneqq -\frac{1}{4}\lambda_{\bar{z}w}, \ \ \xi_{\bar{z}\bar{w}}\coloneqq \frac{1}{4it}\bar{\lambda}_{\bar{z}\bar{w}}, \\\xi_{w\bar{w}} \coloneqq \frac{1}{4}(\lambda_{w\bar{w}}-it^{-1}\bar{\lambda}_{w\bar{w}}), \
        \ \Omega_{w\bar{w}}\coloneqq \frac{1}{4}(\lambda_{w\bar{w}}+it^{-1}\bar{\lambda}_{w\bar{w}} ) ,\\
        \Lambda_{z}^+ \coloneqq i\bar{\lambda}_{z}+t\lambda_z, \ \ \Lambda_z \coloneqq i\bar{\lambda}_z -t\lambda_z \;. \label{redef_A}
    \end{gathered}
\end{equation}
These fields then satisfy the transformation rules
\begin{equation}
    \begin{gathered}
        Q_t \mathcal{A}_w = 0, \ \ Q_t \mathcal{A}_{\bar{w}}=0,\\
        Q_t a_{w} = -2t\lambda_w, \ \ Q_t a_{\bar{w}} = -2i\bar{\lambda}_{\bar{w}} ,\\
        Q_t\mathcal{A}_{z}=\Lambda_z^+, \ \ Q_t \mathcal{A}_{\bar{z}} =0 ,\\
        Q_t \xi_{\bar{z}w} = \mathcal{F}_{\bar{z}w}, \ \ Q_t \xi_{\bar{z}\bar{w}} = \mathcal{F}_{\bar{z}\bar{w}}, \ \ Q_t \xi_{w\bar{w}} = \mathcal{F}_{w\bar{w}}, \\
        Q_t \Omega_{w\bar{w}} = H_{w\bar{w}}, \ \ Q_t H_{w\bar{w}} = 0 \;.
    \end{gathered}
\end{equation}
Here $\mathcal{F}$ denotes the field strength of $\mathcal{A}$, and we introduced an auxiliary field $H_{w\bar{w}}$ to ensure the off-shell nilpotency of $Q_t$. Its equation of motion is
\begin{equation}
    H_{w\bar{w}} = -t^{-1}\D_{w}\phi_{\bar{w}}-t\D_{\bar{w}}\phi_w-F_{z\bar{z}} \;.
\end{equation}
Note that $\mathcal{A}_w,\mathcal{A}_{\bar{w}},\mathcal{A}_{\bar{z}}$ are all $Q_t$-closed, while $(\mathcal{A}_z, \Lambda_z^+),(a_w,-2t\lambda_w),(a_{\bar{w}},-2i\bar{\lambda}_{\bar{w}}),(\Omega_{w\bar{w}},H_{w\bar{w}})$ are contractible pairs in the $Q_t$-cohomology.

Denoting by $\mathcal{D}$ the covariant derivative with respect to $\mathcal{A}$, the action of the twisted theory takes the form
\begin{equation}
    S_{\text{tw}} = -4\,\mathrm{tr} \int_{M} \d z\wedge\d\bar{z}\wedge\d w\wedge\d\bar{w} \left(\xi_{\bar{z}w}\mathcal{D}_{\bar{w}}\Lambda_{z}-\xi_{\bar{z}\bar{w}}\mathcal{D}_w\Lambda_z + \xi_{w\bar{w}}\mathcal{D}_{\bar{z}} \Lambda_z\right)  \ + \int_M \d^2z\d^2w\,Q_t \Psi \;, \label{twisted_action}
\end{equation}
where
\begin{equation}
    \Psi = \mathrm{tr}(2\xi_{\bar{z}w}\mathsf{f}_{z\bar{w}}+2\xi_{\bar{z}\bar{w}}\mathsf{f}_{zw}-\xi_{w\bar{w}}\mathsf{f}_{w\bar{w}}) + \mathrm{tr}\left\{\Omega_{w\bar{w}}(H_{w\bar{w}}-2(-t^{-1}\D_w\phi_{\bar{w}}-t\D_{\bar{w}}\phi_w-\mathcal{F}_{z\bar{z}}))\right\}
\end{equation}
is a gauge-fixing fermion whose $Q_t$-variation produces the quadratic terms in the action. Here $\mathsf{f}$ is the field strength of the connection with components $a_w$, $a_{\bar{w}}$, $a_z\coloneqq A_z$ and $a_{\bar{z}}\coloneqq A_{\bar{z}}$; for $|t|=1$ its components in $\Psi$ are conjugate, up to signs, to those of $\mathcal{F}$, so that the bosonic part of $Q_t\Psi$ contains the squares $|\mathcal{F}_{\bar{z}w}|^2$, $|\mathcal{F}_{\bar{z}\bar{w}}|^2$ and $|\mathcal{F}_{w\bar{w}}|^2$. As explained in \cref{sec:HTtwist}, the term $\int Q_t\Psi$ is removed by a BV canonical transformation.

The restricted BV action of \cref{sec:HTtwist} agrees with the first term in \eqref{twisted_action} under the identification
\begin{equation}
    \begin{aligned}
        \mathrm{B}^{0,0}                    & \leftrightarrow 4i\Lambda_{z}\d z ,                                                                                           \\ (\mathrm{A}^{1,1} + \mathrm{A}^{2,0}) &\leftrightarrow i(\xi_{\bar{z}w}\d \bar{z}\wedge \d w +  \xi_{\bar{z}\bar{w}}\d \bar{z}\wedge\d\bar{w}+\xi_{w\bar{w}}\d w\wedge \d\bar{w}),\\
        (\mathrm{A}^{1,0}+\mathrm{A}^{0,1}) & \leftrightarrow i(\mathcal{A}_{\bar{z}}\d \bar{z} +\mathcal{A}_w\d w+\mathcal{A}_{\bar{w}}\d \bar{w}) \;. \label{BF_identify}
    \end{aligned}
\end{equation}

\subsection{Hypermultiplets}\label{app:twist_matter}
After the twist, including the twist by the $\mathrm{U}(1)$ flavor symmetry, the fields in the hypermultiplets are
\begin{equation}
    \begin{gathered}
        q_{z},\ q_{\bar{z}}, \ \tilde{q}, \ \tilde{q}^\dagger \ ;\\
        \psi_{\bar{z}}, \ \psi_{\bar{w}},\ \chi_{z\bar{z}}, \ \chi_{z\bar{w}},  \  \bar{\chi}_{\bar{z}}, \ \bar{\chi}_{w}, \ \bar{\psi}_{z\bar{z}}, \ \bar{\psi}_{zw} \;.
    \end{gathered}
\end{equation}
Their supersymmetry transformations are
\begin{equation}
    \begin{gathered}
        Q_t q_z = 0, \quad Q_t \tilde{q}^\dagger = 0, \\
        Q_t q_{\bar{z}} = \psi_{\bar{z}} - it \, \bar{\chi}_{\bar{z}}, \ Q_t \tilde{q} = \frac{i}{2} (\chi_{z \bar{z}} + it \, \bar{\psi}_{z \bar{z}}), \\
        Q_t \psi_{\bar{z}} = 4it \, \D_{\bar{z}} \tilde{q}^\dagger, \quad Q_t \bar{\chi}_{\bar{z}} = 4 \D_{\bar{z}} \tilde{q}^\dagger, \\
        Q_t \psi_{\bar{w}} = 4(it \, \D_{\bar{w}} - \phi_{\bar{w}}) \tilde{q}^\dagger, \quad Q_t \bar{\chi}_w = 4(\D_w + it \, \phi_w) \tilde{q}^\dagger, \\
        Q_t \chi_{z \bar{z}} = -4t \, \D_{\bar{z}} q_z, \quad Q_t \bar{\psi}_{z \bar{z}} = -4i \, \D_{\bar{z}} q_z, \\
        Q_t \chi_{z \bar{w}} = -4t \, \D_{\bar{w}} q_z + 4i \, q_z \phi_{\bar{w}}, \   Q_t \bar{\psi}_{zw} = -4i \, \D_w q_z - 4t \, q_z \phi_w \;.
    \end{gathered}
\end{equation}
Defining
\begin{equation}
    \begin{gathered}
        \vartheta \coloneqq \frac{1}{2}  (\chi_{z \bar{z}} + it \, \bar{\psi}_{z \bar{z}}), \quad \varpi_{z \bar{z}} \coloneqq \chi_{z \bar{z}} - it \, \bar{\psi}_{z \bar{z}}, \\
        \varphi_{\bar{z}} \coloneqq \bar{\chi}_{\bar{z}} - it^{-1} \psi_{\bar{z}}, \\
        \sigma \coloneqq \bar{\chi}_w \d w - it^{-1} \psi_{\bar{w}} \d\bar{w}, \\
        \Psi_z \coloneqq -it \, \bar{\psi}_{zw} \d w + \chi_{z \bar{w}} \d\bar{w} \;,
    \end{gathered}
\end{equation}
the $Q_t$-variations simplify into
\begin{equation}
    \begin{gathered}
        Q_t \tilde{q} = i\vartheta, \ \ Q_t \vartheta = 0 ,\\
        Q_t\varpi_{z\bar{z}} = -8t\mathcal{D}_{\bar{z}}q_z, \ \ Q_t\varphi_{\bar{z}} = 8\mathcal{D}_{\bar{z}} \tilde{q}^\dagger, \\
        Q_t\sigma = 4\mathcal{D}_\Sigma \tilde{q}^\dagger, \ \ Q_t\Psi_z = -4t\mathcal{D}_\Sigma q_z \;.
    \end{gathered}
\end{equation}
Up to $Q_t$-exact terms, the action is
\begin{align}
    S_{\text{m}} = \int_{C\times\Sigma} \d z\wedge\d\bar{z} \wedge & ( 2i \langle \Psi_z,\mathcal{D}_{\bar{z}}\sigma\rangle -i\langle \Psi_z,\mathcal{D}_\Sigma \varphi_{\bar{z}}\rangle   -i\langle\varpi_{z\bar{z}},\mathcal{D}_{\Sigma}\sigma\rangle   \nonumber                                                   \\
                                                                   & -\langle\varpi_{z\bar{z}},\Upsilon\tilde{q}^\dagger\rangle-t\langle q_z,\Upsilon\varphi_{\bar{z}}\rangle+2t\langle q_z,\zeta_{\bar{z}}\sigma\rangle-2\langle\Psi_z,\zeta_{\bar{z}}\tilde{q}^{\dagger}\rangle) \;, \label{Kapustin_matter_action}
\end{align}
where we defined $\zeta_{\bar{z}}\coloneqq -4(\xi_{\bar{z}w}\d w+\xi_{\bar{z}\bar{w}}\d\bar{w})$ and $\Upsilon\coloneqq4\xi_{w\bar{w}}\d w \wedge \d \bar{w}$, as in \cite{Kapustin:2006hi}, to simplify the notation.

The form components of the matter BV superfields of \cref{sec:HTtwist_matter} correspond to the following twisted fields:
\begin{equation}
    \begin{aligned}
        \beta  & \leftrightarrow 8it\,q_z\d z-2i\Psi_z\wedge \d z+i\varpi_{z\bar{z}}\d z\wedge\d\bar{z},                       \\
        \gamma & \leftrightarrow 4\tilde{q}^{\dagger}+\sigma+\frac{1}{2}\varphi_{\bar{z}}\d\bar{z} \;. \label{matter_identify}
    \end{aligned}
\end{equation}
Here the BV superfields are graded by total degree, i.e., form degree plus Grassmann parity, and their component fields are written to the left of the forms, while in \eqref{twisted_action} and \eqref{Kapustin_matter_action} the forms commute with Grassmann-odd fields, as in \cite{Kapustin:2006hi}. With these conventions, $S_{\mathrm{BV,g}}+S_{\mathrm{BV,m}}$ restricted to $\mathcal{L}_{\mathrm{g}}\cap\mathcal{L}_{\mathrm{m}}$ reproduces the first term of \eqref{twisted_action} together with \eqref{Kapustin_matter_action}, with the relative normalization of \cite{Kapustin:2006hi}. Moreover, $Q_t$ acts on these fields as the BV differential $Q_{\mathrm{BV}}$. For example, $Q_t\sigma=4\mathcal{D}_\Sigma\tilde{q}^\dagger$ and $Q_t\varphi_{\bar z}=8\mathcal{D}_{\bar z}\tilde{q}^\dagger$ are the components $(\D\gamma)^{1,0}$ and $(\D\gamma)^{0,1}$, $Q_t\Psi_z=-4t\mathcal{D}_\Sigma q_z$ and $Q_t\varpi_{z\bar z}=-8t\mathcal{D}_{\bar z}q_z$ are the components $(\D\beta)^{1,0}$ and $(\D\beta)^{0,1}$, and $Q_t\xi=\mathcal{F}$ gives $Q_{\mathrm{BV}}\mathrm{A}=F(\mathrm{A})$. In the presence of hypermultiplets, $Q_t\Lambda_z$ acquires a term bilinear in $q_z$ and $\tilde{q}^\dagger$, which reproduces the moment-map term in $Q_{\mathrm{BV}}\mathrm{B}^{0,0}$; this fixes the normalization of $\mathrm{B}^{0,0}$ in \eqref{BF_identify} relative to the matter fields.

\section{Takiff Algebra and its Representation Theory}\label{app:Takiff}
The cotangent Lie algebra $\mathfrak{d} = \mathfrak{g}\ltimes \mathfrak{g}^{\vee}$ of the main text is also known as the \textit{Takiff algebra} \cite{takiff1971rings}, and can be defined as the Lie algebra $\mathfrak{g}[\epsilon]/(\epsilon^{2})$. Takiff algebras have also appeared in the context of four-dimensional Chern-Simons theory with a meromorphic one-form $\omega$ having higher-order poles: a pole of order $n$ of $\omega$ contributes a factor $\mathfrak{g}[\epsilon]/(\epsilon^{n})$ to the defect Lie algebra, which governs the boundary conditions and edge modes at the pole \cite{Vicedo:2019dej,Benini:2020skc,Lacroix:2020flf,Liniado:2023uoo}. For example, the principal chiral model arises from $\omega$ with double poles at $z=0$ and $z=\infty$, so that the defect Lie algebra consists of two copies of $\mathfrak{g}[\epsilon]/(\epsilon^{2})$ \cite{Costello:2019tri,Sakamoto:2025hwi}. In this appendix we assume that $\mathfrak{g}$ is semisimple.

The Takiff algebra is not semisimple, since it has the non-trivial abelian ideal $\epsilon \mathfrak{g}\subset \mathfrak{g}[\epsilon]/(\epsilon^2)$. Therefore Weyl's theorem on complete reducibility does not apply, and there are finite-dimensional representations that are reducible but indecomposable.

Given a vector space $V$, a representation of $\mathfrak{d}$ can be defined by a pair of linear maps
\begin{equation}
    \rho_0 : \mathfrak{g}\to \mathrm{End}(V), \ \ \ \rho_1 : \mathfrak{g}^{\vee} \to \mathrm{End}(V) \;,
\end{equation}
which satisfy
\begin{equation}
    \begin{gathered}
        \rho_0([x,y]) = [\rho_0(x),\rho_0(y)], \\
        [\rho_1(x),\rho_1(y)]=0,\\
        [\rho_0(x),\rho_1(y)]= \rho_1(\mathrm{ad}^*(x)y) \;,
    \end{gathered}
\end{equation}
i.e., $(\rho_0,\rho_1)$ defines a Lie algebra homomorphism $\mathfrak{d}\to \End(V)$.

For semisimple $\mathfrak{g}$, the finite-dimensional irreducible representations of $\mathfrak{d}$ are essentially the same as those of $\mathfrak{g}$. This is a special case of the standard fact that the nilpotent radical $[L,\mathrm{rad}\,L]$ (in general smaller than the radical $\mathrm{rad}\,L$) of a finite-dimensional Lie algebra $L$ acts trivially on every finite-dimensional irreducible $L$-module \cite[Ch.~I, \S5, no.~3]{Bourbaki:Lie1-3}; here $\mathrm{rad}\,\mathfrak{d}=\mathfrak{g}^\vee$ and $[\mathfrak{d},\mathrm{rad}\,\mathfrak{d}]=[\mathfrak{g},\mathfrak{g}^\vee]=\mathfrak{g}^\vee$. See also \cite{Neher:2009irr} for the classification of irreducible finite-dimensional representations of $\mathfrak{g}\otimes A$, which for $A=\mathbb{C}[\epsilon]/(\epsilon^2)$ gives the same result. We include a short proof for completeness.
\begin{theorem}
    Let $\mathfrak{g}$ be semisimple. Then $\mathfrak{g}^\vee$ acts trivially on any finite-dimensional irreducible $\mathfrak{d}$-module $V$.
\end{theorem}
\begin{proof}
    Fix a triangular decomposition $\mathfrak{g}= \mathfrak{n}^- \oplus\mathfrak{t}\oplus \mathfrak{n}^+$ with Cartan subalgebra $\mathfrak{t}$. The subalgebra \[\mathfrak{s}\coloneqq (\mathfrak{t}\oplus \mathfrak{n}^+)\oplus \mathfrak{g}^{\vee}\subset \mathfrak{d}\] is solvable, since $\mathfrak{t}\oplus\mathfrak{n}^+$ is solvable and $\mathfrak{g}^{\vee}$ is an abelian ideal. By Lie's theorem there is a common eigenvector $0\neq v\in V$ of $\mathfrak{s}$; let $hv=\lambda(h)v$ for $h\in\mathfrak{t}$.
    Consider first a root vector $u^{\vee}_{\alpha}\in\mathfrak{g}^{\vee}$ of weight $\alpha\neq 0$. For any $h\in\mathfrak{t}$ we have
    \[h(u^{\vee}_{\alpha}v) = [h,u^{\vee}_{\alpha}]v+u^{\vee}_{\alpha}hv=\big(\alpha(h)+\lambda(h)\big)u_{\alpha}^{\vee}v \;.\]
    Since $u^{\vee}_\alpha v$ is proportional to $v$, this implies $u^{\vee}_\alpha v=0$. For $h_i^{\vee}\in \mathfrak{t}^\vee$, take the standard triple $(e_i,f_i,h_i)\in\mathfrak{n}^+\times\mathfrak{n}^-\times\mathfrak{t}$. Since $f_i^{\vee}v=0$ by the previous step and $e_iv\propto v$, we find \[h_{i}^{\vee} v=[e_i,f_i^{\vee}]v=e_i(f_i^{\vee}v)- f_{i}^{\vee}(e_iv)=0 \;.\]
    Hence $\mathfrak{g}^{\vee}v=0$. The subspace $W \coloneqq \{w\in V : \mathfrak{g}^{\vee}w=0\}$ is therefore a non-zero submodule, and irreducibility of $V$ implies $W=V$.
\end{proof}

\paragraph{Representations of the Takiff algebra: extensions of two irreducible modules.} The main novelty in the representation theory of the Takiff algebra is the existence of reducible but indecomposable representations. Given two irreducible $\mathfrak{d}$-modules $V$ and $W$ with actions $\rho_V$ and $\rho_W$, we can glue them into a module $E$ fitting into the short exact sequence
\begin{equation}
    0\to V\to E\to W\to 0 \;.
\end{equation}
This sequence does not split in general. For $x\in\mathfrak{g}$ and $y^{\vee}\in \mathfrak{g}^{\vee}$, the most general action on $E$ has the form
\begin{equation}
    x\mapsto \begin{pmatrix}
        \rho_V(x) & a(x) \\ 0 &\rho_W(x)
    \end{pmatrix}, \ \ \ y^{\vee}\mapsto \begin{pmatrix}
        0 & b(y^{\vee}) \\0 & 0
    \end{pmatrix} \;,
\end{equation}
with $ a : \mathfrak{g}\to \Hom(W,V)$ and $b: \mathfrak{g}^\vee\to \Hom(W,V)$ satisfying
\begin{equation}
    \begin{aligned}
        a([x,x'])       & = \rho_V(x)a(x')-a(x')\rho_W(x)-\rho_V(x')a(x) + a(x)\rho_W(x') \;, \\
        b([x,y^{\vee}]) & = \rho_V(x)b(y^{\vee})-b(y^{\vee})\rho_W(x) \;.
    \end{aligned}\label{CEclosed}
\end{equation}
We regard $\Hom(W,V)$ as a $\mathfrak{g}$-module, with $\mathfrak{g}$-action
\begin{equation}
    (x\cdot\phi)(m) = \rho_V(x)\phi(m)-\phi(\rho_W(x)m) \;. \nonumber
\end{equation}
The first condition in \eqref{CEclosed} then says that $a$ is a 1-cocycle in the Chevalley-Eilenberg complex $C^{\bullet}(\mathfrak{g},\Hom(W,V))$, while the second says that $b$ is an element of $\Hom_{\mathfrak{g}}(\mathfrak{g}^{\vee},\Hom(W,V))\cong\Hom_{\mathfrak{g}}(\mathfrak{g},\Hom(W,V))$. Moreover, the change of splitting $\rho\mapsto U^{-1}\rho U$, with
\[U=\begin{pmatrix}
        1 & \phi \\ 0 &1
    \end{pmatrix},\]
changes $a,b$ by
\begin{equation}
    a(x) \mapsto a(x) +\rho_V(x)\phi-\phi\rho_W(x), \ \ \ b\mapsto b \;.
\end{equation}
The extension class therefore depends on the cohomology class $[a]\in H^1(\mathfrak{g},\Hom(W,V))$ and on $b$ itself. In summary,
\begin{equation}
    \mathrm{Ext}^1_{\mathfrak{d}}(W,V) \cong H^1(\mathfrak{g},\Hom(W,V))\oplus \Hom_{\mathfrak{g}}(\mathfrak{g},\Hom(W,V)) \;.
\end{equation}
For semisimple $\mathfrak{g}$, Whitehead's lemma then gives
\begin{equation}
    \mathrm{Ext}^1_{\mathfrak{d}}(W,V) \cong \Hom_{\mathfrak{g}}(\mathfrak{g},\Hom(W,V)) \;.
\end{equation}

In other words, to specify a representation of $\mathfrak{d}$ on which $\mathfrak{g}^{\vee}\subset \mathfrak{d}$ acts non-trivially, we need at least a pair of irreducible representations $\rho_V,\rho_W$ together with a $\mathfrak{g}$-equivariant map $b:\mathfrak{g}\otimes W\to V$ which encodes the extension.

As a simple example, consider $\mathfrak{g}=\mathfrak{sl}_2$ and its irreducible representations $L_n$ of highest weight $n\in \mathbb{Z}_{\geq0}$. Since $\mathfrak{g}\otimes L_{n}\cong L_{n+2}\oplus L_n\oplus L_{n-2}$ for $n\geq 2$ (with the obvious modifications for $n=0,1$), two representations $L_{n_1},L_{n_2}$ admit a non-trivial extension if and only if $n_1-n_2\in\{0,\pm2\}$ and $(n_1,n_2)\neq(0,0)$.

\paragraph{Representations of the Takiff algebra: general case.} Let $\mathcal{W}_{\mathfrak{g}}$ be the set of dominant integral weights of $\mathfrak{g}$. A finite-dimensional $\mathfrak{d}$-module $M$ is determined by its restriction to $\mathfrak{g}\subset \mathfrak{d}$ together with additional gluing data. We first restrict $M$ to $\mathfrak{g}$ and obtain the isotypic decomposition
\begin{equation}
    M|_{\mathfrak{g}} \cong \bigoplus_{\lambda\in \mathcal{W}_{\mathfrak{g}}} L_{\lambda}\otimes V_{\lambda} \;,
\end{equation}
where $V_{\lambda}\cong \mathbb{C}^{m_{\lambda}}$ is the multiplicity space, with $m_{\lambda}\in \mathbb{Z}_{\geq0}$ the multiplicity of $L_\lambda$. For two irreducible modules $L_\lambda,L_\mu$, we have seen that the possible extensions are classified by
\begin{equation}
    E_{\mu\lambda} \coloneqq \Hom_{\mathfrak{g}}(\mathfrak{g}\otimes L_{\lambda},L_{\mu}) \;.
\end{equation}
The full extension data can be encoded in a quiver representation, constructed as follows. Consider a quiver $\mathcal{Q}$ whose vertices are the weights $\lambda$ with $m_{\lambda}>0$, with $\dim E_{\mu\lambda}$ arrows from $\lambda$ to $\mu$, describing the possible channels of extension. The quiver representation assigns the vector space $V_{\lambda}$ to each vertex $\lambda$ and a linear map $\phi^{i}_{\mu\lambda}:V_{\lambda}\to V_{\mu}$ to each arrow $\lambda \overset{i}{\longrightarrow}\mu$. Choosing a basis $\{\theta^i_{\mu\lambda}\,|\,i=1,\dots,\dim E_{\mu\lambda}\}$ of $E_{\mu\lambda}$, the action of $x^{\vee}\in\mathfrak{g}^{\vee}$ on $v\otimes s\in L_{\lambda}\otimes V_{\lambda}$ is then defined as
\begin{equation}
    x^{\vee} \cdot (v\otimes s) \coloneqq \sum_{\mu,i}\theta_{\mu\lambda}^i(x\otimes v)\otimes \phi^i_{\mu\lambda}(s) \;.
\end{equation}
Finally, since $\mathfrak{g}^{\vee}$ is abelian, the maps $\{\phi^{i}_{\mu\lambda}\}$ must obey quadratic constraints, for all $x,y\in\mathfrak{g}$ and all pairs of vertices $\lambda,\nu$ (summing over paths $\lambda\to\mu\to\nu$ of length two):
\begin{equation}
    \sum_{\mu,i,j}\left\{ \theta^j_{\nu\mu}(x)\theta^i_{\mu\lambda}(y) - \theta^j_{\nu\mu}(y)\theta^i_{\mu\lambda}(x)\right\}\otimes \phi^j_{\nu\mu}\phi^i_{\mu\lambda} = 0 \;. \label{quadratic_constraint}
\end{equation}
In summary, the extension data are encoded in a quiver representation satisfying the quadratic constraints \eqref{quadratic_constraint}.

\paragraph{Fusion of representations.} Since $\mathfrak{g}^\vee$ acts nilpotently on any finite-dimensional $\mathfrak{d}$-module $V$ (by the theorem above, applied to the composition factors of $V$), the Loewy length $\ell(V)$ defined in \cref{sec:anomaly} is finite. The subspaces $(\mathfrak{g}^\vee)^kV$ spanned by the images of products of $k$ elements of $\mathfrak{g}^\vee$ are $\mathfrak{d}$-submodules, because $[\mathfrak{g},\mathfrak{g}^\vee]\subset\mathfrak{g}^\vee$, and they form a filtration
\begin{equation}
    V\supset\mathfrak{g}^\vee V\supset(\mathfrak{g}^\vee)^2V\supset\cdots\supset(\mathfrak{g}^\vee)^{\ell(V)}V=0 \;.
\end{equation}
Irreducible modules have $\ell=1$, and the thickened modules $V^{\mathfrak{g}}\otimes\mathbb{C}[\eta]/(\eta^2)$ of \cref{sec:junction} have $\ell=2$ whenever $V^{\mathfrak{g}}$ is a non-trivial $\mathfrak{g}$-module.

\begin{proposition}
    For finite-dimensional $\mathfrak{d}$-modules $V$ and $W$,
    \begin{equation}
        \ell(V\otimes W)\leq\ell(V)+\ell(W)-1 \;.
    \end{equation}
    Equality holds for tensor products of thickened modules: if $V_1^{\mathfrak{g}},\dots,V_L^{\mathfrak{g}}$ are non-trivial $\mathfrak{g}$-modules, then $\ell\big(\bigotimes_{j=1}^L \big(V_j^{\mathfrak{g}}\otimes\mathbb{C}[\eta_j]/(\eta_j^2)\big)\big)=L+1$.
\end{proposition}
\begin{proof}
    On $V\otimes W$, $y^\vee\in\mathfrak{g}^\vee$ acts as $\rho_V(y^\vee)\otimes 1+1\otimes\rho_W(y^\vee)$. A product of $m$ such operators is a sum of terms containing $a$ factors acting on $V$ and $m-a$ factors acting on $W$. Each term vanishes unless $a\leq\ell(V)-1$ and $m-a\leq\ell(W)-1$, so all terms vanish if $m\geq\ell(V)+\ell(W)-1$. For thickened modules, choose $y^\vee=\epsilon x$ with $x\in\mathfrak{g}$ such that all $k_j(x)\coloneqq\rho_{V_j^{\mathfrak{g}}}(x)$ are non-zero (such $x$ exists since each condition $k_j(x)\neq 0$ defines a non-empty Zariski-open subset of $\mathfrak{g}$). Then $y^\vee$ acts as $\sum_j\eta_jk_j(x)$, and $\big(\sum_j\eta_jk_j(x)\big)^L=L!\,\eta_1\cdots\eta_L\,k_1(x)\otimes\cdots\otimes k_L(x)\neq 0$.
\end{proof}

This has two consequences for the discussion in the main text. First, although the two-loop deformation $Q^{\mathrm{Tak}}$ vanishes on thickened modules (which have Loewy length at most 2), it does not in general vanish on their tensor products, which can have Loewy length 3 or more; this is consistent with the fact that the OPE of two thickened Wilson lines produces non-trivial level-one generators via \eqref{coproduct}. Second, by \eqref{R_truncation}, the $R$-matrix between tensor products of $p$ and $q$ thickened modules is a polynomial in $\hbar$ of degree at most $p+q$. In the spin chain of \cref{sec:integrable}, this is reflected in Jordan blocks of the transfer matrices whose size is bounded by $L+1$.

\section{Cohomological Analysis of Anomalies} \label{app:cohomology}

A cohomological analysis of one- and two-loop anomalies was performed in section 8 of \cite{Costello:2017dso}, and the same argument shows that the anomalies of a Wilson line in a $\mathfrak{d}$-module $V$ are classified by\footnote{An important ingredient in \cite{Costello:2017dso} was the isomorphism
    \begin{equation}
        H^k(\mathfrak{g}[[z]],\End(V))\cong\bigoplus_{i+j=k} H^i(\mathfrak{g})\otimes H^j(\mathfrak{g}[[z]],\mathfrak{g};\End(V)) \;.
    \end{equation}
    The derivation of this isomorphism, however, relies on the semisimplicity of $\mathfrak{g}$. For the non-semisimple Lie algebra $\mathfrak{d}$ we therefore compute $H^2(\mathfrak{d}[[z]],\End(V))$ directly.}
\begin{equation}
    H^2(\mathfrak{d}[[z]],\End(V)) \;.
\end{equation}

We only need its components of weight up to 2, which describe anomalies up to two loops.

We start from the decomposition
\begin{equation}
    \mathfrak{d}[[z]] = \mathfrak{d}\ltimes z\mathfrak{d}[[z]] \;,
\end{equation}
which fits into a short exact sequence
\begin{equation}
    0\to z\mathfrak{d}[[z]]\to\mathfrak{d}[[z]]\to\mathfrak{d}  \to 0 \;.
\end{equation}
We continue to assume that $\mathfrak{g}$ is simple, as in \cref{sec:lines}. Then $\mathfrak{d}$ is perfect, so $[z\mathfrak{d}[[z]],z\mathfrak{d}[[z]]]=z^2\mathfrak{d}[[z]]$. The Lie algebra cohomology of $\mathfrak{d}[[z]]$ can be computed using the Hochschild-Serre spectral sequence \cite{Weibel_1994}, with $M\coloneqq\End(V)$,
\begin{equation}
    E_{2}^{p,q} = H^p(\mathfrak{d},H^q(z\mathfrak{d}[[z]],M))\implies H^{p+q}(\mathfrak{d}[[z]],M) \;.
\end{equation}

The anomalies of interest have total degree $p+q=2$. Since we only consider Wilson lines that are classically representations of $\mathfrak{d}$, $z\mathfrak{d}[[z]]$ acts trivially on $M$, and hence
\begin{equation}
    \begin{gathered}
        H^0(z\mathfrak{d}[[z]],M)\cong M, \\H^1(z\mathfrak{d}[[z]],M)\cong\Hom(z\mathfrak{d}[[z]]/[z\mathfrak{d}[[z]],z\mathfrak{d}[[z]]],M) \cong\Hom(z\mathfrak{d},M) \;.
    \end{gathered}
\end{equation}

Since we are only concerned with anomalies up to two loops, and the Chevalley-Eilenberg differential preserves the $z$-weight, we can restrict to the subcomplexes of weight 0, 1 and 2.
\paragraph{Weight 0.} At weight 0, $H^{q}_{(0)}(z\mathfrak{d}[[z]],M)=0$ for $q>0$. Hence only
\begin{equation}
    E^{2,0}_2(0) = H^2(\mathfrak{d},H^0(z\mathfrak{d}[[z]],M)_{(0)})=H^2(\mathfrak{d},M)
\end{equation}
can be non-zero, and
\begin{equation}
    H^2_{(0)}(\mathfrak{d}[[z]],M)\cong H^2(\mathfrak{d},M) \;.
\end{equation}
A weight-zero anomaly would modify the action of $\mathfrak{d}$ itself. Since we always assume that $V$ is a genuine $\mathfrak{d}$-module, this term plays no role in our discussion.

\paragraph{Weight 1.} At weight 1, only $E^{1,1}_2(1) =H^1(\mathfrak{d},\Hom(z\mathfrak{d},M))$ can be non-zero, and
\begin{equation}
    H^2_{(1)}(\mathfrak{d}[[z]],M)\cong H^1(\mathfrak{d},\Hom(\mathfrak{d},M)) \;.
\end{equation}

\paragraph{Weight 2.} At weight 2, the only non-zero term is $E^{0,2}_2(2) = H^0(\mathfrak{d},H^2_{(2)}(z\mathfrak{d}[[z]],M))$. Since there are no 3-cochains of weight 2 on $z\mathfrak{d}[[z]]$, every 2-cochain of weight 2 is closed, and
\begin{equation}
    H^2_{(2)}(z\mathfrak{d}[[z]],M)\cong \frac{\Hom(\wedge^2\mathfrak{d},M)}{\{\lambda \circ [,]  \  |\  \lambda\in\Hom(\mathfrak{d},M)\}} \;,
\end{equation}
where $(\lambda\circ [,]):\wedge^2\mathfrak{d}\to M$ is defined by $(\lambda\circ [,])(x,y) = \lambda([x,y])$. The full $H^2_{(2)}(\mathfrak{d}[[z]],M)$ is then given by the $\mathfrak{d}$-invariant part of this space,
\begin{equation}
    H^2_{(2)}(\mathfrak{d}[[z]],M)\cong \left(\frac{\Hom(\wedge^2\mathfrak{d},M)}{\{\lambda \circ [,]  \  |\  \lambda\in\Hom(\mathfrak{d},M)\}} \right)^{\mathfrak{d}} \;.
\end{equation}

\section{Computation of a Feynman Diagram}\label{app:Feynman}

In this appendix we show that the boundary term in \eqref{1_loop_anomaly_Feynmanint} vanishes. There are two possible one-loop anomalies, of the form $\partial_z A_x c$ and $A_x \partial_z c$. The corresponding Feynman integral is
\begin{equation}
    I_{1}\propto  \int \d p_1 \int_{v_1,v_2}P(p_1,v_1)c(v_1)\d z_1P(v_1,v_2)\d z_2A(v_2)P(v_2,p_2) \;,
\end{equation}
where $|p_2-p_1|=\varrho$. By translation and rotation invariance we may set $p_1=(0,0,0,0)$ and $p_2=(\varrho,0,0,0)$. We show that the inner integral over $v_1,v_2$ vanishes both for $c(v_1)=z_1,A_x(v_2)=1$ and for $c(v_1)=1,A_x(v_2)=z_2$, which correspond to the two possible one-loop anomalies.

We need the following two identities:
\begin{gather}
    \int_{v_1} P(0,v_1) z_1\d z_1 P(v_1,v_2) = -i\frac{x_2\d y_2-y_2\d x_2}{(x_2)^2+(y_2)^2+|z_2|^2} \;, \label{appc:identity1}\\
    \int_{v_1}P(0,v_1) \d z_1P(v_1,v_2) = 0 \;. \label{appc:identity2}
\end{gather}

Here the first vertex is placed at the origin. For a vertex at $p_1$ on the Wilson line, $x_2$ and $\d x_2$ are replaced by $x_2-x_{p_1}$ and $\d(x_2-x_{p_1})$; the terms with $\d x_{p_1}$ are needed below, since the integral over the position of the pair $(p_1,p_2)$ remains to be done. The first identity is eq.~(E.11) of \cite{Costello:2017dso}. The second can be proven in a similar way:
\begin{equation}
    \begin{aligned}
        \int_{v_1}P(0,v_1) \d z_1P(v_1,v_2) & \propto \int_{v_1}\frac{\d^4v_1}{|v_1|^4|v_1-v_2|^4}\alpha(v_1,v_2)                                        \\
                                            & \propto \int_{0}^1\d t \  t(1-t)\int_{v_1'}\frac{\d^4v_1'}{(|v_1'|^2+t(1-t)|v_2|^2)^4}\alpha(v_1',v_2) \;,
    \end{aligned}
\end{equation}
where we defined
\begin{equation}
    \begin{gathered}
        v_1'\coloneqq v_1-tv_2,    \\
        \alpha(v_1,v_2)\coloneqq  (x_2y_1-x_1y_2)\d \bar{z}_2 +2(x_1\bar{z}_2-x_2\bar{z}_1)\d y_2 + 2(y_2\bar{z}_1-y_1\bar{z}_2)\d x_2 \;.
    \end{gathered}
\end{equation}
Since $\alpha(v_2,v_2)=0$, we have $\alpha(v_1,v_2)=\alpha(v_1',v_2)$, which is linear in $v_1'$. The integrand is therefore odd under $v_1'\to-v_1'$, and the integral vanishes.

Now consider the anomaly of the form $A_x\partial_z c$. Taking $c(v_1)=z_1$ and $A(v_2) = A_x \d x_2$, using \eqref{appc:identity1} to perform the integral over $v_1$, and collecting the terms proportional to $\d p_1$ (with $p_2-p_1$ fixed), we obtain
\begin{equation}
    I_1\propto \int_{v_2} \frac{y_2\d ^4 v_2}{|v_2|^2|v_2-p_2|^4} \;,
\end{equation}
which vanishes since the integrand is odd in $y_2$.

For the other term, of the form $\partial_z A_x c$, the $v_1$-integral itself vanishes by \eqref{appc:identity2}.

\bibliography{biblio}

\end{document}